\documentclass[12pt]{article}

\usepackage[letterpaper,margin=1in]{geometry}
\usepackage{setspace}
\usepackage{amsmath,amssymb,amsthm,bm}
\usepackage{graphicx}
\usepackage[authoryear,round]{natbib}
\defcitealias{gb3095}{GB 3095-2012}
\usepackage{booktabs,tabularx,array}
\usepackage{enumitem}
\usepackage{caption}
\usepackage{placeins} %
\usepackage{xcolor}
\usepackage{algorithm}
\usepackage{algpseudocode}
\usepackage[hidelinks]{hyperref}
\usepackage{xurl}

\newcommand{\blind}{0}

\setcitestyle{aysep={}}
\newtheorem{theorem}{Theorem}
\newtheorem{proposition}{Proposition}

\newcolumntype{Y}{>{\raggedright\arraybackslash}X}

\algrenewcommand\algorithmicrequire{\textbf{Input:}}
\algrenewcommand\algorithmicensure{\textbf{Output:}}
\algnewcommand\Tuning{\item[\textbf{Tuning parameters, chosen on the training fold only:}]}

\newcommand{\papertitle}{GeoUniCP: Geographic Conformal Prediction Whose Validity Follows the Observation Design}

\usepackage{multirow}
\newenvironment{sresult}[1]{\par\medskip\noindent\textbf{#1}\ \itshape\ignorespaces}{\par\medskip}
\newcommand{\E}{\mathbb{E}}
\newcommand{\Prob}{\mathbb{P}}
\newcommand{\1}{\mathbf{1}}
\newcommand{\dtv}{d_{\mathrm{TV}}}

\begin{document}

\if0\blind
{
  \title{\bf \papertitle}
  \author{Peng Luo\hspace{.2cm}\\
    School of Earth, Environment, and Sustainability, University of Iowa}
  \date{}
  \maketitle
} \fi

\if1\blind
{
  \bigskip
  \bigskip
  \bigskip
  \begin{center}
    {\LARGE\bf \papertitle}
  \end{center}
  \medskip
} \fi

\bigskip
\begin{abstract}
Geographic models map outcomes and explanations at unobserved places, where decisions need ranges that can be trusted. Whether a range deserves trust depends less on the model than on how places entered the data: by random or unequal-probability sampling, as whole clusters, at convenient sites, or through audits of a new region. Published geographic conformal methods supply locality but are built for random, dense observations; GeoUniCP keeps them as special cases, taking locality from neighbors and validity from the observation design. Under unit-level probability designs, intervals and joint boxes for explanation vectors reach nominal coverage on average over unobserved units in finite samples, whatever the spatial dependence; whole-cluster samples bound expected misses relative to expected targets; screening controls the false discovery rate under fixed-weight designs. Nonrandom sites receive diagnostics; a simple random audit restores a guarantee whose exact law sizes the audit. On benchmark maps, coverage followed the design wherever a guarantee applied; ignoring it lowered coverage most in the least-sampled places. Survey weights improved estimated coverage of small lakes, most of a national lake population; random audits calibrated a PM2.5 model transferred to China's sparse west; and joint boxes covered whole house-price explanation vectors at the target rate.
\end{abstract}

\noindent%
{\it Keywords:} Design-based inference; False discovery rate; Finite population; Spatial sampling; Uncertainty maps
\vfill

\newpage
\onehalfspacing

\section{Introduction}
\label{sec:intro}

\begin{figure}[tbp]
\centering
\includegraphics[width=\textwidth]{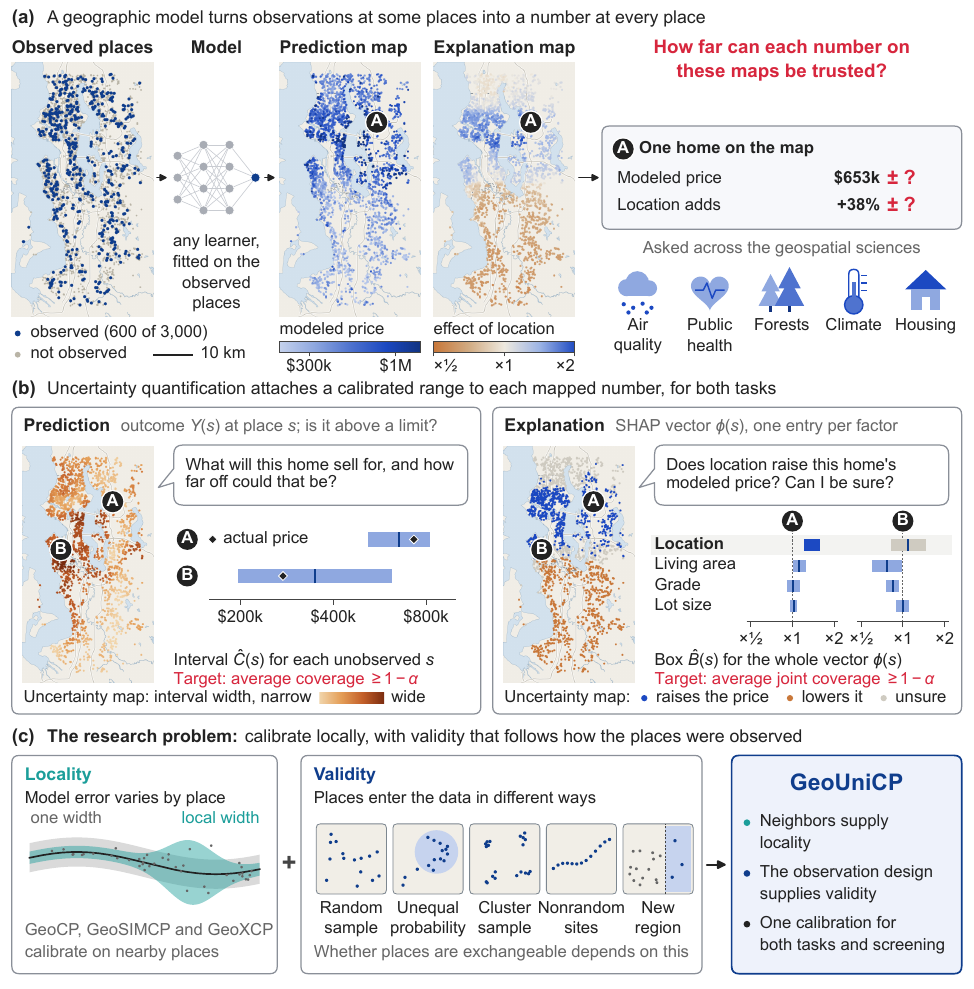}
\caption{Uncertainty quantification for a geographic model, illustrated with 3,000 house sales around Seattle, of which 600 (dark dots) are observed. (a) A model fitted to the observed sales gives two numbers at every home: a predicted price, and an explanation of the model's output, here the location entry of the SHAP vector of a fixed XGBoost price model ($\times 1$ means no effect). (b) GeoUniCP attaches a calibrated range to each number at $\alpha = 0.1$. Left: prediction intervals; the map shows interval width averaged over each home's 25 nearest homes, and the bars show the intervals of homes A and B (tick, modeled price; diamond, sale price). Right: a joint box for the nine-entry explanation vector, of which four entries are shown; the map shades homes by the sign of their location entry where its interval excludes $\times 1$ (legend). (c) Schematic of the two requirements: locality, because model error varies by place, and validity, which depends on how places entered the data. The five tiles recur in Figures~\ref{fig:design} and~\ref{fig:overview}; dots mark observed places, and in the last tile a dashed line separates the training region from a shaded new region, whose dots are random audits. Base map: U.S. Census Bureau TIGER/Line 2023.}
\label{fig:problem}
\end{figure}

Models fitted to geographic data map an outcome, and often an explanation of the prediction, at every place from observations at only some of them. Geographic data follow the first law of geography, that ``near things are more related than distant things'' \citep{tobler1970}. In statistical terms this is spatial dependence, a covariance between the outcomes at two places that decays with the distance between them. Some models use it to let observed places inform unobserved ones, as kriging does, and others predict from covariates alone; either way, the observations are not independent replicates. The maps are then consulted where nothing was observed, for instance to judge whether air pollution at an unmonitored site exceeds a health standard or whether an unvisited lake is eutrophic, so each mapped value needs a statement of how far it may be from the truth: an interval for a predicted outcome, and a joint box for an explanation vector whose entries are read together. This paper asks when such statements deserve trust, that is, when the stated ranges contain the true values at the stated rate where the map is used, and how to guarantee it (Figure~\ref{fig:problem}).

Two properties are needed, and geography shapes both. The ranges must be local because of spatial heterogeneity, the second law of geography \citep{goodchild2004}: relationships between variables change from place to place \citep{anselin1988,brunsdon1996}. Statistically, the conditional distribution of the outcome given the covariates varies with location, and so does that of a model's error, so a range calibrated over the whole map is too wide in some places and too narrow in others. The ranges must also be valid for the places being mapped. Ranges calibrated on observed places carry over to unobserved ones only when the two are exchangeable, as under random sampling, but the observations have a geography of their own (Figure~\ref{fig:problem}(c)): the probability $\pi_i$ that place $i$ is observed varies over space, is known only when a design set it, and may depend on the outcome. Exchangeability then fails, or holds only after reweighting, when some places were more likely to be sampled, when whole clusters were sampled together, when monitors were sited where access was easy, or when the map extends to a region with no observations. Sometimes the analyst sets the design, as when choosing which houses to explain; for a network sited for monitoring needs, only new randomized data, such as an audit, can supply one. Whether an uncertainty map deserves trust is therefore a property of the observation process, not only of the model.

Existing approaches answer the question under assumptions about either the field or the sample. Model-based geostatistics derives uncertainty from a model of the spatial field \citep{digglegiorgi2016,datta2016,zhandatta2024}; its statements hold when that model is correct and, when the sampled locations carry information about the field, when the way they were chosen is modeled correctly as well \citep*{diggle2010}, conditions hard to check for uneven samples. Design-based inference instead takes validity from the randomization that selected the sample, treating the field as fixed, whatever its spatial dependence \citep{degruijter1990,barrios2012}, and underlies spatially balanced surveys \citep{stevens2004}, design-based maps of finite populations of spatial units \citep*{fattorini2017} and the validation of digital maps \citep*{brus2011}. Its precision statements are mostly asymptotic and concern totals, point maps or the error of individual predictions \citep*{zhang2025}, not a calibrated range at each mapped place.

Conformal prediction removes the need for a model of the field, giving ranges with finite-sample coverage under exchangeability alone \citetext{\citealp*{vovk2005}; \citealp{lei2018}}. For spatial data, \citet*{mao2024} showed that exchangeability depends on how the locations were sampled, and \citet{sensaha2026} obtain exact coverage when a working covariance is correct. Geographic conformal methods add locality by weighting calibration residuals by proximity to the target place, and extend this to similarity in covariates and to explanations of machine learning models \citetext{\citealp*{lou2025}; \citealp{lou2025geoxcp}; \citealp{luo2026}}; they are built for random and dense observations, and kernels centered at the target can lose marginal coverage \citep{guan2023,hore2025}. Weighted conformal prediction \citep{tibshirani2019} and its finite-population versions \citep*{guibarberma2023,wieczorek2023} bring known inclusion probabilities into the calibration, but not locality, nor the explanations and decisions over many places that geographic analyses produce.

The question therefore remains open for the observation processes that produce geographic data: which of them support an uncertainty map both local and valid, how much coverage the published geographic methods lose when observations are not random and dense, and whether one calibration can certify explanations and decisions about many places at once.

We answer these questions with one principle: the observation process supplies validity, and neighbors supply locality. GeoUniCP keeps one split-and-score construction across observation processes and outputs. The target fixes the score, and the observation process fixes the exchange distribution over the calibration and target places: equal weights for a random sample or an audit, odds $(1-\pi_i)/\pi_i$ for known inclusion probabilities $\pi_i$, and whole clusters, with an atom, for a cluster sample. Because the randomness then lies in which places were observed, not in the field, intervals and joint boxes reach nominal coverage on average over the unobserved places in finite samples, for any fixed field and hence under any spatial dependence; for samples of whole clusters the guarantee bounds expected misses relative to expected targets, and screening controls the false discovery rate under fixed-weight designs. Locality enters only through the score, built from kriged residuals, and a randomized kernel \citep{hore2025}, so a poor model costs width, not coverage. When sites carry no usable randomness, no distribution-free guarantee exists; GeoUniCP reports diagnostics, and a small random audit restores validity.

This answer rests on four contributions. (a) For each observation process in Figure~\ref{fig:problem}(c) we give the exchange distribution and a finite-sample guarantee, including a cluster atom for clusters drawn with unequal probabilities, and, without usable randomness, diagnostics and an audit budget from the exact coverage law of a simple random audit \citep{marques2025}. (b) We show that the published geographic conformal methods are settings of the framework and bound the coverage gap of kernels centered at the target by a total variation distance, which identifies what drives their loss of coverage (Section~\ref{sec:special}). (c) We extend one calibration to both geographic tasks: screening of all unobserved places with false discovery rate control under fixed-weight designs for predictions, and joint boxes for explanation vectors (Section~\ref{sec:beyond}). (d) We test the answer on benchmark maps, where every value is known, and apply it to three questions: when an unvisited lake in the U.S. National Lakes Assessment can be assigned a trophic class, how many stations to audit before a PM2.5 model transferred to western China can be used, and when the sign of the location contribution to a Seattle house price can be reported together with the rest of its explanation. We provide open-source software.

\section{Data and Study Design}
\label{sec:data}

\subsection{Study areas}
\label{sec:real}

The 2017 National Lakes Assessment of the U.S. Environmental Protection Agency sampled lakes with unequal inclusion probabilities. Models built from watershed metrics can map lake condition at every lake; the questions are whether their ranges are valid for the target population, including the lakes that could not be sampled, and whether they are narrow enough to classify an individual lake. China's national PM2.5 network was sited for monitoring needs, not at random, and is sparse in the west. The questions there are how far the uncertainty statements can be trusted at the sparse western stations, whether a model calibrated in the east can be used in the west, and which stations' May means exceed a reference threshold. The network has no usable randomness for unmonitored places, but random splits of its stations and random audits within the west do. In neither of these two can coverage be checked against the truth everywhere it matters, so the claims they rely on are first tested where the truth is known. The third asks whether location raises or lowers the modeled price of each Seattle house when only a random sample is explained.

\subsection{Research questions}
\label{sec:questions}

\begin{figure}[tbp]
\centering
\includegraphics[width=\textwidth]{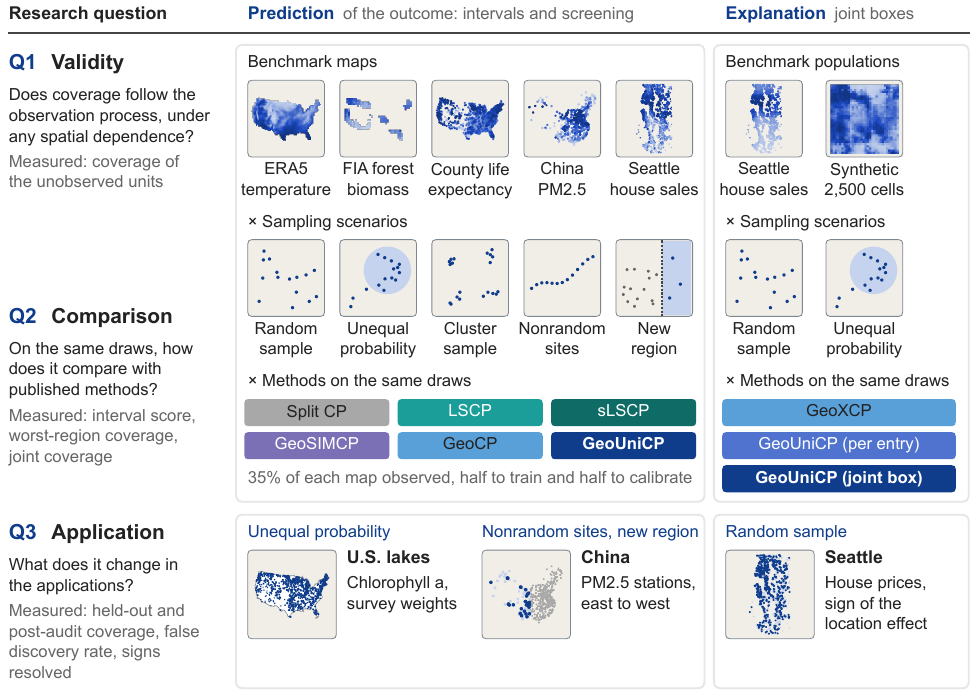}
\caption{Research questions for predictions and explanations, and the data that answer them. Predictions: five benchmark maps whose values are known everywhere (tiles show the data, darker for larger values), each sampled under five scenarios and analyzed by six methods on the same draws; every combination observes about 35\% of the map, uses half of the observed units to train and half to calibrate, and is replicated 200 times (sLSCP 50 times on ERA5 and FIA); ERA5 and FIA enter as subpopulations of 12,000 units. Explanations: two benchmark populations whose explanations are known everywhere (tiles show the location entry), explained at 600 houses chosen at random or 500 cells chosen at random or with unequal probabilities. Each study area is labeled by its observation process; dot area grows with the survey weight, the largest PM2.5 dots are randomly audited stations, and the darker houses are explained.}
\label{fig:design}
\end{figure}

Geographic analyses map two kinds of quantity (Figure~\ref{fig:problem}): predictions of the outcome, with intervals and screening, and explanations of a model's predictions, with joint boxes. For each task we ask three questions (Figure~\ref{fig:design}). Question 1, validity, asks whether coverage follows the observation process, whatever the spatial dependence. Question 2, comparison, asks how much locality and efficiency GeoUniCP keeps against published methods on the same draws. Question 3, application, asks what respecting the observation process changes in the applications. The first two require coverage to be computed exactly, so the observation processes of Figure~\ref{fig:problem}(c) are imposed on benchmark data, where every value is known. The tasks differ in who sets the observation design: surveys and monitoring networks for predictions, with designs that may be unequal, clustered or nonrandom, and the analyst for explanations, who can choose the units to explain at random or with known probabilities, so two observation designs suffice for this task.

\subsection{Benchmark maps}
\label{sec:maps}

The benchmark maps for predictions are real, so that the conclusions concern geographic data rather than a convenient model, and varied, so that they do not hinge on one outcome or one strength of spatial dependence (Table~\ref{tab:data}).

\begin{table}[tbp]
\caption{Benchmark maps and the lake survey.}
\label{tab:data}
\centering
\footnotesize
\renewcommand{\arraystretch}{1.15}
\begin{tabularx}{\textwidth}{@{}>{\hsize=0.85\hsize}Y>{\hsize=1.25\hsize}Y>{\hsize=1.0\hsize}Y>{\hsize=1.0\hsize}Y>{\hsize=0.9\hsize}Y@{}}
\toprule
Map & Units & Outcome & Predictors & Source \\
\midrule
ERA5 temperature & 12,000 of 83,731 cells (0.1$^\circ$), conterminous U.S. & 2~m air temperature & 9 other ERA5 fields & \citet{hersbach2020} \\
FIA forest biomass & 12,000 of 28,424 plots, ten states & Total live-tree biomass (Mg/ha) & 12 plot and site attributes & USDA Forest Service FIA \\
County life expectancy & 1,548 counties & Life expectancy at 40, men, lowest income quartile & Income ratio to the state median, a diversity index and five race shares & \citet{chetty2016}; GeoDa Center \\
China PM2.5 & 1,415 national stations, May 2018 & Monthly mean PM2.5 ($\mu$g/m$^3$) & 13 meteorological, satellite and elevation covariates & CNEMC; ERA5; MODIS; ETOPO1 \\
Seattle house sales & 3,000 sales, 2014--15 & $\log_{10}$ price & 8 house attributes & King County sales via \citet{li2024} \\
NLA 2017 lakes (application) & 1,005 sampled lakes; 1,329 target lakes not sampled & $\log_{10}$ chlorophyll a & 81 LakeCat metrics for catchment and watershed; lake area, perimeter, elevation & U.S. EPA; \citet{hill2018} \\
\bottomrule
\end{tabularx}
\end{table}

\subsection{Sampling scenarios, methods and evaluation measures}
\label{sec:sampling}

Each sampling scenario reproduces one observation process of Section~\ref{sec:intro} and observes about 35\% of a map, with half of the observed units used to train the model and half to calibrate it. The random sample is a simple random sample, under which observed and unobserved units are exchangeable. Unequal probability is a Poisson sample with inclusion probability proportional to the exponential of a map-specific accessibility score, such as low elevation or closeness to the city center, truncated to $[0.05, 0.6]$, so that easily reached places are sampled up to twelve times as often as remote ones. The cluster sample is a simple random sample of 35\% of the clusters, such as counties for FIA or cities for PM2.5 (Supplementary Material S6). Nonrandom sites are the 35\% of units with the largest accessibility score plus noise, standing for a convenience sample or a network sited where access was easy; the inclusion probabilities must then be estimated. A new region is a sample drawn outside one held-out region, plus 10 to 100 randomly audited units of that region.

For Question 2, six methods are applied to the same draws: split conformal prediction (split CP), LSCP and its smoothed version sLSCP \citep*{mao2024}, GeoSIMCP \citep{luo2026}, GeoCP \citep*{lou2025} and GeoUniCP, each tuned on the training half only, except sLSCP, which is run with its authors' package and tuned on calibration units (Supplementary Material S4). Every combination of map and scenario is replicated 200 times at $\alpha = 0.1$, and 50 times for sLSCP on ERA5 and FIA; simulated fields that vary the strength of spatial dependence follow their own protocol (Supplementary Material S3).

\label{sec:measures}For Question 1, we average the covered fraction over replicates with unobserved units and also pool target counts across cluster replicates (Supplementary Material S6). We required coverage in each setting with a guarantee to reach 0.90 minus two Monte Carlo standard errors. For Question 2, we compare the worst-covered predefined region (Supplementary Material S2) and efficiency, split CP's interval score \citep{gneitingraftery2007} divided by the method's. For Question 3 we report coverage on held-out lakes (design-weighted) and stations, coverage after audits, and the false discovery rate and power of screening.

\section{The GeoUniCP Framework}
\label{sec:framework}

Formally, GeoUniCP instantiates the partial-information view of \citet{barbertibshirani2025}, with the exchange distribution supplied by the observation process; the geographic content is which observation processes supply it and how locality is added without breaking it. Figure~\ref{fig:overview} summarizes the procedure; proofs are in Supplementary Material S1.

\begin{figure}[tbp]
\centering
\includegraphics[width=\textwidth]{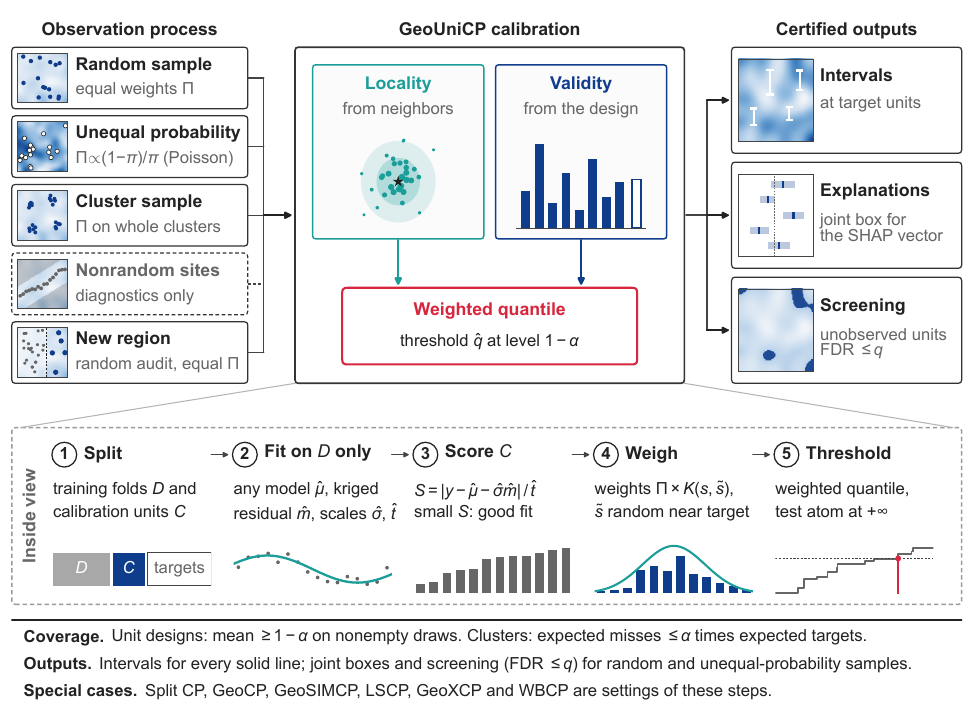}
\caption{Overview of GeoUniCP. Left: the observation process supplies the exchange distribution $\Pi$, with diagnostics for nonrandom sites (dashed). Center: the score and optional randomized kernel supply locality. Right: design-weighted quantiles give intervals or joint boxes, and design-weighted p-values support screening under fixed-weight designs. Bottom: the model, kriged residuals and scales are fitted on the training fold. Table~\ref{tab:designs} gives the guarantee for each design. Icons are schematic.}
\label{fig:overview}
\end{figure}

\subsection{Finite population, observation design and coverage target}
\label{sec:setup}

Let $U=\{1,\dots,N\}$ be a finite population with fixed locations $s_i$, covariates $x_i$ and outcomes $y_i$. The observed set $L\subseteq U$ follows a known design $P(L=S)$ that may depend on locations and covariates but not outcomes. GeoUniCP splits $L$ into a training fold $D$ and calibration units $C$, then returns $\hat C_j$ for each $j$ in the target set $T=U\setminus L$. For unit-level designs the coverage target is
\begin{equation}
\label{eq:target}
\mathbb{E}\Bigl[\frac{1}{|T|}\sum_{j\in T}\mathbf{1}\{y_j\in\hat{C}_j\}\,\Bigm|\,T\ne\emptyset\Bigr]\geq 1-\alpha,
\end{equation}
when $P(T\ne\emptyset)>0$. The expectation is over sampling, the split and any kernel randomization, with the map fixed. Empty draws produce no intervals. Equivalently, the unconditional mean miss fraction is bounded by $\alpha P(T\ne\emptyset)$ when the fraction is set to zero on empty draws. The guarantee averages over possible target sets and their units. Pointwise coverage requires stronger assumptions \citep{vovk2012,foygelbarber2021}.

\subsection{Validity from the observation process}
\label{sec:validity}

Conformal prediction calibrates a score $S(x, y)$, larger when $y$ is less plausible at $x$, on units whose scores are exchangeable with the target's \citetext{\citealp*{vovk2005}; \citealp{lei2018}}; in a finite population this exchangeability is a property of the observation process. For the training fold $D$, a set $A \subset U\setminus D$ and $k \in A$, let
\begin{equation}
\label{eq:exchange}
\Pi(k\mid A)=\frac{P(C=A\setminus\{k\}\mid D)}{\sum_{l\in A}P(C=A\setminus\{l\}\mid D)}.
\end{equation}
Given that the calibration units together with one target unit form $A$, $\Pi(k\mid A)$ is the probability that $k$ is the unobserved member; we call $\Pi$ the exchange distribution of the observation process. For the random observation processes of Figure~\ref{fig:problem}(c), $\Pi(k\mid A)$ is proportional to a fixed weight $w_k$ of each unit, or of each cluster when whole clusters are sampled. The threshold for target $j$ is the $(1-\alpha)$ quantile $\hat{q}_j$ of the distribution that puts mass proportional to $w_i$ on each calibration score $S_i$, $i\in C$, and to $w_j$ on $+\infty$ ($\hat{q}_j=+\infty$ when this atom alone exceeds $\alpha$); GeoUniCP returns $\hat{C}_j=\{y : S(x_j, y)\leq\hat{q}_j\}$.

The weights follow from \eqref{eq:exchange}.

\begin{itemize}
\item \textbf{Random sample.} A simple random sample, or a random split of a fixed set of units, gives equal weights.
\item \textbf{Unequal probability.} A Poisson sample with known inclusion probabilities $\pi_i$ gives $w_i=(1-\pi_i)/\pi_i$ \citep*{guibarberma2023}; the odds, rather than $1/\pi_i$, target the unobserved units. Conditional Poisson samples, and any design whose probabilities can be computed, give weights through \eqref{eq:exchange}; a stratified simple random sample gives equal weights within strata \citetext{Table~\ref{tab:designs}; \citealp{wieczorek2023}}. Equal inclusion probabilities recover the random sample.
\item \textbf{Cluster sample.} When whole clusters enter the sample, exchange between single units is degenerate, because a unit's cluster mates are observed if and only if it is. Exchange then operates on whole clusters, with equal weights for a simple random sample of clusters and cluster odds for a Poisson sample of clusters; clusters of one unit recover unit sampling.
\item \textbf{New region.} A simple random sample of audited units within a region gives equal weights over the audited units and the region's unaudited units, whatever model was trained elsewhere.
\end{itemize}

Spatial dependence, which makes nearby units alike, does not break this exchangeability, because exchangeability concerns the observation process, not the field.

\begin{theorem}[Validity under any spatial dependence]
\label{thm:validity}
Under a known unit-level design independent of outcomes, suppose $\Pi(k\mid A)\propto w_k$ (within the target's stratum for stratified sampling). Use a random split with training size fixed by the observed sample size, separately by stratum when applicable. Fix the score, kernel family and tuning given the training fold, allowing covariates and locations of all units. Then \eqref{eq:target} holds for every fixed map under any spatial dependence.
\end{theorem}

Theorem~\ref{thm:validity} answers the first open question of Section~\ref{sec:intro}: an uncertainty map is valid whenever its observation process has usable randomness and the calibration uses it.
\begin{enumerate}
\item For distinct scores, the upper coverage bound in Supplementary Material S1 depends on the largest exchange mass. An interval is infinite if its target atom exceeds $\alpha$.
\item Theorem~\ref{thm:validity} is the design instance of Theorem 2 and Remark 2 of \citet{barbertibshirani2025}; it recovers \citet*{guibarberma2023} for Poisson and conditional Poisson samples and \citet{wieczorek2023} for stratified samples; for a random sample it is the finite-population counterpart of conformal validity at randomly sampled locations \citep*[Theorem 1]{mao2024}. The exchange distribution \eqref{eq:exchange} has the form of the weights of \citet{prinster2024}, with the randomness of the design in place of a data distribution.
\end{enumerate}

Cluster samples need one more step, because their weights live on clusters while the map is made of units.

\begin{theorem}[Clusters drawn with unequal probabilities]
\label{thm:cluster}
Sample whole clusters by simple random sampling or Poisson sampling with known cluster inclusion probabilities $\pi_g$. Randomly split the sampled clusters into whole-cluster folds, with training size fixed by the number sampled, and fix the score given the training fold. For a target unit $u$ in an unsampled cluster $g$ of size $m_g$, use the $(1-\alpha)$ quantile of calibration scores, each weighted by its cluster weight $w_{g'}$, and an atom of mass $w_gm_g$ at $+\infty$. Here $w_g=1$ for simple random sampling and $(1-\pi_g)/\pi_g$ for Poisson sampling. Then $\mathbb{E}\sum_{u\in T}\mathbf{1}\{y_u\notin\hat C_u\}\leq\alpha\mathbb{E}|T|$, for any dependence within and between clusters.
\end{theorem}

For $\mathbb{E}|T|>0$, Theorem~\ref{thm:cluster} bounds expected misses divided by expected target units. Equivalently, it weights the per-draw miss fraction by $|T|$. This reduces to \eqref{eq:target} when $|T|$ is a fixed positive count. With equal cluster sizes and weights, at least nine calibration clusters are needed for a finite interval at $\alpha=0.1$. The equal-probability case is related to hierarchical conformal prediction \citep*{dunn2023,leebarberwillett2023}. \citet[Section~3.4]{wieczorek2023} left unequal probabilities open. The benchmarks use simple random samples of clusters.

\subsection{Locality and efficiency}
\label{sec:locality}

Locality must be added without touching validity. Theorem~\ref{thm:validity} leaves score and kernel free if they are fixed given the training fold; GeoUniCP uses this in three ways.

\paragraph{The score.} The default score is a regression-kriged residual: a learner's out-of-fold residuals on the training fold are kriged from nearby training units and rescaled, optionally with residual quantiles; the kriging, and then the quantiles, are each kept only if they improve a cross-fitted interval score there; otherwise it is the studentized residual $|y-\hat{\mu}(x)|/\hat{\sigma}(x)$ (Supplementary Material S5). Spatial dependence narrows intervals instead of validating them, as in model-assisted survey sampling \citep*{sarndal1992}.

\paragraph{The randomized kernel.} A kernel lets nearby calibration units count more. Following \citet{hore2025}, each target $j$ gets a random center $\tilde{s}_j=s_j+h_j\xi_j$ with $\xi_j\sim N(0,I_2)$; the weight of calibration unit $i$ is multiplied by the Gaussian kernel $K_{h_i}(\tilde{s}_j-s_i)$ with bandwidth $h_i$, and the atom by $K_{h_j}(\tilde{s}_j-s_j)$. The bandwidths widen where the training fold's design weight is sparse (Supplementary Material S5). Because the center is random and each unit's kernel is a density in its own bandwidth, Theorem~\ref{thm:validity} holds as stated, whereas a kernel fixed at the target, as in GeoCP, does not have this property (Section~\ref{sec:special}).

\paragraph{Calibration by group.} For groups fixed before calibration, restrict $\Pi$ to the target unit's group, as in Mondrian conformal prediction \citep*{vovk2005}. This gives the ratio guarantee within each group under the known unit-level design. A simple random split also gives \eqref{eq:target} conditional on the group having targets (Supplementary Material S1). We use regions, terciles of $\pi$ or lake-area classes as groups and write these variants GeoUniCP (by region), GeoUniCP (by tercile) and GeoUniCP (by lake area).

On the benchmark maps, the cluster, new-region and nonrandom settings use the weighted quantile without the randomized kernel, so locality there comes from the score alone. Algorithm S5.1 in Supplementary Material S5 states the steps in full.
\subsection{Published geographic methods as special cases}
\label{sec:special}

The same view explains when the published geographic methods can be trusted, the second open question of Section~\ref{sec:intro}. They are settings of these steps (Supplementary Material S12 gives the correspondence): GeoCP \citep*{lou2025}, GeoSIMCP \citep{luo2026} and GeoXCP \citep{lou2025geoxcp} weight calibration residuals by a kernel centered at the target, LSCP \citep*{mao2024} gives equal weights to the target's $k$ nearest calibration units, and WBCP \citep{lou2026wbcp} uses estimated covariate-shift weights. A kernel centered at the target changes with the target, so it is not an exchange distribution and Theorem~\ref{thm:validity} does not apply; such kernels cover when nearby units are locally exchangeable, the setting GeoCP was designed for and where \citet*{mao2024} prove LSCP asymptotically valid, but can otherwise lose marginal coverage \citep{guan2023,hore2025}. The next result bounds how much.

\begin{theorem}[Coverage gap]
\label{thm:gap}
Given $T\ne\emptyset$, draw $J$ uniformly from $T$, set $A=C\cup\{J\}$, and write $\nu$ for the conditional law of $(D,A)$ and $\Pi$ for the true exchange distribution. Suppose the scores are fixed given $D$ and the cutoff for target $k$ is at least the $(1-\alpha)$ quantile under weights $\mu_k$, placing any weight on $k$ at $+\infty$. Then the conditional mean miss fraction is at most $\alpha+\mathbb{E}_\nu[\max_{k\in A}d_{\mathrm{TV}}(\Pi(\cdot\mid A),\mu_k)]$. With a common distribution $\tilde{\Pi}(\cdot\mid A)$ for the whole set, the bound is $\alpha+\mathbb{E}_\nu[d_{\mathrm{TV}}(\Pi(\cdot\mid A),\tilde{\Pi}(\cdot\mid A))]$.
\end{theorem}

Theorem~\ref{thm:gap} is an upper bound, so it does not say that GeoCP fails; GeoCP covers close to its target under random, dense sampling (Section~\ref{sec:pred}). The bound grows as the kernel narrows and as sampling becomes more uneven, but for narrow kernels it can exceed one. The result specializes the total-variation bounds of \citet{barber2023} and \citet{barbertibshirani2025}, its second part contains the gap of \citet{leicandes2021} for estimated weights, and it points to two remedies that keep locality: randomize the kernel's center, or move locality into the score.

\subsection{Explanations and screening}
\label{sec:beyond}

Maps also serve explanations and decisions over many places, the third open question of Section~\ref{sec:intro}; both use the same calibration once the score fits the question. \citet*{mao2024} left statements about many locations open; screening controls their false discovery rate.

\paragraph{Explanations.} Let $\phi_i\in\mathbb{R}^d$ be the declared explainer's output at unit $i$, for example the exact TreeSHAP vector of a fixed model, computed only at the units of $L$ because, as in GeoXCP, explaining every unit is too costly. Since a statement about one entry is of little use unless the other entries are covered at the same time, we take the score $S_i=\max_r|\phi_{ir}-\bar{\phi}_{ir}|/t_{ir}$, with centers $\bar{\phi}_i$ and scales $t_i\in\mathbb{R}^d$ fitted on the training fold.

\begin{proposition}[Joint box for an explanation vector]
\label{prop:box}
Under Theorem~\ref{thm:validity}, the box $B_j=\prod_r[\bar{\phi}_{jr}-\hat{q}_j t_{jr},\,\bar{\phi}_{jr}+\hat{q}_j t_{jr}]$ has mean joint coverage at least $1-\alpha$ in the sense of \eqref{eq:target}, with coverage defined by $\phi_j\in B_j$.
\end{proposition}

The event $\phi_j\in B_j$ is equivalent to $S_j\leq\hat q_j$. We apply the max-studentized construction \citep*{diquigiovanni2022} to whole explanation vectors \citep*{alkhatib2024} under the observation design (Section~\ref{sec:expl}).

\paragraph{Screening.} To screen all unobserved places for $y_j>c_j$ with fixed thresholds, GeoUniCP ranks the clip scores of \citet{jincandes2023}, breaking ties by permanent unit ID. It computes weighted conformal p-values \citep{jincandes2026wcs} and conditionally calibrates Benjamini--Hochberg (BH) on each set $A$, following \citet{leeren2024}. The resulting CC-wBH controls the false discovery rate at $q$ under any spatial dependence when units have fixed exchange weights, as under Poisson, conditional Poisson and simple random sampling, or within strata (Theorem S8.1). Under simple random sampling, its uniform and greedy allocations at $\gamma=1$ recover BH on the same p-values (Supplementary Material S8). Running BH separately in each region and pooling the rejections does not control the overall rate.

\subsection{Nonrandom sites: diagnostics and random audits}
\label{sec:nonrandom}

When sites were chosen for convenience or by monitoring needs, $L$ has no known law, and no distribution-free procedure can be valid, because a deterministic sample leaves the outcomes of the unobserved units unconstrained (Supplementary Material S1). GeoUniCP therefore reports diagnostics instead of a guarantee (Supplementary Material S7): it weights by estimated inclusion probabilities $\hat{\pi}$, withholds a finite interval where $\hat{\pi}$ falls below the sample's first percentile, reports how well the sample overlaps the map, and offers a sensitivity parameter $\Gamma$, the worst case over weights within a factor $\Gamma$ of the estimates \citep*{jinrencandes2023}.

Take a simple random audit without replacement of $n$ among $n+m$ regional units with $m>0$. Fix the score before the audit and use a common unweighted cutoff, the $k$th audited order statistic for $k=\lceil(n+1)(1-\alpha)\rceil$, with no refitting or kernel. For distinct scores the covered count is exactly beta-binomial with parameters $m$, $k$ and $n+1-k$ when $k\le n$ \citep{vovk2012,marques2025}. It is $m$ when $k=n+1$ and the cutoff is $+\infty$. Fixed tie-breaking gives the exact law for rank-based inclusion. Including all boundary ties gives a conservative lower-tail bound. For audit planning on a fixed frame of size $N$, evaluate the tail with $m=N-n$ at each candidate $n$ (Supplementary Material S9).

Table~\ref{tab:designs} collects the answer of this section.

\begin{table}[tbp]
\caption{What each observation process supplies. $\Pi$ is the exchange distribution on the calibration set plus one target, or the corresponding set of clusters. $\pi_i$ is unit $i$'s inclusion probability.}
\label{tab:designs}
\centering
\footnotesize
\renewcommand{\arraystretch}{1.15}
\begin{tabularx}{\textwidth}{@{}>{\hsize=0.85\hsize}Y>{\hsize=1.15\hsize}Y>{\hsize=1.3\hsize}Y>{\hsize=0.7\hsize}Y@{}}
\toprule
Observation process & Exchange distribution $\Pi$ & Guarantee & Outputs \\
\midrule
Random sample (simple random sample, or a random split of a fixed set of units) & Equal weights & Theorem~\ref{thm:validity}: mean covered fraction $\geq 1-\alpha$ given nonempty targets & Intervals; joint boxes (Proposition~\ref{prop:box}); screening (Theorem S8.1) \\
Unequal probability ($\pi_i$ known) & Poisson: $(1-\pi_i)/\pi_i$. Conditional Poisson: odds of the working probabilities. Stratified simple random sample: equal weights within the target's stratum & Theorem~\ref{thm:validity} (within strata for stratified samples) & Intervals; joint boxes; screening (Theorem S8.1) \\
Cluster sample (simple random or Poisson sample of clusters) & Whole clusters, with equal weights or cluster odds, and a cluster atom & Theorem~\ref{thm:cluster}: expected miscovered units $\leq\alpha\times{}$expected target units, for the units of unsampled clusters & Intervals \\
Nonrandom sites (convenience samples, fixed networks) & None; estimated $\hat{\pi}$ with an overlap gate & None. Diagnostics: overlap, Kish effective sample size, the gap of Theorem~\ref{thm:gap} where computable; sensitivity parameter $\Gamma$ & Intervals where not gated \\
New region with a simple random audit & Equal weights among the region's units & Theorem~\ref{thm:validity} for the region; audit tails under the conditions of Section~\ref{sec:nonrandom} & Intervals \\
\bottomrule
\end{tabularx}
\end{table}

\section{Predictions: Intervals and Screening}
\label{sec:pred}

Sections~\ref{sec:predcov} and~\ref{sec:predcomp} test the claim of Table~\ref{tab:designs}, and its cost, on the benchmark maps of Table~\ref{tab:data}, where coverage can be computed exactly. The sampling scenarios are imposed on purpose, as stress tests, so that the inclusion probabilities, clusters and held-out regions are known, as the guarantees require. Monte Carlo standard errors of mean coverage were at most 0.004 in the settings with a guarantee and at most 0.012 for nonrandom sites. Sections~\ref{sec:lakes} and~\ref{sec:pm25} turn to the two applications, with all ranges at $\alpha = 0.1$.

\subsection{Coverage follows the observation process}
\label{sec:predcov}

\begin{figure}[tbp]
\centering
\includegraphics[width=\textwidth]{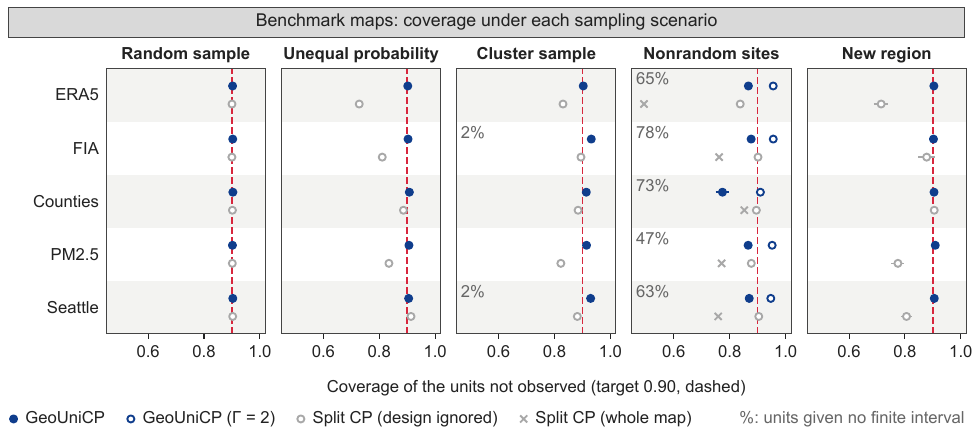}
\caption{Coverage of the unobserved units on the five benchmark maps under the five sampling scenarios of Figure~\ref{fig:design} (35\% observed, 200 replicates per cell); the dashed line marks the 0.90 target. Points are mean coverage with 95\% Monte Carlo intervals (for cluster samples, the ratio form of Theorem~\ref{thm:cluster} agrees to within 0.0005; Supplementary Material S6); percentages give the share of units with no finite interval. Split CP ignores the design: within a cluster sample it splits units at random, and in a new region it calibrates on the source without an audit. For nonrandom sites, both methods are evaluated on the units that GeoUniCP does not withhold; open circles show GeoUniCP with $\Gamma = 2$, and crosses split CP over the whole map.}
\label{fig:validity}
\end{figure}

If validity comes from the observation process, GeoUniCP should meet its target under every scenario that has usable randomness, and a method that ignores the observation process should lose coverage wherever the places it rarely samples are places where the model errs. The first prediction held without exception: all 20 settings with a guarantee met the criterion, with GeoUniCP's coverage of the unobserved units between 0.902 and 0.932 (for cluster samples, the ratio form of Theorem~\ref{thm:cluster}; Figure~\ref{fig:validity}).

The second prediction held as well, with a cost that depended on the map. Under unequal probability, split CP covered 0.728 (ERA5) to 0.914 (Seattle) of the unobserved units, and the shortfall sat where the sample was thin: among the third of units with the lowest inclusion probabilities, split CP covered as little as 0.518, against 0.894 to 0.917 for GeoUniCP (Supplementary Material S3). Ignoring the design is costly when model error is larger where the design rarely samples, and nearly free when it is not, as for Seattle. An ablation on the same draws separates the parts (Supplementary Material S3). The design weights supplied the validity: every weighted variant met the criterion on every map, weighted split CP included (0.900 to 0.912), whereas every unweighted variant, GeoUniCP's score included (0.887 to 0.898), fell short on the four maps other than Seattle. In the least-sampled third, the weights and the score complemented each other.

Under cluster sampling, with clusters drawn by simple random sampling, splitting units at random ignores the clustering, and split CP covered 0.823 to 0.895. Splitting by cluster restored coverage on its own (0.895 to 0.901), and the cluster atom of Theorem~\ref{thm:cluster} added the finite-sample margin, with infinite intervals for 2.4\% of FIA and 2.0\% of Seattle units.

Source-only calibration covered 0.715 (ERA5) to 0.905 (county map) of the held-out region's units. With calibration on 10 to 100 random audits of that region, GeoUniCP and split CP covered 0.902 to 0.909, averaged over audit sizes, consistent with Theorem~\ref{thm:validity} for scores fixed before the audit.

Because each map has only one dependence structure, simulated populations of 2,500 cells with weak or strong residual dependence complete the test (Figure S3.1 in Supplementary Material S3): using the design gave mean coverage between 0.895 and 0.913 under every probability design and both levels of dependence, whereas ignoring it gave as little as 0.841, and stronger dependence cost more than 0.01 of coverage only where the design was ignored.

Nonrandom sites test the other side of the claim: estimated inclusion probabilities did not supply a guarantee (Section~\ref{sec:nonrandom}). GeoUniCP withheld a finite interval from 47\% to 78\% of the unobserved units and, on the rest, covered 0.774 to 0.877, below split CP on the same units (0.838 to 0.904) in four of the five maps. The diagnostics flagged the problem (Kish effective sample sizes of about 5 to 40, and weight gaps of 0.22 to 0.42, computable here because the true weights are known), whereas split CP covered as little as 0.493 of the whole map without any warning; $\Gamma = 2$ brought GeoUniCP's coverage on the rest to 0.910 to 0.956. Section~\ref{sec:pm25} shows the remedy, a random audit.

The answer to Question 1 is therefore positive: coverage followed the observation process, under weak and strong spatial dependence, and failed exactly where the observation process had no usable randomness or was ignored.

\subsection{Locality and efficiency compared with published methods}
\label{sec:predcomp}

\begin{figure}[tbp]
\centering
\includegraphics[width=\textwidth]{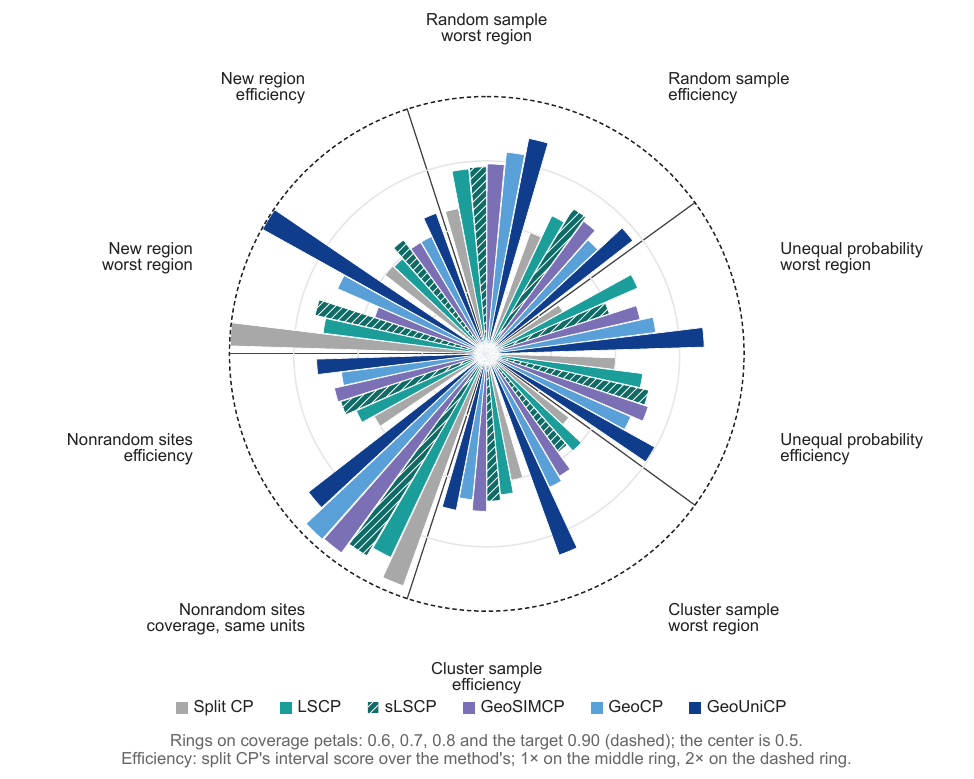}
\caption{Comparison of six methods on the draws of Figure~\ref{fig:validity}. Each sampling scenario has two axes, averaged over the five maps: coverage of the worst-covered region, and efficiency, defined as split CP's interval score divided by the method's (geometric mean over maps of the median paired ratio). Longer petals are better; within each axis, the petals run clockwise in the order of the legend. For nonrandom sites, coverage is computed for every method on the units that GeoUniCP does not withhold. In a new region, GeoUniCP and split CP calibrate on the audited units alone; the other methods add the audited units to their calibration pool. Outside the cluster settings, GeoUniCP's intervals were infinite for at most 0.14\% of units; under cluster sampling the efficiency comparison leaves out the 2.4\% (FIA) and 2.0\% (Seattle) of units whose interval was infinite. sLSCP, run on 50 replicates of ERA5 and FIA, gives no finite interval far from every calibration unit, for at most 3.9\% of the compared units.}
\label{fig:rose}
\end{figure}

A guarantee is useful only if it keeps the locality that makes a map informative. Figure~\ref{fig:rose} reports, for each scenario and averaged over the five maps, the coverage of the worst-covered region and the efficiency relative to split CP (Section~\ref{sec:measures}).

Locality held best under GeoUniCP. Under random, unequal-probability and cluster sampling, its worst-region coverage was the highest (0.841, 0.838 and 0.832), followed by GeoCP (0.815, 0.765 and 0.729), while split CP, with one width for the whole map, had the lowest (0.730, 0.635 and 0.662). In a new region, GeoUniCP and split CP, both calibrated on the audit, tied at 0.899, whereas the four published methods, which add the audited units to a calibration pool drawn from the source, reached 0.683 to 0.773.

Nor did the guarantee cost efficiency relative to the published methods. GeoUniCP was the most efficient method under every scenario, with efficiencies of 1.35, 1.41, 1.18, 1.25 and 1.12 for the five scenarios in turn, against 0.99 to 1.25 for the published methods. The gain came from the score, not from the weights or the kernel (Supplementary Material S3), and mostly on ERA5, through kriging, and on FIA, through the learned scale and residual quantiles (interval scores 0.42 to 0.95 times split CP's); on the county, PM2.5 and Seattle maps the two were close, and in five of the 25 settings GeoUniCP was no better than split CP (interval-score ratios 1.000 to 1.091).

Map by map, under random and unequal-probability sampling GeoUniCP had a lower interval score than split CP, LSCP, GeoSIMCP and GeoCP on every map (Supplementary Material S3); on 16 further tasks it also had a lower average interval score than regression kriging and the local quantile method of \citet{jiangxie2026}, also called LSCP, and kept the highest worst-region coverage under three other base learners (Supplementary Material S4). sLSCP was the most efficient method on the county and PM2.5 maps under every scenario, and on ERA5 under cluster sampling and in a new region, so that without FIA it led on average under every scenario except unequal probability; but over the five maps it covered 0.854 to 0.903 under random sampling and 0.811 to 0.872 under unequal probability.

The answer to Question 2 is that, where the observation process has usable randomness, GeoUniCP kept more locality than the published methods and, averaged over the maps, at least their efficiency, with the largest gains on ERA5 and FIA.

\subsection{Chlorophyll in U.S. lakes: unequal probabilities in a national survey}
\label{sec:lakes}

\begin{figure}[tbp]
\centering
\includegraphics[width=\textwidth]{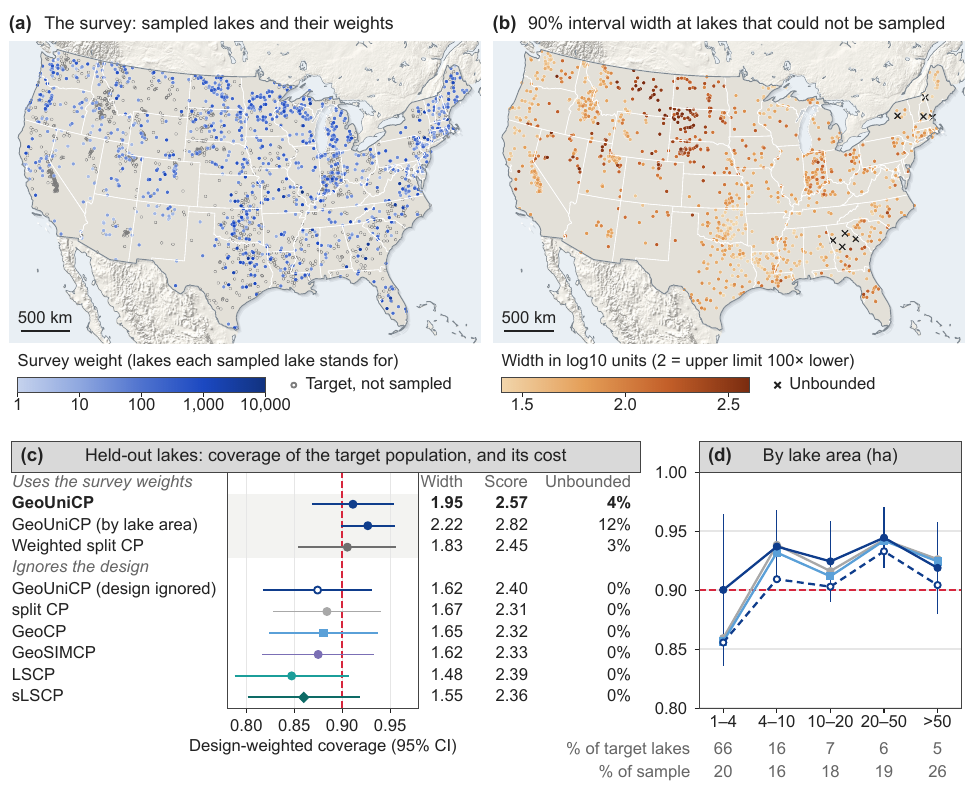}
\caption{Chlorophyll a in U.S. lakes from the 2017 National Lakes Assessment, a survey with unequal inclusion probabilities. (a) The 1,005 sampled lakes, shaded by survey weight (1.3 to 10,569), and the 1,329 target lakes that could not be sampled. (b) Width of GeoUniCP's 90\% interval for $\log_{10}$ chlorophyll a at those lakes, median over 50 random training--calibration splits; crosses mark the 8 lakes whose interval is unbounded in at least half of the splits. (c) Coverage of the target population, estimated on held-out lakes with the survey weights over 500 random splits of the sample (40\% training, 40\% calibration, 20\% held out), with 95\% confidence intervals. Width is the design-weighted median in $\log_{10}$ units, with intervals truncated to the observed range; score is the design-weighted interval score; unbounded is the design-weighted share of unbounded intervals. GeoUniCP (by lake area) calibrates within each area class. (d) The same coverage by lake area, with the markers of (c); bars are 95\% confidence intervals for GeoUniCP. Dashed lines at 0.90 mark the target. Base map: Natural Earth.}
\label{fig:lakes}
\end{figure}

Chlorophyll a measures the algal productivity of a lake and underlies the trophic classes that national assessments report. The 2017 National Lakes Assessment sampled 1,005 lakes of at least 1~ha in the conterminous United States with a generalized random tessellation stratified (GRTS) design \citep{stevens2004}; 1,333 target lakes selected by the design could not be sampled, 1,329 of them with a usable weight, and the published weights of the sampled lakes, from 1.3 to 10,569, were adjusted to stand for them (Figure~\ref{fig:lakes}(a)).

This is the unequal-probability case of Section~\ref{sec:predcov} with two departures from Theorem~\ref{thm:validity}: a GRTS design has no exchange distribution that we can compute, and the weights were adjusted after sampling. We therefore treat the published weights as inverse Poisson inclusion probabilities, an approximation that covered 0.902 to 0.909 in simulated GRTS samples without nonresponse (Supplementary Material S4), and check it on held-out lakes over 500 random splits of the sample. Separately, the design weights of the target lakes that could not be sampled set their odds, and 49 of them are below 1 (Supplementary Material S2), which no inclusion probability can produce; their odds were floored at 0.001, which gives them the narrowest intervals the calibration allows, yet none of these fell within a single trophic class (Supplementary Material S13). Before the analysis we required this coverage to lie in $[0.85, 0.95]$; with an effective sample size of about 122 for the estimate pooled over splits, the check detects a gross failure but not a small one, and, like the survey's own estimates, it assumes that the weighted sampled lakes stand for those that could not be sampled.

With the survey weights, held-out coverage was close to the nominal level: GeoUniCP covered an estimated 0.911 of the target population (95\% confidence interval 0.868 to 0.954; Figure~\ref{fig:lakes}(c)), whereas methods that ignore the design covered 0.847 to 0.884. The difference sat in the small lakes, 66\% of the target population but 20\% of the sample: GeoUniCP covered 0.900 of the lakes of 1 to 4~ha, against 0.856 without the weights (Figure~\ref{fig:lakes}(d)). Locality did not help here: weighted split CP covered 0.905 with narrower intervals (median width 1.83 against 1.95 $\log_{10}$ units), as the watershed model explained only 24\% of the design-weighted variance and the kernel was switched off for lack of data in 59\% of the splits.

Two caveats apply. Eight heavily weighted lakes received unbounded intervals in at least half of the splits, and screening for lakes above a chlorophyll threshold had power below 3\%, so we make no screening claim for this survey. A sensitivity box for nonresponse ($\Gamma = 1.5$) raised coverage to 0.975 and widths by about a third (Supplementary Material S13).

The monitoring decision is whether the available watershed predictors support assigning an individual unvisited lake to a trophic class. Weighting improved estimated coverage for small lakes in the held-out sample. Only 19 of 66,450 intervals for unvisited lakes across the 50 splits fell entirely within one class (0.03\%). Among lakes with a finite median width, the median of those widths was 1.74 $\log_{10}$ units, corresponding to an upper limit about 55 times the lower (Figure~\ref{fig:lakes}(b)). Across 9,727 evaluations at 97 revisited lakes, the intervals contained the second measurement 95.9\% of the time. With these predictors, a site measurement remains important when a decision requires assigning a single class and the interval spans class boundaries.

\subsection{PM2.5 in China: nonrandom sites and a sparse new region}
\label{sec:pm25}

\begin{figure}[tbp]
\centering
\includegraphics[width=\textwidth]{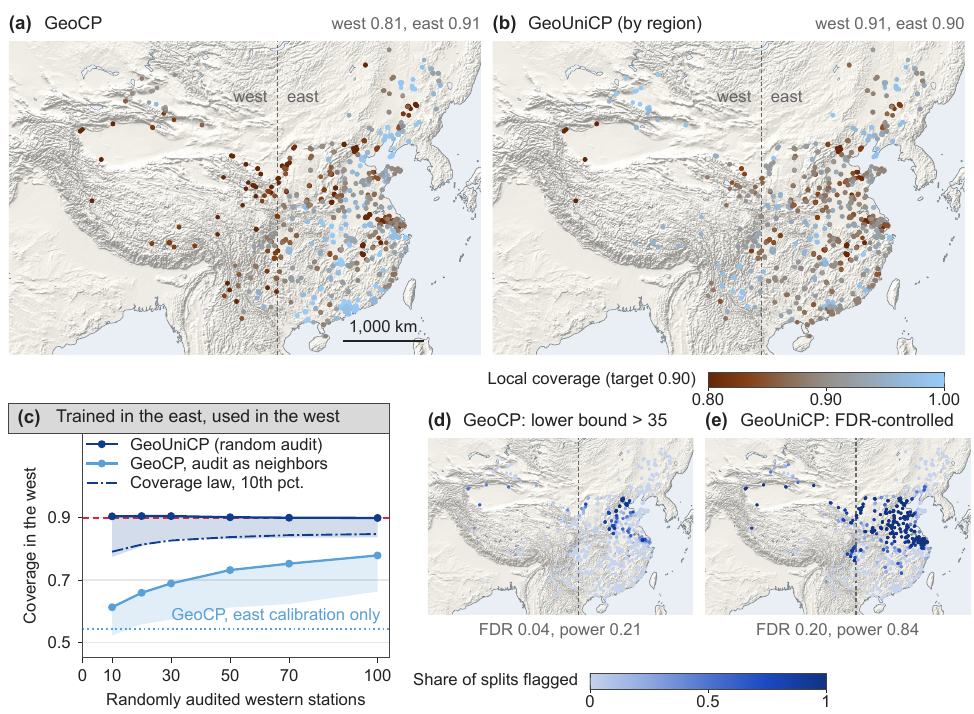}
\caption{Monthly mean PM2.5 at China's 1,415 national monitoring stations, May 2018. The dashed line at 105$^\circ$E separates the sparse west (192 stations). (a, b) Coverage over 300 station splits, pooled over each station's 15 nearest stations, for GeoCP and GeoUniCP (by region). Regional coverage appears above each map. (c) Retrospective simple random audits of western stations (1,000 replicates per size). GeoUniCP fixes the score using eastern data and uses a common cutoff from western audits alone. GeoCP adds audits to its eastern pool. Bands reach down to the empirical 10th percentile. The dash-dotted line gives the beta-binomial reference under distinct ranks, with $192-n$ unaudited stations. (d, e) Share of splits flagging each station above 35~$\mu$g/m$^3$, by GeoCP's lower-bound rule or GeoUniCP screening at FDR level 0.2. Base map: Natural Earth.}
\label{fig:pm25}
\end{figure}

China's 1,415 national stations report fine particulate matter (PM2.5), for which the national annual limit in force in 2018 was 35~$\mu$g/m$^3$ \citepalias{gb3095}; only 192 of them lie west of 105$^\circ$E (Figure~\ref{fig:pm25}), and we use the monthly means of May 2018.

Within the network, a national calibration understates the uncertainty of the sparse west. Under 300 random splits of the stations, GeoCP covered 0.91 of the eastern stations but 0.81 of the western ones (Figure~\ref{fig:pm25}(a)). GeoUniCP (by region), which calibrates the east and the west separately, covered 0.90 and 0.91 (Figure~\ref{fig:pm25}(b)), each with its own guarantee (Section~\ref{sec:locality}).

Calibrating in the east alone gave coverage of 0.52 to 0.54 at western stations (Figure~\ref{fig:pm25}(c)). In retrospective audits of existing western stations, adding 10 or 100 stations to GeoCP's calibration pool raised coverage to 0.61 or 0.78. GeoUniCP fixed its score using eastern data and calibrated only on the audited western stations with a common cutoff. With 10 audited stations, mean coverage was 0.905, and 0.218 of replicates fell below 0.85 (0.198 from the rank law with $m=182$). The mean of the replicate median widths fell from 73.9 to 46.4~$\mu$g/m$^3$ between 10 and 100 audited stations.

On the same 300 random splits of the station network, we compared two conformal BH procedures at $q=0.20$ for screening May PM2.5 above 35~$\mu$g/m$^3$. Ordinary conformal BH centered the clip score at the random-forest prediction. GeoUniCP added a kriged residual when the training-fold check retained kriging. Power was 0.828 with the ordinary score and 0.842 with GeoUniCP, with mean false discovery proportions of 0.193 and 0.195 (Supplementary Material S13). Figure~\ref{fig:pm25}(d, e) maps the GeoCP lower-bound rule and GeoUniCP screening at their respective operating points.

The monitoring decision is how many western stations to audit before using the transferred model. Separate western calibration improved mean coverage. The variability with ten audited stations shows why the budget should account for the chance of low coverage in a single audit as well as the resulting interval widths. The rank law gives that chance for each candidate audit size within the fixed western station frame. The coverage and screening results apply to the existing network and the May 2018 outcome.

For predictions, the answer to Question 3 is that respecting the observation process changed the conclusions, because it decides which observations can calibrate the intended targets: survey weights improved estimated coverage of the small lakes, most of the target population, and only a random audit could calibrate the model transferred to the west.

\section{Explanations: Joint Boxes}
\label{sec:expl}

\subsection{Joint coverage of explanation vectors}
\label{sec:explcov}

The targets are exact TreeSHAP vectors of a fixed XGBoost model, with nine entries for the Seattle houses and five for the synthetic cells, so coverage is exact (100 replicates; Supplementary Material S10). GeoXCP was designed to cover each entry and did (0.904 to 0.905 under random samples), as did GeoUniCP's per-entry intervals; calibrated one entry at a time, both covered the whole vector for only 0.46 to 0.65 of the unexplained units. GeoUniCP's joint box covered the whole vector of 0.901 of the houses and 0.902 of the cells, and 0.909 under a Poisson sample of the cells, where GeoXCP, which ignores the design, covered 0.622 of the vectors. Joint coverage costs width, yet for Seattle the box was narrower than GeoXCP's intervals (medians over entries, 1.31 and 2.06 entry standard deviations) and 10.7\% narrower than a studentized joint box with the same coverage on the same splits (1.47; coverage 0.902).

\begin{figure}[tbp]
\centering
\includegraphics[width=\textwidth]{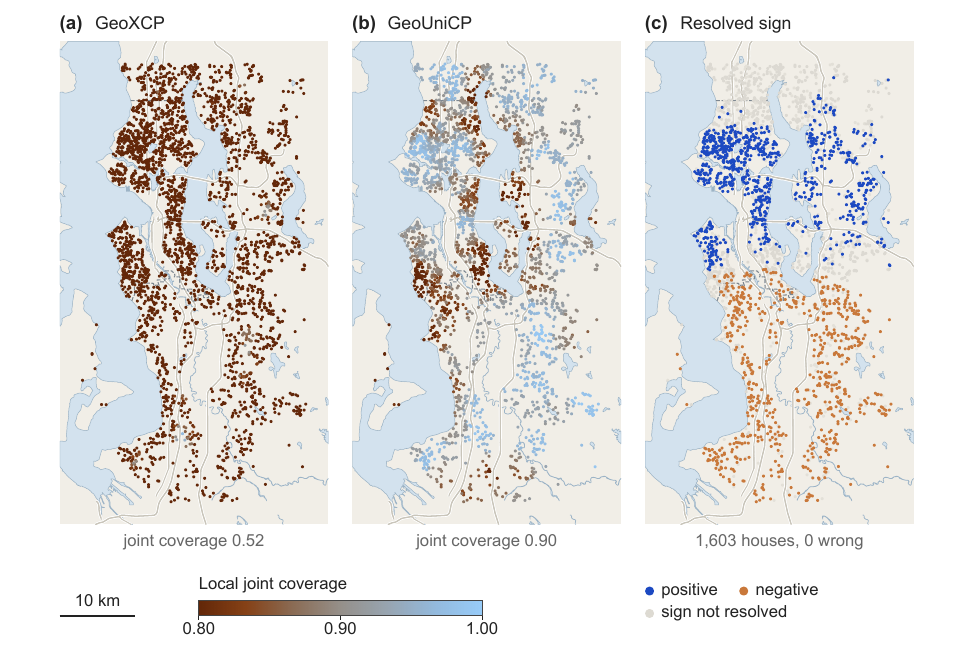}
\caption{Explaining Seattle house prices: exact TreeSHAP vectors of a fixed XGBoost price model, with eight attribute entries and one location entry, for 600 of the 3,000 houses chosen at random in each of 200 samples. (a, b) Share of samples in which a house's whole explanation vector is covered, pooled over its 25 nearest houses, for GeoXCP, which gives an interval for each entry, and GeoUniCP, which gives one joint box. (c) One analysis of the 2,400 unexplained houses: houses whose GeoUniCP interval for the location entry excludes zero, shaded by sign; wrong signs are counted against the explainer's value. Base map: U.S. Census Bureau TIGER/Line 2023.}
\label{fig:seattle}
\end{figure}

\subsection{House prices in Seattle: the sign of the location effect}
\label{sec:seattle}

Hedonic models of house prices separate what a house is from where it is, and the location entry of its explanation \citep{li2024} gives the sign of the location contribution to the modeled price. Exact explanations are available for a random sample of 600 of the 3,000 sales in each split. In the separate 200-split mapping experiment, GeoUniCP had overall joint coverage of 0.90 and local coverage between 0.79 and 0.98 for nine houses in ten (Figure~\ref{fig:seattle}(a, b)). The GeoXCP map illustrates a procedure calibrated entry by entry. In the illustrated split, GeoUniCP's location interval excluded zero for 1,603 houses, all with signs matching the fitted model's exact explanations (Figure~\ref{fig:seattle}(c)).

\FloatBarrier

An analyst can use the box to report the sign of the fitted model's location contribution when its coordinate interval excludes zero and leave the sign unresolved otherwise. The box also reports uncertainty in the other entries of the same explanation. Proposition~\ref{prop:box} gives whole-vector coverage averaged over the unexplained houses and over repeated draws. The sign tally in Figure~\ref{fig:seattle}(c) describes one split.

For explanations, then, only the joint box covered whole vectors at the target rate.

\section{Discussion}
\label{sec:disc}

We asked when a map's uncertainty deserves trust and how to guarantee it. Our answer is that it does when the observation process has usable randomness and the calibration uses it, and that the locality that spatial heterogeneity requires can be added without losing validity. For predictions, the evidence came from benchmark maps, under weak and strong spatial dependence, and from a lake survey and an air-quality network whose conclusions changed when the observation process was respected; for explanations, from house prices, where joint boxes gave uncertainty for the location contribution alongside the other entries.

This answer extends the geographic conformal methods rather than replacing them. GeoCP, GeoSIMCP, GeoXCP and LSCP are settings of the framework (Section~\ref{sec:special}); they are built for random and dense observations, and Theorem~\ref{thm:gap} bounds how far their coverage can drift from the target. Formally, the framework instantiates the partial-information view of \citet{barbertibshirani2025}; screening all unobserved units is its multi-point case.

Record the observation process to determine the applicable row of Table~\ref{tab:designs}. For a simple random audit calibrated by a fixed score and common cutoff, choose its size using the lower coverage tail. Sample units for explanation at random or with known probabilities, and report the target set for FDR screening.

The answer has four limits. First, the guarantee is an average, over draws with targets for units and pooled over draws for whole clusters, not coverage at each place; local maps such as Figure~\ref{fig:pm25}(a, b) are diagnostics. Second, the GRTS design and the nonresponse adjustments of the lake survey were handled with approximate weights, checked by simulation and on held-out lakes rather than proved; the exchange distribution of a spatially balanced design remains open. Third, at nonrandom sites GeoUniCP reports diagnostics but does not repair the sample. Fourth, the explanation target is the declared explainer's output, not a causal effect.

Space--time data, where the observation process also decides when units are measured, and adaptive designs call for exchange distributions beyond those of Table~\ref{tab:designs}.

\section*{Supplementary Materials}

\textbf{The Supplementary Material}, which follows the main text, gives proofs (S1), data (S2), the algorithm (S5), tuning (S11), published methods as settings (S12) and further results (S3, S4, S6--S10, S13, S14).

\section*{Data and Code Availability}

ERA5 temperature is from the ERA5 reanalysis \citep{hersbach2020} and forest biomass from the Forest Inventory and Analysis program of the U.S. Forest Service. County life expectancy is from the Health Inequality Project \citep{chetty2016}, with covariates from the GeoDa Center. PM2.5 concentrations are from the China National Environmental Monitoring Centre, with covariates from ERA5, MODIS and ETOPO1 \citep{noaa2009etopo1}. Seattle sales are distributed with the GeoShapley package \citep{li2024}. Lake data are from the 2017 National Lakes Assessment of the U.S. Environmental Protection Agency and from LakeCat \citep{hill2018}. The Python package \texttt{geoconformal} (version 0.4.0), which implements GeoUniCP, is available at \url{https://github.com/pengtum/geoconformal} and on PyPI. Scripts reproducing every table and figure, and processed data (raw monitoring records may not be redistributed), are available from the author on request.

\clearpage
\setcounter{page}{1}
\renewcommand{\thepage}{S\arabic{page}}
\begin{center}
  {\LARGE\bf Supplementary Material}
\end{center}
\medskip
\noindent Section, theorem, figure and table numbers without the prefix S refer to the main text.

\setcounter{section}{0}
\renewcommand{\thesection}{S\arabic{section}}
\renewcommand{\thesubsection}{\thesection.\arabic{subsection}}
\counterwithin{figure}{section}
\counterwithin{table}{section}
\counterwithin{algorithm}{section}
\renewcommand{\thefigure}{\thesection.\arabic{figure}}
\renewcommand{\thetable}{\thesection.\arabic{table}}
\renewcommand{\thealgorithm}{\thesection.\arabic{algorithm}}

\section{Proofs and further results}
\label{sec:S1}

Throughout, the map is a finite population $U=\{1,\dots,N\}$ whose locations, covariates and outcomes are fixed. Probabilities and expectations are over the observation process, the split of the observed set $L$ into the training fold $D$ and the calibration units $C$, and any auxiliary randomization (kernel centers, pruning), given the realized map. We extend target averages $(1/|T|)\sum_{j\in T}a_j$ used in the exchange identity by zero on $T=\emptyset$. In particular, miscoverage is zero on this event, and its complement is one. Coverage in (1) is conditional on $T\neq\emptyset$, for designs with $P(T\neq\emptyset)>0$. For a probability distribution $F=\sum_k p_k\delta_{v_k}$ with values in $(-\infty,+\infty]$, write $F(t)=\sum_k p_k{\1\{v_k\le t\}}$ for finite $t$ and $Q_\beta(F)={\inf\{t : F(t)\ge\beta\}}$, with $Q_\beta(F)=+\infty$ when no finite $t$ qualifies and $Q_\beta(F)=-\infty$ when $\beta\le 0$. The threshold of Section~3.2 is $\hat{q}_j=Q_{1-\alpha}(F_j)$, where $F_j$ puts mass proportional to $w_i$ on $S_i$ for $i\in C$ and mass proportional to $w_j$ on $+\infty$. Section~\ref{sec:S1.9} records numerical checks.

\subsection{Three lemmas}
\label{sec:S1.1}

\begin{sresult}{Lemma S1 (exchange identity).}
Let $L$ be a random subset of a finite set $U'$ with law $P$, let $T=U'\setminus L$, and let $f(S,j)\ge 0$ be defined for $S\subset U'$ and $j\notin S$. For $A\subset U'$ write $P^{\Sigma}_A=\sum_{l\in A}{P(L=A\setminus\{l\})}$ and, when $P^{\Sigma}_A>0$, ${\Pi(k\mid A)}={P(L=A\setminus\{k\})}/P^{\Sigma}_A$. Then
\begin{align*}
\E\sum_{j\in T}f(L,j)&=\sum_A P^{\Sigma}_A\sum_{k\in A}\Pi(k\mid A)\,f(A\setminus\{k\},k),\tag{S1.1}\label{eq:S1.1}\\
\E\Bigl[\frac{1}{|T|}\sum_{j\in T}f(L,j)\Bigr]&=\sum_A\nu(A)\sum_{k\in A}\Pi(k\mid A)\,f(A\setminus\{k\},k),\tag{S1.2}\label{eq:S1.2}\\
&\phantom{{}={}}\text{with }\nu(A)=P^{\Sigma}_A/(|U'|-|A|+1),
\end{align*}
where both sums run over the nonempty $A$ with $P^{\Sigma}_A>0$. The weights $\nu(A)$ form a subprobability measure of total mass $P(T\neq\emptyset)$. For $A=L\cup\{J\}$ with $J$ drawn uniformly from the realized nonempty $T$, the conditional law of $A$ given $T\neq\emptyset$ has masses $\nu(A)/P(T\neq\emptyset)$.
\end{sresult}

\begin{proof}
$\E\sum_{j\in T}f(L,j)=\sum_S {P(L=S)}\sum_{j\notin S}f(S,j)$. The map $(S,j)\mapsto(A,k)=(S\cup\{j\},j)$ is a bijection from ${\{(S,j) : j\notin S\}}$ onto ${\{(A,k) : k\in A\}}$, so the sum equals
\begin{equation*}
\sum_A\sum_{k\in A}P(L=A\setminus\{k\})\,f(A\setminus\{k\},k),
\end{equation*}
which is \eqref{eq:S1.1}. For \eqref{eq:S1.2}, apply \eqref{eq:S1.1} to $f(S,j)/(|U'|-|S|)$ and use ${|U'|-|S|}={|U'|-|A|+1}$. Taking $f\equiv 1$ in \eqref{eq:S1.2} gives $\sum_A\nu(A)={P(T\neq\emptyset)}$.
\end{proof}

Lemma~S1 is the finite-population form of weighted exchangeability \citetext{\citealp{tibshirani2019}; \citealp*{guibarberma2023}}. It makes no assumption about the outcomes: the realized field, with whatever spatial dependence it has, enters only through the numbers ${f(A\setminus\{k\},k)}$. Every result below is proved by bounding the inner sum $\sum_k{\Pi(k\mid A)}\,{f(A\setminus\{k\},k)}$ set by set.

\begin{sresult}{Lemma S2 (the split inherits the weights).}
Suppose the observation process has fixed weights: for every $A$ with $P^{\Sigma}_A>0$ there is $c_A>0$ with ${P(L=A\setminus\{k\})}=c_A w_k$ for all $k\in A$, where $w_k\ge 0$ does not depend on $A$. Let the training fold be drawn from $L$ by a rule of the form ${P(D=d\mid L)}=h(d,|L|)\,{\1\{d\subset L\}}$, for example a uniformly random subset of $L$ of size $\lfloor|L|/2\rfloor$. Then, given $D=d$, the calibration set $C=L\setminus d$ is a random subset of $U\setminus d$ whose exchange distribution has the same weights: ${\Pi_d(k\mid A)}\propto w_k$ for $A\subset U\setminus d$.
\end{sresult}

\begin{proof}
${P(C=S'\mid D=d)}\propto {P(L=d\cup S')}\,{h(d,|d|+|S'|)}$. For $A\subset U\setminus d$ and $k\in A$, the set $d\cup(A\setminus\{k\})$ equals $(d\cup A)\setminus\{k\}$ and has $|d|+|A|-1$ elements, so ${P(C=A\setminus\{k\}\mid D=d)}\propto c_{d\cup A}\,w_k\,{h(d,|d|+|A|-1)}$, and the factor multiplying $w_k$ does not depend on $k$.
\end{proof}

With strata the lemma is applied within each stratum, with a split of fixed size in each stratum; with clusters it is applied to clusters. A training fold defined by covariates, such as ``train in region A'', is not of this form, and validity then does not follow.

\begin{sresult}{Lemma S3 (weighted quantiles).}
Let $F=\sum_{k\in A}p_k\delta_{v_k}$ be a probability distribution on a finite set of real values and let $\beta\in(0,1]$.
\begin{enumerate}[label=\textup{(\alph*)}, leftmargin=*, topsep=2pt, itemsep=0pt]
\item $\sum_{k\in A}p_k{\1\{v_k>Q_\beta(F)\}}\le 1-\beta$.
\item If $F'$ is obtained from $F$ by moving the mass of some elements to $+\infty$, then $Q_\beta(F')\ge Q_\beta(F)$.
\item If $G$ is a probability distribution on $(-\infty,+\infty]$ with $G(t)\le F(t)+\varepsilon$ for every finite $t$, then $Q_\beta(G)\ge Q_{\beta-\varepsilon}(F)$. This holds with $\varepsilon=\dtv(\mu,p)$ when $G$ is a probability vector $\mu$ on $A$, with the mass of any elements moved to $+\infty$.
\end{enumerate}
\end{sresult}

\begin{proof}
(a) If $Q_\beta(F)$ is finite, then $F(Q_\beta(F))\ge\beta$ because $F$ is a right-continuous step function, and the left side equals $1-F(Q_\beta(F))\le 1-\beta$; if $Q_\beta(F)=+\infty$, the left side is $0$. (b) $F'(t)\le F(t)$ for every finite $t$. (c) If $t<Q_{\beta-\varepsilon}(F)$ then $F(t)<\beta-\varepsilon$, so $G(t)<\beta$ and $t<Q_\beta(G)$. For the last statement, $G(t)\le\sum_{k:\,v_k\le t}\mu_k\le\sum_{k:\,v_k\le t}p_k+\dtv(\mu,p)$.
\end{proof}

\paragraph{The weights of the designs in Table~2.}\mbox{}
\begin{itemize}
\item \textit{Poisson.} ${P(L=S)}=\prod_{i\in U}(1-\pi_i)\cdot\prod_{i\in S}\pi_i/(1-\pi_i)$, so ${P(L=A\setminus\{k\})}$ is a factor depending on $A$ times $(1-\pi_k)/\pi_k$, and $w_k=(1-\pi_k)/\pi_k$. Units with $\pi_k=1$ are never targets and receive weight $0$.
\item \textit{Conditional Poisson of size $n$.} ${P(L=S)}\propto{\1\{|S|=n\}}\prod_{i\in S}\tilde{p}_i/(1-\tilde{p}_i)$, with working probabilities $\tilde{p}_i$, and the same computation gives $w_k=(1-\tilde{p}_k)/\tilde{p}_k$. Odds of the inclusion probabilities $\pi_i$ differ slightly from these; Theorem~3 bounds the resulting gap.
\item \textit{Simple random sampling, Bernoulli sampling, a random split of a fixed set of units.} Equal weights.
\item \textit{Stratified sampling,} independent across strata, of fixed size $n_h$ in stratum $h$, with $P_h(S_h)\propto{\1\{|S_h|=n_h\}}\prod_{i\in S_h}r_i$. For $A=L\cup\{j\}$, the set $A\setminus\{k\}$ has positive probability only if $k$ lies in the stratum of $j$, which is the only stratum where $A$ has $n_h+1$ units. Hence ${\Pi(k\mid A)}=w_k{\1\{h(k)=h(j)\}}/\sum_{l\in A:\,h(l)=h(j)}w_l$ with $w_k=1/r_k$, a function of $A$ alone; equal weights within the stratum for stratified simple random sampling.
\item \textit{Any design whose probabilities can be computed.} ${\Pi(k\mid A)}$ is given by (2) and in general depends on $A$, not only on $k$.
\end{itemize}

\subsection{Proof of Theorem~1}
\label{sec:S1.2}

\begin{proof}
Fix the training fold $D=d$. By Lemma~S2 (applied within strata for a stratified design), the calibration set is a random subset of $U'=U\setminus d$ with exchange distribution ${\Pi_d(\cdot\mid A)}$ of the form above. Let $q_k(z)$ denote the density of the random center when $k$ is the target: under the randomized kernel, $q_k(z)={\phi_{h_k}(z-s_k)}$, the bivariate normal density with mean $s_k$ and covariance $h_k^2 I_2$; without the kernel, drop $z$ and set $q_k\equiv 1$. The score, the bandwidths and the weights are fixed given $d$.

\textit{Step 1 (a threshold that does not depend on which unit is the target).} For a set $A=C\cup\{j\}$ and a center $z$, let $F_{A,z}$ put mass proportional to ${\Pi_d(k\mid A)}\,q_k(z)$ on the score $S_k$ of each $k\in A$, and let $Q_{A,z}=Q_{1-\alpha}(F_{A,z})$. With fixed weights, the threshold $\hat{q}_j(z)$ of Section~3.3 is the $(1-\alpha)$ quantile of $F_{A,z}$ with the mass of $j$ moved to $+\infty$ (the normalizing constants cancel); for a stratified design the masses outside $j$'s stratum are zero. By Lemma~S3(b), $\hat{q}_j(z)\ge Q_{A,z}$. $Q_{A,z}$ is a function of the set $A$ and of $z$, not of which element of $A$ is the target. Hence ${\1\{y_j\notin\hat{C}_j\}}={\1\{S_j>\hat{q}_j(z)\}}\le{\1\{S_j>Q_{A,z}\}}$.

\textit{Step 2 (exchange).} Given $d$ and $L$, the center of target $j$ has density $q_j$. Applying \eqref{eq:S1.2} on $U'$ to $f(S,j)=\int q_j(z)\,{\1\{S_j>Q_{S\cup\{j\},z}\}}\,dz$ gives
\begin{equation*}
\E\Bigl[\frac{1}{|T|}\sum_{j\in T}\1\{y_j\notin\hat{C}_j\}\Bigm| D=d\Bigr]\le\sum_A\nu_d(A)\int\sum_{k\in A}\Pi_d(k\mid A)\,q_k(z)\,\1\{S_k>Q_{A,z}\}\,dz.
\end{equation*}

\textit{Step 3 (the bound for each set).} Write $m_A(z)=\sum_{l\in A}{\Pi_d(l\mid A)}\,q_l(z)$. For each $A$ and $z$, Lemma~S3(a) gives $\sum_{k\in A}{\Pi_d(k\mid A)}\,q_k(z)\,{\1\{S_k>Q_{A,z}\}}=m_A(z)\cdot F_{A,z}(\text{scores above }Q_{A,z})\le\alpha\,m_A(z)$. Each $q_l$ is a probability density, so $\int m_A(z)\,dz=1$. The right side of Step~2 is therefore at most $\alpha\sum_A\nu_d(A)=\alpha P(T\neq\emptyset\mid D=d)$. Averaging over $D$ bounds the unconditional mean of zero-extended miscoverage by $\alpha P(T\neq\emptyset)$. Dividing by $P(T\neq\emptyset)>0$ bounds the conditional mean miscoverage by $\alpha$ and gives (1).
\end{proof}

\textit{Where each assumption is used.} The weights $w_j$ of the targets must be known, because they set the atom. The score, the localizer and the tuning parameters must be fixed given $D$; otherwise $S_k$ and $q_k$ would depend on which element of $A$ is the target, and $Q_{A,z}$ would not be a function of the set. The split must satisfy Lemma~S2. The kernels must be normalized densities when the bandwidth varies by unit, because Step~3 uses $\int q_l=1$ for every $l$; with unnormalized kernels ${\exp(-\|z-s_l\|^2/(2h_l^2))}$ this step fails and the proof no longer applies. No assumption on ties is needed for (1); ties matter only for the upper bound in \ref{sec:S1.4}. Spatial dependence never enters: the outcomes appear only through the fixed scores $S_k$, so the bound holds for every realized map.

\textit{Per-stratum guarantee.} For a stratified design with a split of fixed size in each stratum, condition on $D$. The calibration sets of the strata are then independent simple random samples, or conditional Poisson samples, of fixed sizes, and the target set $T_h$ of stratum $h$ has fixed size. Applying Steps~1--3 within each stratum gives mean miscoverage at most $\alpha$ in every stratum with targets.

\textit{Any design whose probabilities can be computed.} The same proof applies with ${\Pi_d(k\mid A)}$ computed from the conditional design of $C$ given $D$, ${P(C=S'\mid D=d)}\propto {P(L=d\cup S')}\,{P(D=d\mid L=d\cup S')}$, in place of fixed weights.

\textit{Relation to known results.} Steps~1--3 are the design instance of the partial-information argument of \citet{barbertibshirani2025}, their Theorem~2 with Remark~2, whose weighted form is their Theorem~7: the unordered set $A$ is the revealed information and ${\Pi_d(\cdot\mid A)}$ the conditional law of the target's identity. For Poisson and conditional Poisson samples without the kernel, the result is that of \citet*{guibarberma2023}; the randomized kernel follows \citet{hore2025}, whose argument allows unit-specific densities.

\subsection{Calibration by group}
\label{sec:S1.3}

\begin{sresult}{Corollary S1.}
Let the groups $G(k)$ be fixed given the training fold. If the weights for target $j$ are restricted to the units of $j$'s group, then for every group $g$,
\begin{equation*}
\E\sum_{j\in T:\,G(j)=g}\1\{y_j\notin\hat{C}_j\}\le\alpha\,\E|T_g|,\qquad T_g=\{j\in T : G(j)=g\}.
\end{equation*}
If, in addition, the observed set is a simple random sample or a random split of a fixed set of units, then mean miscoverage conditional on $T_g\neq\emptyset$ is at most $\alpha$ in every group with $P(T_g\neq\emptyset)>0$.
\end{sresult}

\begin{proof}
Fix $D$. For a set $A$ and group $g$, let $Q_{A,g}$ be the $(1-\alpha)$ quantile of the distribution proportional to $\sum_{k\in A:\,G(k)=g}{\Pi_d(k\mid A)}\,\delta_{S_k}$. For a target $j$ in group $g$, $\hat{q}_j\ge Q_{A,g}$ by Lemma~S3(b). By \eqref{eq:S1.1} with $f(S,j)={\1\{G(j)=g\}}\,{\1\{S_j>Q_{S\cup\{j\},g}\}}$, and then Lemma~S3(a) applied to the normalized restriction,
\begin{align*}
\E\Bigl[\sum_{j\in T_g}\1\{y_j\notin\hat{C}_j\}\Bigm|D\Bigr]
&\le\sum_A P^{\Sigma}_A\sum_{k\in A:\,G(k)=g}\Pi_d(k\mid A)\,\1\{S_k>Q_{A,g}\}\\
&\le\alpha\sum_A P^{\Sigma}_A\sum_{k\in A}\Pi_d(k\mid A)\,\1\{G(k)=g\}=\alpha\,\E[|T_g|\mid D],
\end{align*}
where the last equality is \eqref{eq:S1.1} with $f(S,j)={\1\{G(j)=g\}}$. Averaging over $D$ gives the first statement. For the second, condition on $D$ and on the number of calibration units in each group. The calibration units of group $g$ are then a simple random sample of fixed size from the units of $g$ outside $D$, independently across groups, and $|T_g|$ is fixed. Steps~1--3 of Section~\ref{sec:S1.2} apply to each nonempty target group with equal weights. Averaging over $D$ and the group counts conditional on $T_g\neq\emptyset$ gives the result. With the randomized kernel, integrate over the center as in Section~\ref{sec:S1.2}.
\end{proof}

The first statement controls the ratio of expected counts when $\E|T_g|>0$. This ratio equals mean miscoverage conditional on $T_g\neq\emptyset$ when the positive values of $|T_g|$ are constant. Section~4.4 uses the second statement for the eastern and western stations.

\subsection{Upper bound on coverage}
\label{sec:S1.4}

In Sections~\ref{sec:S1.4}--\ref{sec:S1.6}, we first fix the training fold and suppress its subscript on $\Pi$. On $T\neq\emptyset$, let $A=C\cup\{J\}$ with $J$ uniform on the realized $T$. In bounds written with $\E_\nu$, $\nu$ is the joint law of $(D,A)$ conditional on $T\neq\emptyset$.

\begin{sresult}{Proposition S1.}
Suppose, in addition to the conditions of Theorem~1, that the scores of the units are distinct. When $P(T\neq\emptyset)>0$,
\begin{equation*}
\E\Bigl[\frac{1}{|T|}\sum_{j\in T}\1\{y_j\notin\hat{C}_j\}\Bigm|T\neq\emptyset\Bigr]\ge\alpha-\E_{\nu}\Bigl[\max_{k\in A}\Pi(k\mid A)\Bigr],
\end{equation*}
so the corresponding conditional mean coverage is at most $1-\alpha+\E_{\nu}[\max_{k\in A}{\Pi(k\mid A)}]$. With the randomized kernel, the same holds with ${\Pi(k\mid A)}$ replaced by ${\Pi(k\mid A,z)}\propto{\Pi(k\mid A)}\,q_k(z)$ and the expectation also taken over $z$ with density $m_A(z)$.
\end{sresult}

\begin{proof}
Fix a set $A$ and order its scores $S_{(1)}<\dots<S_{(|A|)}$, with masses $p_{(r)}={\Pi((r)\mid A)}$. Because the scores are distinct, the target at position $r$ is miscovered exactly when the calibration mass below its score reaches $1-\alpha$, that is, when $p_{(1)}+\dots+p_{(r-1)}\ge 1-\alpha$. Let $r^*$ be the smallest such $r$. The miscovered mass is then $\sum_{r\ge r^*}p_{(r)}=1-(p_{(1)}+\dots+p_{(r^*-1)})$, and since $p_{(1)}+\dots+p_{(r^*-2)}<1-\alpha$, it exceeds $\alpha-p_{(r^*-1)}\ge\alpha-\max_k{\Pi(k\mid A)}$. If no position qualifies, then $p_{(|A|)}>\alpha$ and the bound $\alpha-\max_k{\Pi(k\mid A)}$ is negative. The law in \eqref{eq:S1.2}, after averaging over $D$ and normalizing by $P(T\neq\emptyset)$, gives the claim. With a randomized center, apply the same argument to $\Pi(\cdot\mid A,z)$ and integrate as in Section~\ref{sec:S1.2}.
\end{proof}

The target's threshold is infinite exactly when its own normalized mass $\Pi(j\mid A)$ exceeds $\alpha$. With distinct scores, the conditional coverage can exceed $1-\alpha$ by at most $\E_{\nu}\max_k{\Pi(k\mid A)}$. For the randomized kernel, the corresponding masses are $\Pi(k\mid A,z)$.

\subsection{Proof of Theorem~2}
\label{sec:S1.5}

\begin{proof}
Let the clusters be $g=1,\dots,G$ with unit sets $U_g$ of sizes $m_g$. Under a simple random or Poisson sample of clusters, the observed set of clusters has fixed cluster weights $w_g$ ($1$, or $(1-\pi_g)/\pi_g$), and by Lemma~S2 applied to clusters, a random split of the sampled clusters keeps these weights for the calibration clusters given the training clusters. Fix the training clusters.

For a set of clusters $B=C_G\cup\{g\}$, let $F_B$ put mass $w_{g'}/W_B$ on the score $S_u$ of every unit $u$ of every cluster $g'\in B$, where $W_B=\sum_{g'\in B}w_{g'}m_{g'}$, and let $Q_B=Q_{1-\alpha}(F_B)$. For a target unit $u$ in an unsampled cluster $g$, the threshold $\hat{q}_u$ is the $(1-\alpha)$ quantile of $F_B$ with the masses of all $m_g$ units of $g$ moved to $+\infty$, which is the atom $w_g m_g$; so $\hat{q}_u\ge Q_B$ by Lemma~S3(b), and the number of miscovered units of $g$ is at most $e_g(B)=\sum_{u\in U_g}{\1\{S_u>Q_B\}}$. By \eqref{eq:S1.1} at the level of clusters,
\begin{equation*}
\E\sum_{u\in T}\1\{y_u\notin\hat{C}_u\}\le\sum_B P^{\Sigma}_B\sum_{g\in B}\Pi(g\mid B)\,e_g(B).
\end{equation*}
For each $B$, with ${\Pi(g\mid B)}=w_g/\sum_{g'\in B}w_{g'}$ and Lemma~S3(a),
\begin{equation*}
\sum_{g\in B}\Pi(g\mid B)\,e_g(B)=\frac{W_B}{\sum_{g'\in B}w_{g'}}\cdot F_B(\text{scores above }Q_B)\le\alpha\,\frac{W_B}{\sum_{g'\in B}w_{g'}}=\alpha\sum_{g\in B}\Pi(g\mid B)\,m_g.
\end{equation*}
Summing over $B$ and applying \eqref{eq:S1.1} to $f(S,g)=m_g$ gives $\alpha\,\E\sum_{g\in T_G}m_g=\alpha\,\E|T|$, conditional on the training clusters. Averaging over the training clusters gives the theorem.
\end{proof}

The proof uses only fixed weights at the cluster level, so it also covers conditional Poisson samples of clusters. If $\E|T|>0$, the ratio of expected counts is the mean of the realized miscoverage fractions weighted by $|T|$. It equals conditional mean miscoverage in (1) if $|T|$ is constant on nonempty draws, as with equal cluster sizes and a fixed number of sampled clusters. For example, suppose two clusters have sizes one and nine, one is sampled uniformly for calibration, and the singleton has a higher score than all nine units of the other cluster. At $\alpha=0.1$ the singleton is missed when it is the target, and the nine-unit cluster is fully covered when it is the target. The expected miss count divided by expected target size is $0.5/5=0.1$ while the mean of the two draw-level miscoverage fractions is $0.5$. A finite threshold requires $\sum_{g'\in C_G}w_{g'}m_{g'}\ge((1-\alpha)/\alpha)\,w_g m_g$. With equal weights and equal cluster sizes this requires at least $(1-\alpha)/\alpha$ calibration clusters, nine at $\alpha=0.1$.

\subsection{Proof of Theorem~3}
\label{sec:S1.6}

\begin{proof}
Fix $D$ and a set $A$. For target $k\in A$, the procedure's threshold is at least the $(1-\alpha)$ quantile of a probability vector $\mu_k$ on $A$ whose mass on $k$, if any, is placed at $+\infty$. For the published GeoCP, $\mu_k(k)=0$ and $\mu_k(i)\propto K_h(s_i,s_k)$ for $i\neq k$; its finite-sample correction of the level only raises the threshold. Let $F_A$ put mass ${\Pi(i\mid A)}$ on $S_i$, $i\in A$, and let $\varepsilon_A=\max_{k\in A}{\dtv(\Pi(\cdot\mid A),\mu_k)}$. By Lemma~S3(c), the threshold for every target $k\in A$ is at least $Q'_A=Q_{1-\alpha-\varepsilon_A}(F_A)$. $Q'_A$ does not depend on which element of $A$ is the target, which is why the maximum over $k$ is needed. Hence ${\1\{y_k\notin\hat{C}_k\}}\le{\1\{S_k>Q'_A\}}$, and by Lemma~S3(a) when $1-\alpha-\varepsilon_A>0$,
\begin{equation*}
\sum_{k\in A}\Pi(k\mid A)\,\1\{S_k>Q'_A\}\le\alpha+\varepsilon_A.
\end{equation*}
If $\alpha+\varepsilon_A\ge 1$, the bound holds because the sum is at most one. Given $D=d$, \eqref{eq:S1.2} bounds the mean of zero-extended miscoverage by $\alpha P(T\neq\emptyset\mid D=d)+\sum_A\nu_d(A)\varepsilon_A$, with $\nu_d$ the subprobability measure from Lemma~S1. Averaging over $D$ and dividing by $P(T\neq\emptyset)>0$ yields the first conditional bound. Using the same distribution $\tilde{\Pi}(\cdot\mid A)$ for every target in $A$ replaces $\varepsilon_A$ by $\dtv(\Pi(\cdot\mid A),\tilde{\Pi}(\cdot\mid A))$ and gives the second bound.
\end{proof}

The weights $\mu_k$ may depend on $A$ and $k$ in any way, including through calibration scores, for example a bandwidth tuned on calibration residuals; the proof needs only that the weights used for target $k$ are determined by $A$ and $k$. Inclusion probabilities estimated from the same sample make $\tilde{\Pi}$ depend on which unit is the target, so the first bound applies to them; the second bound applies to a misspecified fixed design or to weights estimated on independent data, as in \citet{leicandes2021}. When $\varepsilon_A\ge 1-\alpha$ the bound is trivial.

\subsection{Proof of Proposition~1}
\label{sec:S1.7}

\begin{proof}
Let $\phi_i\in\mathbb{R}^d$ be the declared explainer's output at unit $i$. It is a fixed attribute of the unit, like $y_i$, because the model and the explainer are fixed before the units to be explained are drawn. The centers $\bar{\phi}_i\in\mathbb{R}^d$ and the scales $t_i\in(0,\infty)^d$ are fixed given the training fold and use no calibration explanation. Define the score $S(i,\phi)=\max_{1\le r\le d}|\phi_r-\bar{\phi}_{ir}|/t_{ir}$. For every $\phi\in\mathbb{R}^d$ and every $q\in[0,+\infty]$,
\begin{equation*}
\phi\in\prod_{r=1}^{d}\bigl[\bar{\phi}_{jr}-q\,t_{jr},\,\bar{\phi}_{jr}+q\,t_{jr}\bigr]\iff|\phi_r-\bar{\phi}_{jr}|\le q\,t_{jr}\ \text{for every }r\iff S(j,\phi)\le q,
\end{equation*}
where the box is $\mathbb{R}^d$ when $q=+\infty$. With $q=\hat{q}_j$, the threshold of Theorem~1 computed from the calibration scores $S_i=S(i,\phi_i)$, $i\in C$, this gives ${\1\{\phi_j\notin B_j\}}={\1\{S_j>\hat{q}_j\}}$. The score satisfies the conditions of Theorem~1, and the observation process does not depend on the explanations. Applying Theorem~1 with $\phi_i$ in place of $y_i$ bounds mean joint miscoverage conditional on $T\neq\emptyset$ by $\alpha$.
\end{proof}

Because the box covers the whole vector, the same bound holds for each entry and for any set of entries at once. The statement concerns the explainer's output for the fixed model; it says nothing about a causal effect.

\subsection{No usable randomness and pointwise coverage}
\label{sec:S1.8}

\paragraph{Deterministic samples.} If ${P(L=L_0)}=1$, any procedure that is valid for every population returns nontrivial sets for at most $\lfloor\alpha|T|\rfloor$ units, which may be chosen in advance; all other sets must be the whole outcome space.
\begin{proof}
Given $L_0$ and its outcomes, the sets $\hat{C}_j$ are fixed, while the outcomes $y_j$, $j\in T$, can take any value. Choosing $y_j\notin\hat{C}_j$ for every $j$ with a nontrivial set gives miscoverage ${\#\{j : \hat{C}_j\text{ is nontrivial}\}}/|T|$, which must not exceed $\alpha$. For a randomized procedure the same argument, applied to the worst value for each unit, gives $\sum_{j\in T}\sup_{y}{P(y\notin\hat{C}_j)}\le\alpha|T|$, the probability being over the procedure's own randomness.
\end{proof}

\paragraph{Degenerate exchange distributions.} Under systematic sampling, and under cluster sampling with a unit-level target, $A\setminus\{k\}$ is a possible sample only for $k=j$, so ${\Pi(\cdot\mid A)}=\delta_j$. A procedure that is valid conditionally on every set $A$ must then cover the target with certainty, so only trivial sets are valid conditionally on $A$, and the bound of Theorem~3 is trivial. Whether nontrivial sets can be valid unconditionally under systematic sampling with several random starts is not settled here.

\paragraph{Pointwise coverage.} Distribution-free coverage conditional on the covariates, or on a unit's own value, can be achieved only by almost trivial sets \citep{vovk2012,foygelbarber2021}. In the finite-population setting the analogue is direct: the law of $\hat{C}_j$ does not depend on $y_j$, so ${P(y\in\hat{C}_j)}\ge 1-\alpha$ for every possible value $y$ forces $\E|\hat{C}_j|=\infty$ when the outcome space is the real line.

\subsection{Numerical checks}
\label{sec:S1.9}

Every result above was checked exactly on small finite populations (9 to 13 units, or 9 clusters), by enumerating all possible samples and all training--calibration splits.
Inclusion probabilities were chosen so that units with extreme outcomes are rarely sampled, which is where unweighted calibration fails (the script \texttt{check\_theorems.py} in the reproducibility materials; output \texttt{check\_theorems\_output.txt} in the same folder; all assertions passed on 2026-11-10). The guaranteed quantity never exceeded its bound:
\begin{itemize}
\item \textit{Theorem 1.} Under Poisson sampling, with a random half split and a score fitted on the training fold, mean miscoverage extended by zero on empty draws was 0.046 to 0.256 at $\alpha=0.3$ to $0.5$, whereas unweighted calibration reached 0.287 to 0.659 and exceeded $\alpha$ in 11 of 12 cases.
Conditional Poisson samples with working-probability odds stayed below $\alpha$.
Stratified simple random samples calibrated within strata gave exactly $\alpha=0.25$ in each stratum, so the bound is attained.
The randomized kernel with unit-specific bandwidths gave 0.060 to 0.134 at $\alpha=0.3$ and $0.4$, with Monte Carlo standard errors over the kernel centers of at most 0.001. In a three-unit Poisson example with inclusion probabilities $0.9$ and $\alpha=0.4$, exact enumeration gives conditional mean coverage 0.7011 and mean coverage 0.9190 under the convention of assigning one to empty draws.
\item \textit{Calibration by group.} The ratio form stayed below $\alpha$ in every group.
\item \textit{Theorem 2.} For clusters drawn by Poisson sampling with unequal probabilities and split by cluster, the ratio of expected miss and target counts was 0.04 to 0.16 at $\alpha=0.3$ to $0.5$. The benchmark maps do not simulate this case (Section~\ref{sec:S6}).
\item \textit{Theorem 3.} For a kernel centered at the target, without an atom, mean miscoverage extended by zero on empty draws was 0.48 to 0.71 at $\alpha=0.2$ and $0.3$. The check used the relaxed unconditional bound $\alpha+\sum_A\nu_d(A)\varepsilon_A$ averaged over training folds. It was 0.62 to 0.81 for bandwidths 0.5 and 1.5 and exceeded 1 for bandwidth 0.15. Weights $1/\pi$ also stayed within their bound.
\item \textit{Theorem~S8.1.} The exact false discovery rate of CC-wBH was 0.027 to 0.061 at $q=0.2$ and 0.089 to 0.117 at $q=0.3$, for $\gamma=0.9$ and $1$ and both allocations. Under simple random sampling with $\gamma=1$, CC-wBH coincided with BH in all 630 samples. Over 4,000 random sets with equal weights, the largest budget was 0.9998, as Lemma~S8.1 requires.
With tied scores and permanent IDs, a separate check enumerated 11,696 procedure--sample combinations under simple random, Poisson, conditional Poisson and stratified simple random sampling at $q=0.2$ and $0.4$. It compared the implementation to direct recalculation over every permitted swap. The exact FDR stayed within $q$, and with equal weights, full swap support and $\gamma=1$, both allocations matched BH. In a separate all-null population with tied scores and one test per draw, enumeration gave FDR exactly $0.2$ at $q=0.2$.
\item \textit{Section~S9.} The enumerated law matched the beta-binomial to within $2\times10^{-16}$. The audit budget at $\alpha=0.1$, $\varepsilon=0.05$ and $\delta=0.10$ was 70 for $m=300$ and 60 for a large region.
\end{itemize}

These checks test the proofs on small populations. They do not replace the proofs.

\section{Data sources and processing}
\label{sec:S2}

This section describes the five benchmark maps (Table~1), the lake survey of Section~4.3, the PM2.5 network of Section~4.4 and the predefined regions used for worst-region coverage. Each map is treated as a finite population whose outcome is known at every unit. The sampling scenarios of Section~4 were imposed on these populations; they are not how the data were collected.

Three steps are common to the five maps. Locations are expressed in kilometers: longitude and latitude are converted by an equirectangular projection at the map's mean latitude, and the PM2.5 and Seattle files supply projected coordinates. The two coordinates enter the random forest as predictors in addition to those listed below. GeoSIMCP measures similarity on the predictors standardized to mean zero and unit variance, together with the coordinates scaled to unit standard deviation.

\subsection{ERA5 temperature}
\label{sec:S2-era5}

The units are the 83,731 cells of a 0.1$^\circ$ grid that cover the conterminous United States, from the ERA5 reanalysis \citep{hersbach2020}. %
The outcome is 2~m air temperature. The predictors are nine other ERA5 fields: total precipitation, surface pressure, the two components of the 10~m wind, potential evaporation, surface solar and thermal radiation downwards, and the leaf area index of high and of low vegetation. %
Each cell is labeled with its NOAA climate region and its 1$^\circ$ $\times$ 1$^\circ$ block, the cells whose latitude and longitude have the same integer parts; the grid has 954 blocks. %
Section~4 uses a subpopulation of 12,000 cells drawn once at random with a fixed seed; the same subpopulation serves every sampling scenario and every replicate, and 930 blocks contain at least one of its cells. %

\subsection{FIA forest biomass}
\label{sec:S2-fia}

The units are plots of the Forest Inventory and Analysis (FIA) program of the U.S. Forest Service in ten states: Arizona, California, Colorado, Florida, Maine, Missouri, Montana, New Mexico, Vermont and Washington. A plot location inventoried more than once is kept once, at its most recent inventory, and plots with a missing predictor or outcome are removed, leaving 28,424 plots. %
The outcome is total live-tree biomass, above and below ground, in Mg/ha. The twelve predictors are plot and site attributes: elevation class and slope class, coded as ordered integers, aspect, heat load index, basal area, tree density, mean diameter at breast height, mean height, forest type, stand-size class, site productivity class and physiographic class. %
Each plot is labeled with its state and its county; the plots lie in 379 counties. %
As for ERA5, Section~4 uses a subpopulation of 12,000 plots drawn once with a fixed seed; it covers 366 counties. %

\subsection{County life expectancy}
\label{sec:S2-county}

The outcome is the race-adjusted life expectancy at age 40 of men in the lowest quartile of household income, in years, from the Health Inequality Project \citep{chetty2016}; it is published only for counties of more than 25,000 people. The file used, distributed by the GeoDa Center, adds seven predictors: an income ratio relative to the state median household income, a diversity index, and the population shares of five race and ethnicity groups (Asian, Native Hawaiian and Pacific Islander, two or more races, Hispanic, and White). %

The file has 3,984 rows. Removing one row with a missing predictor and the rows of counties without a published estimate, which are coded zero, leaves 2,287 rows, which describe only 1,548 counties: a county made of several polygons appears once per polygon, with the same outcome and predictors and the polygon's centroid as its location, so that 128 counties occupy 867 rows. %
Kept as they are, these copies would fall into the training, calibration and target units at once and would give such counties more weight than the others. We therefore keep one row per county, located at the mean of its polygon centroids. Each county is labeled with its state and its commuting zone; the 1,548 counties form 519 commuting zones. The county's population in 2000, which ranges from 25,016 to about 9.5 million, defines the accessibility score of Section~\ref{sec:S3-designs}. %

\subsection{China PM2.5}
\label{sec:S2-pm25}

The units are the 1,415 national air-quality monitoring stations of the China National Environmental Monitoring Center (CNEMC), which lie in 362 cities. The outcome is each station's monthly mean PM2.5 concentration for May 2018, in $\mu$g/m$^3$. %
The 13 predictors are elevation from ETOPO1 \citep{noaa2009etopo1}; ten meteorological variables from ERA5 \citep{hersbach2020}, namely 2~m temperature, surface pressure, total precipitation, boundary-layer height, evaporation, relative humidity, the two components of the 10~m wind, and the wind speed and direction derived from them; and aerosol optical depth and the normalized difference vegetation index from MODIS. %
The concentrations and predictors were used as supplied, at the station locations. Each station is labeled with its city and with its side of 105$^\circ$E: 192 stations lie to the west and 1,223 to the east. %
The benchmark maps treat the network as a population of 1,415 units, and Section~4.4 analyzes the same data. %

\subsection{Seattle house sales}
\label{sec:S2-seattle}

The units are 3,000 house sales in King County, Washington, between May 2014 and May 2015: the sample distributed with the GeoShapley package \citep{li2024}, drawn from the county's sales records as compiled by the GeoDa Center. %
The outcome is the base-10 logarithm of the sale price. The eight predictors are the number of bathrooms, living area, lot area, grade, condition, waterfront location, view rating and age. Locations are UTM coordinates in kilometers. %
The file has no administrative regions, so the regions are groups of the sale locations (Section~\ref{sec:S2-regions}); the clusters are the cells of a 2~km grid (Section~\ref{sec:S6}). Section~\ref{sec:S10-seattle} analyzes the same data. %

\subsection{Lakes of the 2017 National Lakes Assessment}
\label{sec:S2-lakes}

The lake data come from the 2017 National Lakes Assessment of the U.S. Environmental Protection Agency (EPA): its site information and its file for population estimates, which holds the published weights and the chlorophyll a results. Watershed predictors come from LakeCat \citep{hill2018}, matched to the lakes by their hydrographic identifier. %

\textit{Units.} The sampled lakes are the 1,005 lakes of the probability sample that have a positive published weight, at their first visit. The unsampled target lakes are the 1,333 lakes that the survey selected and judged to belong to the target population but could not sample: access was denied for 801, 508 were inaccessible and 24 were not sampled for other reasons. Four of them lie in weight classes without a sampled lake, so no weight can be given to them, and they are dropped, leaving 1,329. %

\textit{Outcome.} The outcome is $\log_{10}$ of chlorophyll a, in $\mu$g/L, at the first visit. For the 97 sampled lakes visited twice, the second measurement is kept for the repeat-visit check of Section~4.3. %

\textit{Weights.} The published weight of a sampled lake, 1.3 to 10,569, equals its design weight multiplied by a constant within each of 60 weight classes, defined by aggregated ecoregion and lake-area class; the constant carries the weight of the unsampled target lakes onto the sampled lakes. An unsampled target lake receives its design weight multiplied by the constant of its class, which gives 0.25 to 14,908. %

\textit{Predictors.} The LakeCat predictors are 81 metrics fixed before any look at their relation with chlorophyll a. They cover climate, topography and hydrology, land cover, nutrient sources, soils, lithology, surficial geology and human pressure, and each is given for the lake's local catchment and for its whole watershed; with the areas of both, they make 164 columns. Seven lake variables complete the 171 predictors: $\log_{10}$ lake area, $\log_{10}$ perimeter, the shoreline development index, lake elevation, an indicator of an urban lake, an indicator of a LakeCat match, and $\log_{10}$ of the ratio of watershed area to lake area. Locations are projected coordinates in kilometers. %

\textit{Missing LakeCat values.} No LakeCat match exists for 84 sampled lakes, which carry 37\% of the sampled weight, and for 145 unsampled lakes. Each missing value is replaced by the mean over the five nearest lakes that have it, and any value still missing by the median over all lakes. %

\textit{Groups.} Each lake is labeled with its aggregated ecoregion, one of nine, and its lake-area class, 1 to 4, 4 to 10, 10 to 20, 20 to 50 or more than 50~ha; GeoUniCP (by lake area) calibrates within these classes. %

\subsection{Predefined regions}
\label{sec:S2-regions}

Worst-region coverage (Section~2.4) requires regions that are fixed before any sampling; Table~\ref{tab:S2-regions} lists them. On ERA5 they are the nine NOAA climate regions: Northeast, Northern Rockies and Plains, Northwest, Ohio Valley, South, Southeast, Southwest, Upper Midwest and West. On FIA they are the ten states, and on the county map the 48 conterminous states and the District of Columbia. On PM2.5 they are the stations west and east of 105$^\circ$E, the division of Section~4.4. The Seattle file has no administrative regions, so its regions are six groups of the sale locations formed by $k$-means clustering with a fixed seed. %

In each replicate, a method's worst-region coverage is its lowest coverage among the regions that contain at least 15 unobserved units, and the tables report its mean over the 200 replicates. Regions with fewer unobserved units are skipped: the FIA state of Colorado, with 3 plots in the subpopulation, never counts, and on the county map a state counts only in replicates that leave at least 15 of its counties unobserved. %

The new-region design holds out these regions one at a time: every region with at least 60 units, up to the ten largest. These are all nine ERA5 regions, the nine FIA states other than Colorado, the seven states with at least 60 counties (Texas, Ohio, North Carolina, Indiana, Georgia, Virginia and Pennsylvania), both PM2.5 regions and all six Seattle regions. The replicates take the held-out regions in turn, so that every map has 200 replicates. For this design, worst-region coverage is the lowest, over the held-out regions, of the coverage averaged over the replicates and audit sizes that hold the region out. %

\begin{table}[tbp]
\caption{Predefined regions for worst-region coverage on the benchmark maps. Units per region are counted in the populations of those maps (for ERA5 and FIA, the subpopulations of 12,000 units). The last column gives the number of regions held out in turn in the new-region design, those with at least 60 units.} %
\label{tab:S2-regions}
\centering
\small
\begin{tabularx}{\textwidth}{@{}lYrrr@{}}
\toprule
Map & Regions & Number & Units per region & Held out \\
\midrule
ERA5 temperature & NOAA climate regions & 9 & 767--2,072 & 9 \\ %
FIA forest biomass & States & 10 & 3--3,856 & 9 \\ %
County life expectancy & States and the District of Columbia & 49 & 1--96 & 7 \\ %
China PM2.5 & West and east of 105$^\circ$E & 2 & 192 and 1,223 & 2 \\ %
Seattle house sales & $k$-means groups of the locations & 6 & 335--901 & 6 \\ %
\bottomrule
\end{tabularx}
\end{table}

\section{Predictions on the benchmark maps, map by map}
\label{sec:S3}

This section gives, for every map, sampling scenario and method, the numbers behind Figures~4 and~5. They come from one set of runs: on each map of Section~\ref{sec:S2} and under each sampling scenario, 200 replicates, each observing 35\% of the map and using half of the observed units to train and half to calibrate, with the six methods applied to the same draws at $\alpha = 0.1$; sLSCP, run with its authors' package, uses the first 50 replicates on ERA5 and FIA (Section~\ref{sec:S4-slscp}). %
The simulated populations of Figure~\ref{fig:S3-sim} were run separately and are described in Section~\ref{sec:S3-sim}.

\subsection{Sampling scenarios on each map}
\label{sec:S3-designs}

Each sampling scenario of Section~2.4 uses a standardized, map-specific accessibility score $a_i$ (Table~\ref{tab:S3-designs}). %

\textit{Unequal probability.} A Poisson sample with $\pi_i$ proportional to $\exp(a_i)$, truncated to $[0.05, 0.6]$ and rescaled, repeatedly, so that the $\pi_i$ sum to 35\% of the map. The truncation caps the ratio of the largest to the smallest $\pi_i$ at 12; Table~\ref{tab:S3-designs} gives the realized ranges. %

\textit{Cluster sample.} A simple random sample of 35\% of the clusters, described in Section~\ref{sec:S6}. %

\textit{Nonrandom sites.} The 35\% of units with the largest values of $a_i + 0.3 Z_i$, with $Z_i$ independent standard normal. GeoUniCP estimates the inclusion probabilities by a cross-fitted gradient-boosting classifier of sampled against unsampled units, using the standardized predictors and coordinates (and, on the county map, the accessibility score, which is not among the predictors), so that the classifier sees everything the selection rule uses except the noise. It weights by the estimated odds $(1-\hat{\pi}_i)/\hat{\pi}_i$ and withholds a finite interval from every unobserved unit whose $\hat{\pi}_i$ falls below the first percentile of $\hat{\pi}$ over the sample (Section~S7). %

\textit{New region.} In each replicate one predefined region with at least 60 units is held out (Section~\ref{sec:S2-regions}), and 35\% of the map is observed outside it, or every unit outside it when fewer remain, as for PM2.5 when the east is held out. Within the held-out region, simple random audits of 10, 20, 30, 50 and 100 units are drawn, each size only when it is at most half the region. %

\textit{Methods.} Split CP, LSCP \citep{mao2024}, GeoSIMCP \citep{luo2026} and GeoCP \citep{lou2025} are the published versions, applied to the absolute residual of the random forest, with their tuning parameters chosen on the training half only: the bandwidth of GeoCP, the similarity weight and bandwidth of GeoSIMCP, and the number of neighbors of LSCP. sLSCP, the smoothed LSCP of \citet{mao2024}, is run with the authors' package on the residuals of the same random forest, with its bandwidth chosen once per map on calibration units (Section~\ref{sec:S4-slscp}); like LSCP, it adds the audited units to its calibration pool in a new region. GeoUniCP uses the regression-kriged score of Section~3.3 (Section~S5) and the setting that each sampling scenario calls for: equal weights for the random sample; the odds $(1-\pi_i)/\pi_i$ under unequal probability; a split by cluster and the cluster atom for the cluster sample; the estimated odds and the gate for nonrandom sites; and calibration on the audited units alone in a new region. The first two add the randomized kernel, which is dropped when its tuning on the training fold finds no bandwidth that keeps infinite intervals rare (Section~S5); the last three use the weighted quantile without it. %

\textit{Measures.} Coverage is the share of the unobserved units whose interval contains the true value, averaged over the 200 replicates (50 for sLSCP on ERA5 and FIA); its Monte Carlo standard error is the standard deviation over replicates divided by the square root of their number. For cluster samples, Theorem~2 bounds a ratio of expectations instead; Section~\ref{sec:S6} shows that it equals the mean reported here to within 0.0005. Worst-region coverage is defined in Section~\ref{sec:S2-regions}. The interval score \citep{gneitingraftery2007} at level $\alpha$ is averaged over the unobserved units that receive a finite interval; infinite intervals count as covering and their shares are reported separately. Efficiency is split CP's interval score divided by the method's: on each map, the reciprocal of the median over replicates of the ratio of the method's interval score to split CP's on the same draw. For nonrandom sites, coverage and interval score are computed for every method on the units that GeoUniCP does not withhold. %

\begin{table}[tbp]
\caption{Sampling scenarios on each benchmark map. Units are counted in the population of each map. The accessibility score defines the inclusion probabilities $\pi$ under unequal probability and the selection of nonrandom sites; the next two columns give the range of $\pi$ and the ratio of its largest to its smallest value. The last two columns give the numbers of units audited in the largest and in the smallest held-out region; each audit size is used only when it is at most half the region.} %
\label{tab:S3-designs}
\centering
\small
\begin{tabularx}{\textwidth}{@{}lrYccrr@{}}
\toprule
& & & & & \multicolumn{2}{c}{Audits} \\
\cmidrule(l){6-7}
Map & Units & Accessibility score & Range of $\pi$ & Ratio & Largest & Smallest \\
\midrule
ERA5 temperature & 12,000 & Surface pressure & 0.053--0.600 & 11.3 & 10--100 & 10--100 \\ %
FIA forest biomass & 12,000 & Low elevation and gentle slope & 0.059--0.600 & 10.2 & 10--100 & 10--50 \\ %
County life expectancy & 1,548 & Log population (2000) & 0.117--0.600 & 5.1 & 10--30 & 10--30 \\ %
China PM2.5 & 1,415 & Surface pressure & 0.050--0.536 & 10.7 & 10--100 & 10--50 \\ %
Seattle house sales & 3,000 & Closeness to the center of the sales & 0.063--0.600 & 9.5 & 10--100 & 10--100 \\ %
\bottomrule
\end{tabularx}
\end{table}

\subsection{Coverage, locality and efficiency on each map}
\label{sec:S3-results}

Table~\ref{tab:S3-coverage} gives the coverage behind Figure~4, except for split CP in a new region, which Figure~4 shows without an audit (Table~\ref{tab:S3-region}). In the 20 settings with a guarantee, GeoUniCP's mean coverage was between 0.902 and 0.932, and every one met the criterion of Section~2.4. Coverage exceeded the target most under cluster sampling, where the cluster atom adds a finite-sample margin (Section~\ref{sec:S6}). %
Under the random sample, GeoCP covered 0.898 to 0.908 of the unobserved units, close to its target, as expected in the setting it was designed for. Under unequal probability and cluster sampling, the published methods, which do not use the design, covered 0.741 to 0.909. Split CP lost coverage under unequal probability on the maps where model error is larger at the places the design rarely samples (Section~\ref{sec:S3-pps}), and under cluster sampling, where it split the units at random, it covered 0.823 to 0.895 (Section~\ref{sec:S6}). %

Table~\ref{tab:S3-worst} gives worst-region coverage. GeoUniCP had the highest worst-region coverage under unequal probability and cluster sampling on every map. Under the random sample, GeoCP was as high on ERA5 and the county map (0.871 and 0.738, against 0.869 and 0.736 for GeoUniCP), and so was sLSCP on the county map (0.737). In a new region, GeoUniCP and split CP, both calibrated on the audit, were within 0.003 of each other on every map, while the published methods, which add the audited units to a calibration pool drawn from the source, reached 0.581 to 0.822. %
On the county map, worst-region coverage was low for every method, because the minimum is taken over many states, each with few unobserved counties; a guarantee for each state would need the calibration by group of Section~3.3, which the runs on these maps did not use.

Table~\ref{tab:S3-efficiency} gives efficiency. Without sLSCP, GeoUniCP was the most efficient method in 17 of the 25 settings, including all ten under the random sample and unequal probability; in the other eight, all under cluster sampling, nonrandom sites or a new region, a published method was slightly more efficient, and the efficiencies of all methods there lay between 0.916 and 1.164. With sLSCP, GeoUniCP was the most efficient in 12 settings. sLSCP was the most efficient in 12: on the county and PM2.5 maps under every scenario, with efficiencies of 1.03 to 1.19 against 0.92 to 1.09 for GeoUniCP, and on ERA5 under cluster sampling and in a new region (1.19 and 1.16, against 1.15 and 1.05); GeoSIMCP was the most efficient on Seattle under cluster sampling. The largest gains were on ERA5 and FIA, where GeoUniCP's efficiency was 1.050 to 2.388, that is, interval scores 0.42 to 0.95 times split CP's. GeoUniCP was less efficient than split CP in four settings, all on the county and PM2.5 maps (0.916 to 0.989); on Seattle under cluster sampling the two were equal to three decimals, with an interval-score ratio of 1.0003. %

\begin{table}[tbp]
\caption{Coverage of the unobserved units on the benchmark maps (target 0.90), mean over 200 replicates (sLSCP: 50 on ERA5 and FIA), with the Monte Carlo standard error times 1,000 in parentheses. Under cluster sampling, the published methods split the observed units at random. For nonrandom sites, coverage is computed for every method on the units that GeoUniCP does not withhold. In a new region, coverage is averaged over the audit sizes; GeoUniCP and split CP calibrate on the audited units alone, and the other methods add them to their calibration pool.} %
\label{tab:S3-coverage}
\centering
\small
\begin{tabular}{@{}lccccc@{}}
\toprule
& \begin{tabular}[b]{@{}c@{}}Random\\ sample\end{tabular} & \begin{tabular}[b]{@{}c@{}}Unequal\\ probability\end{tabular} & \begin{tabular}[b]{@{}c@{}}Cluster\\ sample\end{tabular} & \begin{tabular}[b]{@{}c@{}}Nonrandom\\ sites\end{tabular} & \begin{tabular}[b]{@{}c@{}}New\\ region\end{tabular} \\
\midrule
\multicolumn{6}{@{}l}{\textit{ERA5 temperature}} \\
\quad Split CP & 0.900 (0.5) & 0.728 (1.0) & 0.831 (1.4) & 0.838 (0.9) & 0.901 (2.0) \\ %
\quad LSCP & 0.886 (1.0) & 0.844 (1.1) & 0.741 (2.0) & 0.832 (1.1) & 0.755 (3.8) \\ %
\quad sLSCP & 0.903 (1.1) & 0.861 (1.9) & 0.744 (3.3) & 0.857 (2.1) & 0.794 (5.5) \\ %
\quad GeoSIMCP & 0.906 (0.6) & 0.844 (1.4) & 0.779 (1.8) & 0.846 (0.9) & 0.713 (5.1) \\ %
\quad GeoCP & 0.907 (0.6) & 0.856 (1.5) & 0.779 (1.7) & 0.858 (1.1) & 0.782 (4.7) \\ %
\quad GeoUniCP & 0.902 (0.5) & 0.902 (0.9) & 0.903 (1.3) & 0.867 (6.5) & 0.904 (2.0) \\ %
\addlinespace
\multicolumn{6}{@{}l}{\textit{FIA forest biomass}} \\
\quad Split CP & 0.900 (0.5) & 0.811 (0.7) & 0.895 (2.2) & 0.901 (0.7) & 0.902 (1.8) \\ %
\quad LSCP & 0.875 (1.0) & 0.886 (1.1) & 0.858 (1.5) & 0.872 (1.3) & 0.873 (3.3) \\ %
\quad sLSCP & 0.891 (0.8) & 0.858 (1.9) & 0.871 (1.4) & 0.887 (1.6) & 0.804 (5.4) \\ %
\quad GeoSIMCP & 0.918 (0.5) & 0.880 (0.9) & 0.909 (1.3) & 0.917 (0.8) & 0.893 (8.3) \\ %
\quad GeoCP & 0.901 (0.6) & 0.896 (1.1) & 0.890 (1.4) & 0.901 (0.9) & 0.867 (3.9) \\ %
\quad GeoUniCP & 0.903 (0.5) & 0.903 (0.9) & 0.932 (0.7) & 0.877 (4.4) & 0.902 (1.8) \\ %
\addlinespace
\multicolumn{6}{@{}l}{\textit{County life expectancy}} \\
\quad Split CP & 0.902 (1.5) & 0.887 (1.4) & 0.885 (1.8) & 0.895 (1.5) & 0.905 (3.3) \\ %
\quad LSCP & 0.871 (1.8) & 0.851 (1.8) & 0.851 (2.0) & 0.852 (2.2) & 0.864 (5.0) \\ %
\quad sLSCP & 0.893 (1.4) & 0.872 (1.6) & 0.872 (1.8) & 0.882 (1.6) & 0.883 (4.0) \\ %
\quad GeoSIMCP & 0.893 (1.6) & 0.875 (1.5) & 0.875 (2.0) & 0.885 (1.7) & 0.892 (4.5) \\ %
\quad GeoCP & 0.899 (1.5) & 0.884 (1.4) & 0.883 (1.8) & 0.892 (1.5) & 0.895 (4.5) \\ %
\quad GeoUniCP & 0.903 (1.4) & 0.908 (1.8) & 0.914 (1.4) & 0.774 (12.4) & 0.904 (3.5) \\ %
\addlinespace
\multicolumn{6}{@{}l}{\textit{China PM2.5}} \\
\quad Split CP & 0.901 (1.6) & 0.835 (2.1) & 0.823 (2.9) & 0.877 (2.0) & 0.909 (2.0) \\ %
\quad LSCP & 0.847 (1.7) & 0.811 (2.3) & 0.748 (2.7) & 0.820 (2.2) & 0.812 (6.4) \\ %
\quad sLSCP & 0.881 (1.6) & 0.847 (2.1) & 0.796 (4.2) & 0.874 (2.1) & 0.805 (3.7) \\ %
\quad GeoSIMCP & 0.879 (4.0) & 0.837 (2.8) & 0.795 (3.5) & 0.870 (2.0) & 0.765 (8.1) \\ %
\quad GeoCP & 0.898 (1.5) & 0.839 (2.3) & 0.808 (2.8) & 0.878 (2.1) & 0.796 (6.3) \\ %
\quad GeoUniCP & 0.902 (1.6) & 0.906 (2.4) & 0.915 (2.3) & 0.866 (6.4) & 0.909 (1.9) \\ %
\addlinespace
\multicolumn{6}{@{}l}{\textit{Seattle house sales}} \\
\quad Split CP & 0.903 (1.0) & 0.914 (1.0) & 0.882 (1.5) & 0.904 (1.3) & 0.905 (2.0) \\ %
\quad LSCP & 0.880 (1.7) & 0.886 (1.7) & 0.860 (2.1) & 0.871 (2.3) & 0.858 (3.6) \\ %
\quad sLSCP & 0.854 (1.1) & 0.811 (1.7) & 0.823 (1.8) & 0.825 (2.1) & 0.771 (2.3) \\ %
\quad GeoSIMCP & 0.889 (1.2) & 0.904 (1.1) & 0.865 (1.8) & 0.896 (1.4) & 0.798 (8.6) \\ %
\quad GeoCP & 0.908 (1.1) & 0.908 (1.5) & 0.887 (1.5) & 0.898 (1.6) & 0.853 (6.4) \\ %
\quad GeoUniCP & 0.903 (1.0) & 0.905 (1.5) & 0.929 (1.2) & 0.870 (7.4) & 0.905 (1.8) \\ %
\bottomrule
\end{tabular}
\end{table}

\begin{table}[tbp]
\caption{Worst-region coverage on the benchmark maps (Section~\ref{sec:S2-regions}): the lowest coverage among the predefined regions with at least 15 unobserved units, averaged over replicates; in a new region, the lowest coverage among the held-out regions, averaged over the replicates that hold each region out. Nonrandom sites, for which coverage is compared on the units not withheld, are in Tables~\ref{tab:S3-coverage} and~\ref{tab:S3-nonrandom}.} %
\label{tab:S3-worst}
\centering
\small
\begin{tabular}{@{}lcccc@{}}
\toprule
& \begin{tabular}[b]{@{}c@{}}Random\\ sample\end{tabular} & \begin{tabular}[b]{@{}c@{}}Unequal\\ probability\end{tabular} & \begin{tabular}[b]{@{}c@{}}Cluster\\ sample\end{tabular} & \begin{tabular}[b]{@{}c@{}}New\\ region\end{tabular} \\
\midrule
\multicolumn{5}{@{}l}{\textit{ERA5 temperature}} \\
\quad Split CP & 0.683 & 0.441 & 0.541 & 0.895 \\ %
\quad LSCP & 0.851 & 0.789 & 0.645 & 0.670 \\ %
\quad sLSCP & 0.865 & 0.801 & 0.636 & 0.743 \\ %
\quad GeoSIMCP & 0.846 & 0.753 & 0.677 & 0.602 \\ %
\quad GeoCP & 0.871 & 0.795 & 0.681 & 0.691 \\ %
\quad GeoUniCP & 0.869 & 0.858 & 0.825 & 0.896 \\ %
\addlinespace
\multicolumn{5}{@{}l}{\textit{FIA forest biomass}} \\
\quad Split CP & 0.681 & 0.540 & 0.666 & 0.895 \\ %
\quad LSCP & 0.821 & 0.820 & 0.775 & 0.808 \\ %
\quad sLSCP & 0.779 & 0.610 & 0.719 & 0.779 \\ %
\quad GeoSIMCP & 0.820 & 0.747 & 0.800 & 0.688 \\ %
\quad GeoCP & 0.827 & 0.780 & 0.774 & 0.821 \\ %
\quad GeoUniCP & 0.867 & 0.860 & 0.858 & 0.893 \\ %
\addlinespace
\multicolumn{5}{@{}l}{\textit{County life expectancy}} \\
\quad Split CP & 0.723 & 0.690 & 0.664 & 0.897 \\ %
\quad LSCP & 0.679 & 0.656 & 0.622 & 0.780 \\ %
\quad sLSCP & 0.737 & 0.708 & 0.657 & 0.822 \\ %
\quad GeoSIMCP & 0.722 & 0.691 & 0.659 & 0.817 \\ %
\quad GeoCP & 0.738 & 0.721 & 0.678 & 0.815 \\ %
\quad GeoUniCP & 0.736 & 0.748 & 0.731 & 0.896 \\ %
\addlinespace
\multicolumn{5}{@{}l}{\textit{China PM2.5}} \\
\quad Split CP & 0.729 & 0.647 & 0.642 & 0.908 \\ %
\quad LSCP & 0.758 & 0.677 & 0.672 & 0.729 \\ %
\quad sLSCP & 0.791 & 0.720 & 0.711 & 0.763 \\ %
\quad GeoSIMCP & 0.771 & 0.686 & 0.691 & 0.727 \\ %
\quad GeoCP & 0.780 & 0.676 & 0.697 & 0.726 \\ %
\quad GeoUniCP & 0.867 & 0.865 & 0.881 & 0.906 \\ %
\addlinespace
\multicolumn{5}{@{}l}{\textit{Seattle house sales}} \\
\quad Split CP & 0.833 & 0.856 & 0.795 & 0.899 \\ %
\quad LSCP & 0.835 & 0.838 & 0.794 & 0.795 \\ %
\quad sLSCP & 0.782 & 0.664 & 0.722 & 0.761 \\ %
\quad GeoSIMCP & 0.818 & 0.843 & 0.778 & 0.581 \\ %
\quad GeoCP & 0.858 & 0.851 & 0.816 & 0.711 \\ %
\quad GeoUniCP & 0.867 & 0.859 & 0.867 & 0.902 \\ %
\bottomrule
\end{tabular}
\end{table}

\begin{table}[tbp]
\caption{Efficiency on the benchmark maps: split CP's interval score divided by the method's, as the reciprocal of the median over replicates of the paired ratio; split CP has efficiency 1 by definition. Values above 1 favor the method. Interval scores average over the units with a finite interval; for nonrandom sites, over the units not withheld.} %
\label{tab:S3-efficiency}
\centering
\small
\begin{tabular}{@{}lccccc@{}}
\toprule
& \begin{tabular}[b]{@{}c@{}}Random\\ sample\end{tabular} & \begin{tabular}[b]{@{}c@{}}Unequal\\ probability\end{tabular} & \begin{tabular}[b]{@{}c@{}}Cluster\\ sample\end{tabular} & \begin{tabular}[b]{@{}c@{}}Nonrandom\\ sites\end{tabular} & \begin{tabular}[b]{@{}c@{}}New\\ region\end{tabular} \\
\midrule
\multicolumn{6}{@{}l}{\textit{ERA5 temperature}} \\
\quad LSCP & 1.269 & 1.535 & 1.106 & 1.245 & 0.972 \\ %
\quad sLSCP & 1.574 & 1.670 & 1.188 & 1.403 & 1.161 \\ %
\quad GeoSIMCP & 1.286 & 1.506 & 1.161 & 1.198 & 0.909 \\ %
\quad GeoCP & 1.264 & 1.532 & 1.164 & 1.273 & 1.020 \\ %
\quad GeoUniCP & 1.598 & 1.829 & 1.147 & 1.687 & 1.050 \\ %
\addlinespace
\multicolumn{6}{@{}l}{\textit{FIA forest biomass}} \\
\quad LSCP & 1.361 & 1.343 & 1.291 & 1.198 & 1.003 \\ %
\quad sLSCP & 1.414 & 1.378 & 1.323 & 1.235 & 1.007 \\ %
\quad GeoSIMCP & 1.802 & 1.872 & 1.775 & 1.694 & 1.119 \\ %
\quad GeoCP & 1.346 & 1.349 & 1.316 & 1.240 & 0.997 \\ %
\quad GeoUniCP & 2.247 & 2.388 & 2.002 & 1.971 & 1.604 \\ %
\addlinespace
\multicolumn{6}{@{}l}{\textit{County life expectancy}} \\
\quad LSCP & 1.011 & 1.004 & 1.000 & 1.012 & 0.998 \\ %
\quad sLSCP & 1.054 & 1.049 & 1.035 & 1.054 & 1.050 \\ %
\quad GeoSIMCP & 1.009 & 1.006 & 1.006 & 1.010 & 1.009 \\ %
\quad GeoCP & 1.015 & 1.017 & 1.012 & 1.019 & 1.004 \\ %
\quad GeoUniCP & 1.017 & 1.022 & 0.989 & 0.916 & 0.973 \\ %
\addlinespace
\multicolumn{6}{@{}l}{\textit{China PM2.5}} \\
\quad LSCP & 1.058 & 1.029 & 0.967 & 0.951 & 0.975 \\ %
\quad sLSCP & 1.187 & 1.182 & 1.026 & 1.104 & 1.106 \\ %
\quad GeoSIMCP & 1.073 & 1.040 & 1.020 & 1.003 & 1.007 \\ %
\quad GeoCP & 1.071 & 1.023 & 1.022 & 1.003 & 1.002 \\ %
\quad GeoUniCP & 1.088 & 1.094 & 1.002 & 0.967 & 1.001 \\ %
\addlinespace
\multicolumn{6}{@{}l}{\textit{Seattle house sales}} \\
\quad LSCP & 1.030 & 1.010 & 1.022 & 1.003 & 1.010 \\ %
\quad sLSCP & 1.060 & 0.956 & 0.986 & 0.968 & 1.027 \\ %
\quad GeoSIMCP & 1.037 & 1.027 & 1.025 & 1.017 & 0.990 \\ %
\quad GeoCP & 1.024 & 1.000 & 1.020 & 1.001 & 1.004 \\ %
\quad GeoUniCP & 1.142 & 1.130 & 1.000 & 1.038 & 1.065 \\ %
\bottomrule
\end{tabular}
\end{table}

\subsection{Averages over the five maps}
\label{sec:S3-averages}

Table~\ref{tab:S3-averages} gives the values plotted in Figure~5: for each sampling scenario, worst-region coverage averaged over the five maps (for nonrandom sites, the coverage of the units not withheld), and the geometric mean over the maps of the efficiency of Table~\ref{tab:S3-efficiency}. %

\begin{table}[tbp]
\caption{Averages over the five maps, as plotted in Figure~5. Coverage rows give the mean over maps of worst-region coverage, or, for nonrandom sites, of coverage on the units that GeoUniCP does not withhold; efficiency rows give the geometric mean over maps of the efficiency in Table~\ref{tab:S3-efficiency}.}
\label{tab:S3-averages}
\centering
\footnotesize
\setlength{\tabcolsep}{4pt}
\begin{tabular}{@{}llcccccc@{}}
\toprule
Sampling scenario & Measure & Split CP & LSCP & sLSCP & GeoSIMCP & GeoCP & GeoUniCP \\
\midrule
Random sample & Worst region & 0.730 & 0.789 & 0.791 & 0.795 & 0.815 & 0.841 \\ %
 & Efficiency & 1.00 & 1.14 & 1.24 & 1.21 & 1.14 & 1.35 \\ %
Unequal probability & Worst region & 0.635 & 0.756 & 0.700 & 0.744 & 0.765 & 0.838 \\ %
 & Efficiency & 1.00 & 1.17 & 1.22 & 1.25 & 1.17 & 1.41 \\ %
Cluster sample & Worst region & 0.662 & 0.702 & 0.689 & 0.721 & 0.729 & 0.832 \\ %
 & Efficiency & 1.00 & 1.07 & 1.10 & 1.17 & 1.10 & 1.18 \\ %
Nonrandom sites & Coverage, same units & 0.883 & 0.850 & 0.865 & 0.883 & 0.885 & 0.851 \\ %
 & Efficiency & 1.00 & 1.08 & 1.14 & 1.16 & 1.10 & 1.25 \\ %
New region & Worst region & 0.899 & 0.756 & 0.773 & 0.683 & 0.753 & 0.899 \\ %
 & Efficiency & 1.00 & 0.99 & 1.07 & 1.00 & 1.01 & 1.12 \\ %
\bottomrule
\end{tabular}
\end{table}

\subsection{Unequal probability}
\label{sec:S3-pps}

Table~\ref{tab:S3-pps} adds the coverage of the third of the unobserved units with the lowest inclusion probabilities, and two variants of GeoUniCP. Split CP's loss sat where the sample was thin: on the lowest third it covered 0.518 on ERA5, 0.698 on FIA and 0.726 on PM2.5, against 0.894 to 0.917 for GeoUniCP, and on Seattle, where it lost nothing, 0.912. %
GeoUniCP (design ignored) uses the same score and randomized kernel without the weights. It covered 0.887 to 0.908 of all unobserved units, below 0.90 on four maps, and 0.865 to 0.915 of the lowest third: the kriged score reduced the loss but did not remove it. GeoUniCP (by $\pi$ tercile) calibrates within terciles of $\pi$ (Section~3.3) and covered 0.904 to 0.919 of the lowest third. %

\begin{table}[tbp]
\caption{Unequal probability: coverage of all unobserved units and of the third of the unobserved units with the lowest inclusion probabilities, mean over 200 replicates (sLSCP: 50 on ERA5 and FIA). GeoUniCP (design ignored) drops the weights; GeoUniCP (by $\pi$ tercile) calibrates within terciles of $\pi$.} %
\label{tab:S3-pps}
\centering
\small
\begin{tabular}{@{}lccccc@{}}
\toprule
& ERA5 & FIA & Counties & PM2.5 & Seattle \\
\midrule
\multicolumn{6}{@{}l}{\textit{All unobserved units}} \\
\quad Split CP & 0.728 & 0.811 & 0.887 & 0.835 & 0.914 \\ %
\quad LSCP & 0.844 & 0.886 & 0.851 & 0.811 & 0.886 \\ %
\quad sLSCP & 0.861 & 0.858 & 0.872 & 0.847 & 0.811 \\ %
\quad GeoSIMCP & 0.844 & 0.880 & 0.875 & 0.837 & 0.904 \\ %
\quad GeoCP & 0.856 & 0.896 & 0.884 & 0.839 & 0.908 \\ %
\quad GeoUniCP (design ignored) & 0.898 & 0.893 & 0.887 & 0.892 & 0.908 \\ %
\quad GeoUniCP & 0.902 & 0.903 & 0.908 & 0.906 & 0.905 \\ %
\quad GeoUniCP (by $\pi$ tercile) & 0.905 & 0.905 & 0.912 & 0.911 & 0.909 \\ %
\addlinespace
\multicolumn{6}{@{}l}{\textit{Third of units with the lowest $\pi$}} \\
\quad Split CP & 0.518 & 0.698 & 0.859 & 0.726 & 0.912 \\ %
\quad LSCP & 0.808 & 0.892 & 0.820 & 0.746 & 0.884 \\ %
\quad sLSCP & 0.822 & 0.816 & 0.839 & 0.784 & 0.744 \\ %
\quad GeoSIMCP & 0.781 & 0.836 & 0.845 & 0.750 & 0.901 \\ %
\quad GeoCP & 0.804 & 0.889 & 0.856 & 0.745 & 0.900 \\ %
\quad GeoUniCP (design ignored) & 0.892 & 0.879 & 0.865 & 0.877 & 0.915 \\ %
\quad GeoUniCP & 0.898 & 0.897 & 0.894 & 0.905 & 0.917 \\ %
\quad GeoUniCP (by $\pi$ tercile) & 0.904 & 0.905 & 0.919 & 0.919 & 0.914 \\ %
\bottomrule
\end{tabular}
\end{table}

\subsection{What supplies validity and efficiency: an ablation}
\label{sec:S3-ablation}

On the draws of the unequal-probability scenario we crossed four scores, two weightings and two thresholds. The scores are the absolute residual $|y-\hat\mu(x)|$ of split CP, the studentized residual, the regression-kriged residual without residual quantiles, and GeoUniCP's default score, whose kriging and quantiles are kept or dropped by the training-fold guard (Section~\ref{sec:S5}). The weights are equal or the design odds $(1-\pi_i)/\pi_i$. The threshold is the weighted quantile with the atom, without or with the randomized kernel. Split CP, weighted split CP, GeoUniCP and GeoUniCP (design ignored) are four of the sixteen variants, and three of them reproduce Table~\ref{tab:S3-pps} draw by draw. %
Tables~\ref{tab:S3-abl-cov} to~\ref{tab:S3-abl-eff} give the results.

The weights supplied validity. Every weighted variant met the criterion of Section~2.4 on every map, weighted split CP included (0.900 to 0.912), and every unweighted variant met it on Seattle only; with GeoUniCP's score but without the weights, coverage on the other four maps was 0.887 to 0.898. In the least-sampled third the weights and the score complemented each other: weighted split CP covered 0.808 to 0.908, GeoUniCP (design ignored) 0.865 to 0.915, and GeoUniCP 0.894 to 0.917. The score supplied efficiency. Studentizing raised the mean efficiency from 1.00 to 1.32, kriging to 1.37 and the residual quantiles to 1.41, with or without the weights; the randomized kernel helped the absolute residual (1.00 to 1.11) and changed little once the score was studentized. Under GeoUniCP's score, the guard kept kriging in 90\% of the replicates on ERA5, 28\% on FIA, 41\% on the county map, 49\% on PM2.5 and 97\% on Seattle, and the residual quantiles in 76\%, 100\%, 4\%, 15\% and 29\%.

\begin{table}[htbp]
\caption{Ablation under unequal probability: coverage of all unobserved units, mean over 200 replicates; Monte Carlo standard errors at most 0.003. Weights: none, equal weights; odds, $(1-\pi_i)/\pi_i$. Kernel: off, weighted quantile with the atom; on, randomized kernel. Absolute, none, off is split CP; absolute, odds, off is weighted split CP; GeoUniCP's score with odds and the kernel is GeoUniCP, and without the weights GeoUniCP (design ignored).}
\label{tab:S3-abl-cov}
\centering
\footnotesize
\begin{tabular}{@{}lllccccc@{}}
\toprule
Score & Weights & Kernel & ERA5 & FIA & County & PM2.5 & Seattle \\
\midrule
Absolute & none & off & 0.728 & 0.811 & 0.887 & 0.835 & 0.914 \\
 & none & on & 0.824 & 0.877 & 0.887 & 0.835 & 0.914 \\
 & odds & off & 0.900 & 0.903 & 0.906 & 0.912 & 0.906 \\
 & odds & on & 0.902 & 0.904 & 0.906 & 0.912 & 0.907 \\
\addlinespace
Studentized & none & off & 0.884 & 0.888 & 0.887 & 0.890 & 0.904 \\
 & none & on & 0.887 & 0.889 & 0.888 & 0.891 & 0.906 \\
 & odds & off & 0.900 & 0.901 & 0.906 & 0.907 & 0.905 \\
 & odds & on & 0.902 & 0.903 & 0.907 & 0.907 & 0.906 \\
\addlinespace
Kriged & none & off & 0.896 & 0.888 & 0.887 & 0.892 & 0.909 \\
 & none & on & 0.896 & 0.890 & 0.887 & 0.892 & 0.909 \\
 & odds & off & 0.901 & 0.901 & 0.908 & 0.905 & 0.905 \\
 & odds & on & 0.902 & 0.904 & 0.908 & 0.906 & 0.906 \\
\addlinespace
GeoUniCP's & none & off & 0.897 & 0.890 & 0.886 & 0.892 & 0.908 \\
 & none & on & 0.898 & 0.893 & 0.887 & 0.892 & 0.908 \\
 & odds & off & 0.901 & 0.901 & 0.907 & 0.906 & 0.904 \\
 & odds & on & 0.902 & 0.903 & 0.908 & 0.906 & 0.905 \\
\bottomrule
\end{tabular}
\end{table}

\begin{table}[htbp]
\caption{Ablation under unequal probability: coverage of the third of the unobserved units with the lowest inclusion probabilities, mean over 200 replicates.}
\label{tab:S3-abl-low}
\centering
\footnotesize
\begin{tabular}{@{}lllccccc@{}}
\toprule
Score & Weights & Kernel & ERA5 & FIA & County & PM2.5 & Seattle \\
\midrule
Absolute & none & off & 0.518 & 0.698 & 0.859 & 0.726 & 0.912 \\
 & none & on & 0.725 & 0.847 & 0.859 & 0.726 & 0.912 \\
 & odds & off & 0.808 & 0.836 & 0.884 & 0.848 & 0.908 \\
 & odds & on & 0.832 & 0.878 & 0.888 & 0.848 & 0.910 \\
\addlinespace
Studentized & none & off & 0.857 & 0.872 & 0.865 & 0.873 & 0.903 \\
 & none & on & 0.865 & 0.872 & 0.866 & 0.873 & 0.906 \\
 & odds & off & 0.878 & 0.887 & 0.890 & 0.903 & 0.910 \\
 & odds & on & 0.887 & 0.896 & 0.893 & 0.903 & 0.911 \\
\addlinespace
Kriged & none & off & 0.888 & 0.871 & 0.864 & 0.877 & 0.915 \\
 & none & on & 0.889 & 0.872 & 0.865 & 0.877 & 0.917 \\
 & odds & off & 0.893 & 0.887 & 0.892 & 0.904 & 0.916 \\
 & odds & on & 0.896 & 0.897 & 0.895 & 0.904 & 0.916 \\
\addlinespace
GeoUniCP's & none & off & 0.891 & 0.875 & 0.864 & 0.876 & 0.913 \\
 & none & on & 0.892 & 0.879 & 0.865 & 0.877 & 0.915 \\
 & odds & off & 0.895 & 0.888 & 0.891 & 0.905 & 0.916 \\
 & odds & on & 0.898 & 0.897 & 0.894 & 0.905 & 0.917 \\
\bottomrule
\end{tabular}
\end{table}

\begin{table}[htbp]
\caption{Ablation under unequal probability: efficiency, split CP's interval score divided by the variant's (inverse of the median paired ratio over 200 replicates), and its geometric mean over the five maps.}
\label{tab:S3-abl-eff}
\centering
\footnotesize
\begin{tabular}{@{}lllcccccc@{}}
\toprule
Score & Weights & Kernel & ERA5 & FIA & County & PM2.5 & Seattle & Mean \\
\midrule
Absolute & none & off & 1.000 & 1.000 & 1.000 & 1.000 & 1.000 & 1.000 \\
 & none & on & 1.334 & 1.266 & 1.000 & 1.000 & 1.000 & 1.111 \\
 & odds & off & 1.246 & 1.058 & 1.001 & 1.036 & 1.000 & 1.064 \\
 & odds & on & 1.393 & 1.184 & 1.003 & 1.037 & 0.999 & 1.114 \\
\addlinespace
Studentized & none & off & 1.651 & 2.050 & 1.023 & 1.083 & 1.052 & 1.316 \\
 & none & on & 1.661 & 2.058 & 1.024 & 1.084 & 1.050 & 1.318 \\
 & odds & off & 1.666 & 2.075 & 1.021 & 1.082 & 1.046 & 1.319 \\
 & odds & on & 1.670 & 2.083 & 1.018 & 1.083 & 1.044 & 1.320 \\
\addlinespace
Kriged & none & off & 1.819 & 2.051 & 1.025 & 1.093 & 1.131 & 1.364 \\
 & none & on & 1.818 & 2.061 & 1.025 & 1.094 & 1.129 & 1.365 \\
 & odds & off & 1.814 & 2.085 & 1.021 & 1.096 & 1.130 & 1.368 \\
 & odds & on & 1.809 & 2.090 & 1.019 & 1.096 & 1.126 & 1.366 \\
\addlinespace
GeoUniCP's & none & off & 1.852 & 2.390 & 1.024 & 1.097 & 1.136 & 1.414 \\
 & none & on & 1.850 & 2.391 & 1.023 & 1.097 & 1.130 & 1.412 \\
 & odds & off & 1.830 & 2.400 & 1.022 & 1.094 & 1.132 & 1.410 \\
 & odds & on & 1.829 & 2.388 & 1.022 & 1.094 & 1.130 & 1.407 \\
\bottomrule
\end{tabular}
\end{table}

\subsection{New region}
\label{sec:S3-region}

Without an audit no method has a guarantee for the held-out region (Table~\ref{tab:S3-region}): split CP covered 0.715 to 0.905 of its units, GeoUniCP calibrated on the source 0.744 to 0.886, and the published methods 0.617 to 0.938. The highest of these, sLSCP's 0.938 on FIA, counts the held-out units to which it gave no finite interval because they lie far from every calibration unit: 82\% of them on FIA, 68\% on Seattle, 32\% on PM2.5, 5\% on ERA5 and none on the county map. %
Calibrated on the audited units alone, GeoUniCP covered 0.895 to 0.913 at every audit size from 10 to 100. With 10 audits the common cutoff is the largest audited score. The fixed-rank law gives mean coverage $10/11=0.909$, consistent with the observed 0.909 to 0.913 (Section~S9). %
The county map, whose held-out states have 60 to 96 counties, has audits of 10 to 30 units only. %

\begin{table}[tbp]
\caption{New region: coverage of the units of the held-out region that were not audited, with the Monte Carlo standard error times 1,000 in parentheses. Upper panel: every method calibrated on the source region only, with no guarantee. Lower panel: GeoUniCP calibrated on the audited units alone, by number of audits. An audit size is used only in held-out regions at least twice as large, so the rows for 50 and 100 audits leave out the smallest regions, and dashes mark sizes that no held-out region allows.} %
\label{tab:S3-region}
\centering
\footnotesize
\setlength{\tabcolsep}{4pt}
\begin{tabular}{@{}lccccc@{}}
\toprule
& ERA5 & FIA & Counties & PM2.5 & Seattle \\
\midrule
\multicolumn{6}{@{}l}{\textit{Calibrated on the source region, without an audit}} \\
\quad Split CP & 0.715 (13.4) & 0.878 (14.9) & 0.905 (4.7) & 0.775 (11.8) & 0.806 (9.7) \\ %
\quad LSCP & 0.647 (7.2) & 0.842 (9.4) & 0.842 (8.0) & 0.715 (11.3) & 0.813 (8.3) \\ %
\quad sLSCP & 0.617 (18.3) & 0.938 (12.5) & 0.872 (4.9) & 0.806 (6.0) & 0.862 (3.8) \\ %
\quad GeoSIMCP & 0.650 (7.8) & 0.886 (9.4) & 0.891 (5.0) & 0.691 (10.4) & 0.780 (10.0) \\ %
\quad GeoCP & 0.667 (7.6) & 0.798 (11.3) & 0.891 (5.0) & 0.730 (9.2) & 0.821 (8.8) \\ %
\quad GeoUniCP (source only) & 0.744 (7.6) & 0.854 (8.2) & 0.886 (5.6) & 0.807 (8.1) & 0.807 (8.8) \\ %
\addlinespace
\multicolumn{6}{@{}l}{\textit{GeoUniCP calibrated on the audited units alone, by number of audits}} \\
\quad 10 audits & 0.913 (6.6) & 0.912 (5.8) & 0.913 (6.4) & 0.911 (5.7) & 0.909 (6.2) \\ %
\quad 20 audits & 0.901 (5.0) & 0.897 (4.7) & 0.898 (6.2) & 0.911 (3.9) & 0.907 (4.2) \\ %
\quad 30 audits & 0.899 (4.0) & 0.903 (4.0) & 0.901 (5.2) & 0.907 (3.7) & 0.905 (3.8) \\ %
\quad 50 audits & 0.905 (3.0) & 0.903 (2.9) & --- & 0.907 (2.9) & 0.903 (3.0) \\ %
\quad 100 audits & 0.900 (2.2) & 0.895 (2.6) & --- & 0.902 (3.2) & 0.902 (2.3) \\ %
\quad All audits & 0.904 (2.0) & 0.902 (1.8) & 0.904 (3.5) & 0.909 (1.9) & 0.905 (1.8) \\ %
\bottomrule
\end{tabular}
\end{table}

\subsection{Nonrandom sites}
\label{sec:S3-nonrandom}

Nonrandom sites carry no usable randomness, and no method has a guarantee (Section~3.6). Table~\ref{tab:S3-nonrandom} shows what GeoUniCP offers instead. It withheld a finite interval from 47\% to 78\% of the unobserved units. On the remaining units, GeoUniCP covered 0.774 to 0.877 and split CP 0.838 to 0.904, so the estimated weights supplied no guarantee. %
The diagnostics flagged the problem: the Kish effective sample size of the weights was 5.2 to 40.5 for samples of 495 to 4,200 units, and the gap between the estimated and the true weights, the total variation distance between the two normalized weight vectors over the sampled units above the gate, was 0.22 to 0.42; the true inclusion probabilities were obtained by repeating the selection rule 5,000 times. %
With the sensitivity parameter $\Gamma = 2$, GeoUniCP covered 0.910 to 0.956 of the units not withheld. Split CP, by contrast, covered 0.493 to 0.852 of all unobserved units without any warning. %

\begin{table}[tbp]
\caption{Nonrandom sites: diagnostics and coverage, mean over 200 replicates, with the Monte Carlo standard error times 1,000 in parentheses. Withheld units receive no finite interval from GeoUniCP. The Kish effective sample size is that of the estimated odds weights over the sample. The weight gap is the total variation distance between the normalized estimated and true weights over the sampled units above the gate (Theorem~3).} %
\label{tab:S3-nonrandom}
\centering
\footnotesize
\setlength{\tabcolsep}{4pt}
\begin{tabular}{@{}lccccc@{}}
\toprule
& ERA5 & FIA & Counties & PM2.5 & Seattle \\
\midrule
\multicolumn{6}{@{}l}{\textit{Diagnostics}} \\
\quad Unobserved units withheld (\%) & 65.5 & 78.2 & 73.0 & 47.4 & 63.4 \\ %
\quad Units observed & 4,200 & 4,200 & 542 & 495 & 1,050 \\ %
\quad Kish effective sample size & 15.7 & 40.5 & 5.2 & 13.6 & 9.7 \\ %
\quad Weight gap & 0.22 & 0.25 & 0.42 & 0.42 & 0.40 \\ %
\addlinespace
\multicolumn{6}{@{}l}{\textit{Coverage of the units not withheld}} \\
\quad GeoUniCP & 0.867 (6.5) & 0.877 (4.4) & 0.774 (12.4) & 0.866 (6.4) & 0.870 (7.4) \\ %
\quad GeoUniCP ($\Gamma = 2$) & 0.956 (2.6) & 0.956 (1.7) & 0.910 (5.8) & 0.952 (2.9) & 0.947 (3.1) \\ %
\quad Split CP & 0.838 (0.9) & 0.901 (0.7) & 0.895 (1.5) & 0.877 (2.0) & 0.904 (1.3) \\ %
\addlinespace
\multicolumn{6}{@{}l}{\textit{Coverage of all unobserved units}} \\
\quad Split CP, whole map & 0.493 & 0.762 & 0.852 & 0.771 & 0.759 \\ %
\bottomrule
\end{tabular}
\end{table}

\subsection{Simulated populations}
\label{sec:S3-sim}

\begin{figure}[tbp]
\centering
\includegraphics[width=\textwidth]{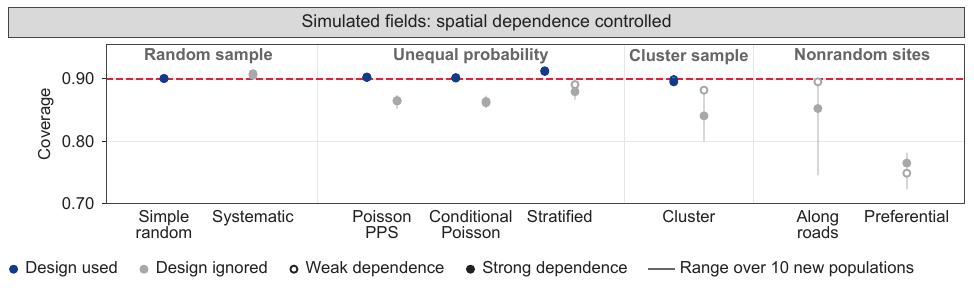}
\caption{Coverage of the unobserved cells on simulated populations of 2,500 cells with weak or strong residual spatial dependence, under eight designs, with the design used (for the cluster sample, a split by cluster) or ignored. Points are means over 500 replicates with 95\% Monte Carlo intervals; the dashed line marks the 0.90 target, and thin lines span ten further simulated populations (Section~\ref{sec:S4-seeds}).}
\label{fig:S3-sim}
\end{figure}

Each map has a single dependence structure, so Figure~\ref{fig:S3-sim} uses simulated populations whose dependence is controlled. A population is the 2,500 cells of a $50 \times 50$ grid on the unit square. The covariates are $x_1$, a smooth Gaussian random field with exponential covariance and range 0.15; $x_2$, a rougher one with range 0.05; $x_3$, independent standard normal noise; and an urbanness $u \in [0, 1]$ built from Gaussian bumps around three city centers. The outcome is %
\[
y = 1.5\,x_1 + \sin(1.5\,x_2) + 0.3\,x_3^2 + u + (1.4 - u)(0.85\,\eta + 0.5\,\varepsilon), %
\]
where $\varepsilon$ is independent standard normal noise and $\eta$ is a Gaussian random field with exponential covariance and range 0.02 for weak or 0.25 for strong residual dependence. The covariates are shared by the two populations. Each population is drawn once and held fixed, so that replicates vary only the sample and the split. %

The eight designs observe about 600 cells (24\%): a simple random sample; a systematic sample of every second cell in each direction from a random start (625 cells); a Poisson sample with $\pi_i$ proportional to $0.08 + u_i$, truncated to $[0.15, 0.7]$; a conditional Poisson sample with the same working probabilities, conditioned on 600 cells; a stratified simple random sample of 220, 80, 60 and 240 cells in the four quadrants; a simple random sample of 24 of the 100 blocks of $5 \times 5$ cells; the 600 cells closest to three straight roads; and a preferential Poisson sample with $\pi_i$ proportional to the exponential of the standardized outcome, truncated to $[0.005, 0.9]$. %
A random forest on the covariates and coordinates is fitted to a simple random sample of 40\% of the observed cells, drawn within strata for the stratified sample; for the cluster sample split by block, it is fitted to the cells of half of the sampled blocks. The remaining cells calibrate the absolute residual at $\alpha = 0.1$. Using the design means the exchange weights of Table~2: the odds for the Poisson sample, the odds of the working probabilities for the conditional Poisson sample, calibration within strata for the stratified sample, and a split by block for the cluster sample, which keeps the ordinary single-unit atom rather than the cluster atom of Section~\ref{sec:S6}. Each population, design and calibration was replicated 500 times. %
Ten further populations redraw $\eta$ and $\varepsilon$ with other seeds and keep everything else, with 100 replicates each. %

Table~\ref{tab:S3-simulated} gives the results. Using the design gave 0.895 to 0.913 under every probability design and both levels of dependence, and the ten further populations stayed within 0.889 to 0.916. Ignoring it gave 0.841 to 0.891, and weighting by $1/\pi$ rather than by the odds gave 0.894 to 0.896 under the two Poisson designs, because $1/\pi$ targets the whole population rather than the unobserved units. %
Stronger dependence lowered the coverage of the cluster sample split by unit from 0.882 to 0.841, with 59.8\% of replicates below 0.85, but left the split by block at 0.899 and 0.895. The systematic sample, whose single random start leaves no usable exchange distribution, covered 0.906 and 0.908; sites along roads covered 0.895 and 0.852, and preferential sites 0.748 and 0.765. Across the ten further populations, sites along roads under strong dependence covered as little as 0.746. %

\begin{table}[tbp]
\caption{Simulated populations of 2,500 cells (Figure~\ref{fig:S3-sim}): mean coverage of the unobserved cells over 500 replicates (Monte Carlo standard errors at most 0.002), percentage of replicates with coverage below 0.85, and the range of mean coverage over ten further populations with 100 replicates each.} %
\label{tab:S3-simulated}
\centering
\footnotesize
\setlength{\tabcolsep}{4pt}
\begin{tabular}{@{}lcccccc@{}}
\toprule
& \multicolumn{3}{c}{Weak dependence} & \multicolumn{3}{c}{Strong dependence} \\
\cmidrule(lr){2-4}\cmidrule(l){5-7}
& Coverage & \begin{tabular}[b]{@{}c@{}}Below\\ 0.85 (\%)\end{tabular} & \begin{tabular}[b]{@{}c@{}}Ten\\ populations\end{tabular} & Coverage & \begin{tabular}[b]{@{}c@{}}Below\\ 0.85 (\%)\end{tabular} & \begin{tabular}[b]{@{}c@{}}Ten\\ populations\end{tabular} \\
\midrule
\multicolumn{7}{@{}l}{\textit{Simple random sample}} \\
\quad Equal weights (design used) & 0.901 & 0.4 & 0.897--0.902 & 0.901 & 0.4 & 0.899--0.904 \\ %
\addlinespace[2pt]
\multicolumn{7}{@{}l}{\textit{Systematic sample}} \\
\quad Equal weights (no guarantee) & 0.906 & 0.2 & 0.902--0.907 & 0.908 & 0.0 & 0.900--0.911 \\ %
\addlinespace[2pt]
\multicolumn{7}{@{}l}{\textit{Poisson sample}} \\
\quad Odds weights (design used) & 0.902 & 1.2 & 0.898--0.905 & 0.903 & 1.2 & 0.900--0.905 \\ %
\quad Equal weights (design ignored) & 0.865 & 25.4 & 0.858--0.867 & 0.864 & 23.8 & 0.853--0.873 \\ %
\addlinespace[2pt]
\multicolumn{7}{@{}l}{\textit{Conditional Poisson sample}} \\
\quad Odds weights (design used) & 0.902 & 0.4 & 0.900--0.906 & 0.901 & 1.2 & 0.900--0.905 \\ %
\quad Equal weights (design ignored) & 0.864 & 25.8 & 0.855--0.867 & 0.862 & 27.4 & 0.854--0.872 \\ %
\addlinespace[2pt]
\multicolumn{7}{@{}l}{\textit{Stratified sample}} \\
\quad Within strata (design used) & 0.913 & 0.2 & 0.910--0.916 & 0.912 & 0.4 & 0.909--0.916 \\ %
\quad Equal weights (design ignored) & 0.891 & 0.8 & 0.891--0.898 & 0.879 & 6.4 & 0.867--0.899 \\ %
\addlinespace[2pt]
\multicolumn{7}{@{}l}{\textit{Cluster sample}} \\
\quad Split by block (design used) & 0.899 & 2.4 & 0.895--0.903 & 0.895 & 12.0 & 0.889--0.900 \\ %
\quad Split by unit (design ignored) & 0.882 & 6.6 & 0.874--0.887 & 0.841 & 59.8 & 0.800--0.860 \\ %
\addlinespace[2pt]
\multicolumn{7}{@{}l}{\textit{Sites along roads}} \\
\quad Equal weights (no guarantee) & 0.895 & 0.2 & 0.859--0.889 & 0.852 & 44.8 & 0.746--0.860 \\ %
\addlinespace[2pt]
\multicolumn{7}{@{}l}{\textit{Preferential sites}} \\
\quad Equal weights (no guarantee) & 0.748 & 99.8 & 0.756--0.781 & 0.765 & 99.4 & 0.723--0.765 \\ %
\bottomrule
\end{tabular}
\end{table}

\section{Further comparisons}
\label{sec:S4}

This section collects comparisons that support Section 4.2 but do not fit in the main text. Section~\ref{sec:S4-tasks} compares split CP, LSCP, GeoSIMCP, GeoCP and GeoUniCP on 16 further regression tasks under random splits and adds a regression-kriging reference that uses no design information; Section~\ref{sec:S4-maps} checks the comparisons of Section 4.2 map by map; Section~\ref{sec:S4-learners} changes the base learner and the scale model; Section~\ref{sec:S4-jx} adds the local quantile method of \citet{jiangxie2026}; Section~\ref{sec:S4-slscp} runs the smoothed LSCP of \citet*{mao2024} with its authors' code; Section~\ref{sec:S4-grts} applies GeoUniCP to spatially balanced samples, which Theorem 1 does not cover; and Section~\ref{sec:S4-seeds} repeats the simulated-field experiment of Figure~\ref{fig:S3-sim} on ten further populations.

Throughout, $\alpha=0.1$; the methods compared in a replicate share its draw, its split and its mean model; every hyperparameter is chosen on the training fold only (Section~\ref{sec:S11}); and split CP, GeoCP \citep*{lou2025}, GeoSIMCP \citep{luo2026} and LSCP \citep*{mao2024} use the absolute residual $|y-\hat\mu(x)|$, as the published code of the first three does (Section~\ref{sec:S11-baselines}). The interval score is that of \citet{gneitingraftery2007} at level $\alpha$. Efficiency is split CP's interval score divided by the method's, computed as in Figure 5: the median of the paired ratios over the replicates of a task, then the geometric mean over tasks. Worst-region coverage is the coverage of the worst-covered predefined region among those with at least 15 target units, averaged over replicates, unless stated otherwise.

\subsection{Sixteen random-split tasks and a regression-kriging reference}
\label{sec:S4-tasks}

\paragraph{Tasks.} Before the five maps of Section~4 were run under one protocol, the methods were compared on 16 regression tasks from 13 populations, each under a random split (Figure~\ref{fig:S-rose-tasks}).
Three tasks use the 12,000-unit subpopulations of ERA5 and FIA from Section~4, FIA once with all 12 attributes and once with the 7 attributes that do not describe stand structure.
Eight are county-level, age-adjusted prevalences among adults in 2022 from the PLACES project of the U.S.\ Centers for Disease Control and Prevention: arthritis, high blood pressure, cancer, asthma, depression, diabetes, obesity and stroke, each on 2,350 counties.
PLACES values are outputs of a multilevel regression and poststratification model, not measured prevalences, so on these eight tasks coverage measures calibration to the modeled surface, not to the true prevalence.
The other tasks are the Democratic share of the vote in 3,108 counties, the mean daily discharge of 670 CAMELS catchments \citep{addor2017camels}, the 3,000 Seattle sales of Table 1, 12,000 of the 21,613 King County sales, and the logarithm of the zinc concentration at 153 soil samples along the river Meuse.
Each replicate splits the units of a task at random into a training half, a calibration quarter and a target quarter, so the observed units are a simple random sample of 75\% and the exchange weights are equal; there are 30 replicates per task and 90 for Meuse.
Regions are the nine NOAA climate regions for ERA5, states for FIA, PLACES and the vote, two-digit hydrologic units for CAMELS, six and eight $k$-means clusters of the locations for Seattle and King County, and flood-frequency classes for Meuse.

\paragraph{The five methods.} GeoUniCP covered between 0.895 and 0.932 of the target units on every task, with 0.07\% infinite intervals on average.
Its worst-region coverage averaged 0.800 over the 16 tasks, against 0.720 for split CP, 0.742 for LSCP, 0.748 for GeoSIMCP and 0.767 for GeoCP, and it was the highest of the five methods on 15 tasks; on Seattle, GeoCP was higher by 0.002.
Its efficiency was 1.32, against 1.11 for LSCP, 1.14 for GeoSIMCP and 1.11 for GeoCP, and on every task the median of its paired interval-score ratios to each of the other four methods was below one.
GeoCP covered between 0.891 and 0.919 on every task, as expected for random and dense samples; GeoSIMCP covered between 0.874 and 0.917, below 0.89 on 8 tasks; and LSCP, whose guarantee is asymptotic, covered between 0.855 and 0.885.

\paragraph{A regression-kriging reference.} To see what a model-based interval achieves on the same draws, we added regression kriging: a ridge trend on the standardized covariates and coordinates, and a Gaussian process on the trend residuals over the two coordinates, with a Mat\'ern covariance of smoothness $3/2$, one range per coordinate and a nugget. The parameters are estimated by maximum likelihood, with a nearest-neighbor approximation of the likelihood \citep{datta2016} above 800 labeled units and kriging from the 150 nearest labeled units above 3,000; the interval is the kriging mean plus or minus $z_{0.95}$ predictive standard deviations (Section~\ref{sec:S11-baselines}).
Kriging needs no calibration split, so the training and calibration folds together are its labeled data, and it uses no design weights.

On the 16 random-split tasks, where the exchange weights are equal and there is no design for kriging to ignore, kriging covered between 0.873 and 0.943 (Table~\ref{tab:S4-krig}): 13 tasks were within $[0.88, 0.92]$, the two FIA tasks covered more (0.943 and 0.936), and Meuse, with 114 labeled units, covered less (0.873).
Its interval score was 1.28 times GeoUniCP's (geometric mean over tasks of the median paired ratio), ranging from 0.95 on Meuse, where kriging undercovered, to 5.43 on FIA with all attributes; without the two FIA tasks the factor was 1.12.
On FIA, a linear trend with a stationary covariance does not follow the dependence of biomass on stand structure and the heteroskedasticity that comes with it, and the kriging intervals were wide: a median width of 155 Mg/ha against 11.6 for GeoUniCP with all attributes.
Kriging's worst-region coverage averaged 0.762, against 0.800 for GeoUniCP, which was higher on 13 of the 16 tasks; kriging was higher on three PLACES tasks (arthritis, asthma and obesity).

Under unequal probabilities the reference does ignore the design. In the earlier Poisson samples from the full ERA5 and FIA populations, with inclusion probabilities proportional to the exponential of the accessibility score, truncated to $[0.008, 0.08]$ for ERA5 and $[0.015, 0.15]$ for FIA, and expected sample sizes of 2,000 and 1,500 (100 replicates), and in the county life-expectancy sample with inclusion probabilities proportional to the square root of the population, truncated to $[0.05, 0.6]$, and an expected sampling fraction of 35\% (300 replicates), kriging covered 0.831 on ERA5, 0.894 and 0.897 on FIA and 0.882 on the county map, against 0.903 to 0.912 for GeoUniCP with design weights.
Kriging's worst-region coverage on ERA5 and FIA fell to between 0.594 and 0.697 (every region counted), against 0.861 to 0.864 for GeoUniCP. A fitted covariance does not by itself protect against sampling that favors places where the model fits well; the design weights do.
Coverage there is computed on all unsampled FIA plots and on 30,000 randomly chosen unsampled ERA5 cells; GeoUniCP's tuning in these earlier runs differs slightly from that of Section~4 (Section~\ref{sec:S11-other}).

\begin{table}[htbp]
\caption{Regression kriging, which uses no design information, against GeoUniCP on the same replicates. Cov.: mean coverage of the target units (target 0.90). Worst: worst-region coverage (for the Poisson samples of ERA5 and FIA every region counts, for the county map regions with at least 10 target units). IS ratio: kriging's interval score divided by GeoUniCP's, median of the paired ratios. $n$: labeled units per replicate (mean), the training and calibration folds together. $R$: replicates. $^\dagger$PLACES values are outputs of a multilevel regression and poststratification model, not measured prevalences.}
\label{tab:S4-krig}
\centering
\footnotesize
\begin{tabular}{@{}lrrcccccc@{}}
\toprule
 & & & \multicolumn{2}{c}{Regression kriging} & \multicolumn{2}{c}{GeoUniCP} & \\
\cmidrule(lr){4-5}\cmidrule(lr){6-7}
Task & $n$ & $R$ & Cov. & Worst & Cov. & Worst & IS ratio \\
\midrule
\multicolumn{8}{@{}l}{\emph{Random split (equal exchange weights)}} \\
ERA5 temperature & 9,000 & 30 & 0.910 & 0.751 & 0.903 & 0.870 & 1.55 \\
FIA biomass, all attributes & 9,000 & 30 & 0.943 & 0.820 & 0.901 & 0.854 & 5.43 \\
FIA biomass, no stand structure & 9,000 & 30 & 0.936 & 0.772 & 0.902 & 0.855 & 2.02 \\
Arthritis$^\dagger$ & 1,762 & 30 & 0.899 & 0.753 & 0.900 & 0.742 & 1.02 \\
High blood pressure$^\dagger$ & 1,762 & 30 & 0.892 & 0.765 & 0.900 & 0.768 & 1.02 \\
Cancer$^\dagger$ & 1,762 & 30 & 0.911 & 0.744 & 0.903 & 0.765 & 1.11 \\
Asthma$^\dagger$ & 1,762 & 30 & 0.909 & 0.777 & 0.904 & 0.743 & 1.05 \\
Depression$^\dagger$ & 1,762 & 30 & 0.900 & 0.740 & 0.910 & 0.756 & 1.14 \\
Diabetes$^\dagger$ & 1,762 & 30 & 0.908 & 0.735 & 0.900 & 0.759 & 1.01 \\
Obesity$^\dagger$ & 1,762 & 30 & 0.892 & 0.755 & 0.903 & 0.750 & 1.02 \\
Stroke$^\dagger$ & 1,762 & 30 & 0.908 & 0.660 & 0.903 & 0.755 & 1.15 \\
County vote share & 2,331 & 30 & 0.918 & 0.704 & 0.903 & 0.736 & 1.11 \\
CAMELS discharge & 502 & 30 & 0.916 & 0.616 & 0.895 & 0.794 & 1.37 \\
Seattle sales & 2,250 & 30 & 0.899 & 0.850 & 0.901 & 0.859 & 1.11 \\
King County sales & 9,000 & 30 & 0.902 & 0.865 & 0.903 & 0.874 & 1.17 \\
Meuse zinc & 114 & 90 & 0.873 & 0.886 & 0.932 & 0.920 & 0.95 \\
\midrule
\multicolumn{8}{@{}l}{\emph{Poisson sample with unequal probabilities (design weights used by GeoUniCP only)}} \\
ERA5 temperature & 1,998 & 100 & 0.831 & 0.594 & 0.903 & 0.861 & 1.32 \\
FIA biomass, all attributes & 1,503 & 100 & 0.894 & 0.697 & 0.912 & 0.863 & 3.31 \\
FIA biomass, no stand structure & 1,500 & 100 & 0.897 & 0.685 & 0.907 & 0.864 & 1.64 \\
County life expectancy & 541 & 300 & 0.882 & 0.633 & 0.904 & 0.683 & 0.98 \\
\bottomrule
\end{tabular}
\end{table}

\subsection{Map by map}
\label{sec:S4-maps}

Section~\ref{sec:S3} reports every map and sampling scenario of Section~4.1; there, all 20 settings with a guarantee met the criterion of Section 2.4. Here we ask whether the comparisons of Section 4.2, which average over the five maps, hold on each map. Table~\ref{tab:S4-maps} counts, for each sampling scenario, the maps on which GeoUniCP had the highest worst-region coverage and the lowest interval score. Here, as in Section~\ref{sec:S4-tasks}, the five methods are those of Section 4.2 other than sLSCP, which Section~\ref{sec:S4-slscp} and Tables~\ref{tab:S3-worst} and~\ref{tab:S3-efficiency} cover map by map.

\begin{table}[htbp]
\caption{The comparison of Section 4.2 map by map: ranges over the five maps. Published: the best of LSCP, GeoSIMCP and GeoCP on each map. Best on: the number of maps on which GeoUniCP was the best of the five methods, with the highest coverage or the lowest ratio. IS ratio: the method's interval score divided by split CP's, median of the paired ratios (lower is better). $^a$Coverage on the units that GeoUniCP does not withhold, for every method, in place of worst-region coverage. $^b$The worst region is the held-out region with the lowest mean coverage; GeoUniCP and split CP calibrate on the audited units alone, and the published methods add them to their calibration pool.}
\label{tab:S4-maps}
\centering
\footnotesize
\begin{tabular}{@{}lcccccc@{}}
\toprule
 & \multicolumn{3}{c}{Worst-region coverage} & \multicolumn{3}{c}{IS ratio to split CP} \\
\cmidrule(lr){2-4}\cmidrule(lr){5-7}
Sampling scenario & GeoUniCP & Published & Best on & GeoUniCP & Published & Best on \\
\midrule
Random sample & 0.736--0.869 & 0.738--0.871 & 3 of 5 & 0.445--0.983 & 0.555--0.985 & 5 of 5 \\
Unequal probability & 0.748--0.865 & 0.686--0.851 & 5 of 5 & 0.419--0.979 & 0.534--0.983 & 5 of 5 \\
Cluster sample & 0.731--0.881 & 0.678--0.816 & 5 of 5 & 0.499--1.011 & 0.563--0.988 & 1 of 5 \\
Nonrandom sites$^a$ & 0.774--0.877 & 0.858--0.917 & 1 of 5 & 0.507--1.091 & 0.590--0.997 & 3 of 5 \\
New region$^b$ & 0.893--0.906 & 0.691--0.821 & 2 of 5 & 0.624--1.028 & 0.894--0.993 & 3 of 5 \\
\bottomrule
\end{tabular}
\end{table}

\paragraph{What holds on every map.} Under random and unequal-probability sampling, the two settings with a guarantee in which all five methods use the same split, GeoUniCP had the lowest interval score on all five maps, with ratios to split CP of 0.445 to 0.983 and 0.419 to 0.979.
Under unequal-probability and cluster sampling, its worst-region coverage was the highest on all five maps. Under random sampling it was the highest on FIA, PM2.5 and Seattle, and GeoCP was higher by 0.002 on ERA5 (0.871 against 0.869) and on the county map (0.738 against 0.736).
In a new region, GeoUniCP and split CP, both calibrated on the audits, differed by at most 0.003 in worst-region coverage on every map, and both exceeded the published methods, which add the audited units to a pool drawn from the source (0.691 to 0.821), on every map.

\paragraph{What is an average over maps.} The efficiency of GeoUniCP under cluster sampling, 1.18 against 1.17 for GeoSIMCP in Figure 5, comes mostly from FIA, where its ratio to split CP was 0.499. On the other four maps a published method had a slightly lower interval score: GeoCP on ERA5 (0.859 against 0.872), the county map (0.988 against 1.011) and PM2.5 (0.978 against 0.998), and GeoSIMCP on Seattle (0.976 against 1.000). These methods split the units of the cluster sample at random, and they covered 0.779, 0.883, 0.808 and 0.865 of the target units on these maps, below the 0.903 to 0.929 of GeoUniCP.
In a new region, GeoSIMCP had a slightly lower interval score than GeoUniCP on the county map (0.991 against 1.028) and on PM2.5 (0.993 against 0.999), while covering 0.892 and 0.765 of the region.
For nonrandom sites, where no method has a guarantee, GeoUniCP's coverage on the units it does not withhold was the highest only on ERA5, and its interval score there was the lowest on ERA5, FIA and Seattle; on the county map and PM2.5 it was 9.1\% and 3.4\% above split CP's (Section 4.1 and Section~\ref{sec:S7}).
The comparisons of Section 4.2 therefore hold on every map under random and unequal-probability sampling; under cluster sampling the gain in worst-region coverage holds on every map, and the gain in efficiency is an average over maps.

\subsection{Other base learners and scale models}
\label{sec:S4-learners}

\paragraph{Base learners.} The 16 tasks of Section~\ref{sec:S4-tasks} were rerun with three other learners in place of the random forest: histogram-based gradient boosting (GBM), regression kriging (a ridge trend and a Gaussian process on its residuals over the two coordinates, fitted on at most 800 training units), and a multilayer perceptron (MLP) with two hidden layers of 64 units. The learner replaces the random forest wherever a mean is fitted: the model $\hat\mu$ shared by all methods, the cross-fitted models that give out-of-fold residuals, and the model used for tuning on the training fold. The scale models remain random forests, and the settings are listed in Section~\ref{sec:S11-other}. Each learner has 20 replicates per task (60 for Meuse), on the first 20 (60) splits of the random-forest runs.

Table~\ref{tab:S4-learners} gives the results; for the random forest it repeats the runs of Section~\ref{sec:S4-tasks}. GeoUniCP covered between 0.885 and 0.931 under the three other learners, with means over tasks of 0.903 to 0.905. The only task below 0.89 was CAMELS under gradient boosting (0.885, Monte Carlo standard error 0.0065, with 168 target units per replicate); split CP covered 0.898 on the same splits.
GeoUniCP's worst-region coverage, 0.799 to 0.803 averaged over tasks, stayed above that of every published method under every learner, and the ordering of the published methods did not change: GeoCP covered at least 0.89 on every task, GeoSIMCP fell below 0.89 on 4 to 11 tasks, and LSCP on 14 to 16.
Interval scores were not recorded for the published methods in these runs, so the table compares median widths; LSCP's widths, close to GeoUniCP's under gradient boosting and the MLP, come with coverage below 0.89 on 14 tasks.
Relative to the studentized score with the same learner, the regression-kriged score of Section~\ref{sec:S5} narrowed the median width by 2.7\% (GBM), 5.5\% (kriging) and 3.3\% (MLP), on 13, 16 and 16 of the 16 tasks; the kriging upgrade was kept in 55\%, 19\% and 74\% of the replicates.

\begin{table}[htbp]
\caption{The 16 random-split tasks under four base learners. Coverage: range over tasks of the mean coverage. Below 0.89: number of tasks with mean coverage below 0.89. Worst: worst-region coverage averaged over tasks. Width: median width divided by split CP's on the same replicate, median over replicates, geometric mean over tasks. The random forest has 30 replicates per task (90 for Meuse), the other learners 20 (60 for Meuse).}
\label{tab:S4-learners}
\centering
\footnotesize
\begin{tabular}{@{}llcccc@{}}
\toprule
Learner & Method & Coverage & Below 0.89 & Worst & Width \\
\midrule
Random forest & Split CP & 0.897--0.923 & 0 & 0.720 & 1.000 \\
 & LSCP & 0.855--0.885 & 16 & 0.742 & 0.751 \\
 & GeoSIMCP & 0.874--0.917 & 8 & 0.748 & 0.785 \\
 & GeoCP & 0.891--0.919 & 0 & 0.767 & 0.821 \\
 & GeoUniCP & 0.895--0.932 & 0 & 0.800 & 0.710 \\
\addlinespace
Gradient boosting & Split CP & 0.898--0.930 & 0 & 0.742 & 1.000 \\
 & LSCP & 0.851--0.891 & 14 & 0.757 & 0.787 \\
 & GeoSIMCP & 0.872--0.915 & 4 & 0.774 & 0.806 \\
 & GeoCP & 0.894--0.927 & 0 & 0.791 & 0.845 \\
 & GeoUniCP & 0.885--0.931 & 1 & 0.800 & 0.785 \\
\addlinespace
Regression kriging & Split CP & 0.893--0.919 & 0 & 0.736 & 1.000 \\
 & LSCP & 0.846--0.889 & 16 & 0.756 & 0.832 \\
 & GeoSIMCP & 0.870--0.913 & 11 & 0.769 & 0.831 \\
 & GeoCP & 0.892--0.912 & 0 & 0.785 & 0.882 \\
 & GeoUniCP & 0.893--0.927 & 0 & 0.803 & 0.800 \\
\addlinespace
MLP & Split CP & 0.897--0.931 & 0 & 0.740 & 1.000 \\
 & LSCP & 0.854--0.908 & 14 & 0.756 & 0.797 \\
 & GeoSIMCP & 0.876--0.920 & 6 & 0.765 & 0.830 \\
 & GeoCP & 0.893--0.933 & 0 & 0.785 & 0.847 \\
 & GeoUniCP & 0.893--0.921 & 0 & 0.799 & 0.808 \\
\bottomrule
\end{tabular}
\end{table}

\paragraph{Scale models.} The studentized score $|y-\hat\mu(x)|/\hat\sigma(x)$, to which the guard of Section~\ref{sec:S5} falls back, depends on the scale model $\hat\sigma$. On the same replicates and with the same $\hat\mu$, we compared three choices: no scale (the absolute residual), the learner itself fitted to the cross-fitted absolute residuals, and the random forest fitted to them, which is the default for any learner (Table~\ref{tab:S4-scale}). All nine combinations covered at least 0.887 on every task; the choice moved width and local calibration, not validity. The random-forest scale gave the smallest widths under every learner and the highest or nearly the highest worst-region coverage. The learner's own scale was poorest for regression kriging, whose scale is a smooth spatial field that cannot follow heteroskedasticity driven by the covariates; its median width exceeded split CP's.

\begin{table}[htbp]
\caption{Scale models for the studentized score on the 16 random-split tasks (20 replicates per task, 60 for Meuse), with the randomized kernel tuned as in Section~\ref{sec:S11}. Columns as in Table~\ref{tab:S4-learners}.}
\label{tab:S4-scale}
\centering
\footnotesize
\begin{tabular}{@{}llccc@{}}
\toprule
Learner & Scale model & Coverage & Worst & Width \\
\midrule
Gradient boosting & None & 0.896--0.930 & 0.788 & 0.880 \\
 & The learner & 0.900--0.930 & 0.799 & 0.843 \\
 & Random forest & 0.887--0.936 & 0.797 & 0.805 \\
\addlinespace
Regression kriging & None & 0.894--0.919 & 0.779 & 0.915 \\
 & The learner & 0.892--0.916 & 0.790 & 1.008 \\
 & Random forest & 0.894--0.928 & 0.804 & 0.845 \\
\addlinespace
MLP & None & 0.898--0.931 & 0.788 & 0.885 \\
 & The learner & 0.895--0.919 & 0.788 & 0.919 \\
 & Random forest & 0.895--0.925 & 0.798 & 0.836 \\
\bottomrule
\end{tabular}
\end{table}

\subsection{The local quantile method of Jiang and Xie (2026)}
\label{sec:S4-jx}

Two methods in the literature are called LSCP. As in the main text, LSCP denotes the method of \citet*{mao2024}: the half-width at a site is the empirical $(1-\alpha)$ quantile of the absolute residuals at its $k$ nearest calibration sites, weighted equally. \citet{jiangxie2026} use the same name for a different method, which we write LSCP (JX). A quantile regression forest \citep{meinshausen2006} fitted on the whole calibration set predicts the signed residual at a site from the residuals at its $K$ nearest calibration sites, and the endpoints of the interval are quantiles of the forest's weighted calibration residuals. The first method localizes by restricting the calibration sample to the neighbors; the second uses every calibration unit and lets the neighbors' residuals set the forest weights. Both guarantees are asymptotic: infill at a fixed location for the first \citep[Theorem 2]{mao2024}, and stationarity with spatial mixing for the second when the weights are learned.

The paper takes the shortest interval at each site, whereas the authors' released scripts use the fixed levels $\alpha/2$ and $1-\alpha/2$; we report both, as LSCP (JX), with the fixed levels, and LSCP (JX, shortest). The released code declares no software license and has no function interface, so we implemented the method from the paper's Algorithm 1, building the quantile forest on the random forest of \texttt{scikit-learn} \citep{pedregosa2011}, and did not compare it numerically with the authors' code. On the three synthetic settings of the released scripts (12,000 sites, five seeds), the fixed-level version came within 1.0 percentage point of the coverage and within 2.4\% of the mean widths that the authors' conference poster reports.
The number of neighbors $K\in\{5, 9, 20, 50\}$ and the tree depth, 5 or 10, were chosen on the training fold by each rule's own interval score (Section~\ref{sec:S11-baselines}). The runs use the draws, splits and mean models of Section~\ref{sec:S4-tasks}, 540 replicates in all.

\begin{table}[htbp]
\caption{LSCP (JX) on the 16 random-split tasks, on the replicates of Table~\ref{tab:S4-krig}. LSCP: the method of \citet*{mao2024}. LSCP (JX): \citet{jiangxie2026} with the levels of the authors' released scripts; shortest: with the shortest interval of the paper. $n_{\mathrm{cal}}$: calibration units. IS ratio: the interval score of LSCP (JX) divided by GeoUniCP's, median of the paired ratios. The last row averages coverage over tasks and takes the geometric mean of the ratios. $^\dagger$PLACES model outputs.}
\label{tab:S4-jx}
\centering
\footnotesize
\setlength{\tabcolsep}{3.4pt}
\begin{tabular}{@{}lrccccccc@{}}
\toprule
 & & \multicolumn{4}{c}{Mean coverage} & \multicolumn{2}{c}{Worst-region coverage} & \\
\cmidrule(lr){3-6}\cmidrule(lr){7-8}
Task & $n_{\mathrm{cal}}$ & LSCP & LSCP (JX) & shortest & GeoUniCP & LSCP (JX) & GeoUniCP & IS ratio \\
\midrule
ERA5 temperature & 3,000 & 0.884 & 0.914 & 0.904 & 0.903 & 0.821 & 0.870 & 1.30 \\
FIA, all attributes & 3,000 & 0.862 & 0.911 & 0.905 & 0.901 & 0.778 & 0.854 & 1.86 \\
FIA, no stand structure & 3,000 & 0.869 & 0.923 & 0.918 & 0.902 & 0.817 & 0.855 & 1.32 \\
Arthritis$^\dagger$ & 587 & 0.873 & 0.889 & 0.876 & 0.900 & 0.748 & 0.742 & 1.11 \\
High blood pressure$^\dagger$ & 587 & 0.878 & 0.884 & 0.872 & 0.900 & 0.758 & 0.768 & 1.03 \\
Cancer$^\dagger$ & 587 & 0.874 & 0.887 & 0.874 & 0.903 & 0.725 & 0.765 & 1.18 \\
Asthma$^\dagger$ & 587 & 0.870 & 0.894 & 0.884 & 0.904 & 0.734 & 0.743 & 1.14 \\
Depression$^\dagger$ & 587 & 0.877 & 0.891 & 0.877 & 0.910 & 0.703 & 0.756 & 1.14 \\
Diabetes$^\dagger$ & 587 & 0.869 & 0.888 & 0.878 & 0.900 & 0.752 & 0.759 & 1.12 \\
Obesity$^\dagger$ & 587 & 0.874 & 0.883 & 0.873 & 0.903 & 0.730 & 0.750 & 1.05 \\
Stroke$^\dagger$ & 587 & 0.878 & 0.885 & 0.876 & 0.903 & 0.727 & 0.755 & 1.11 \\
County vote share & 777 & 0.873 & 0.892 & 0.883 & 0.903 & 0.731 & 0.736 & 1.24 \\
CAMELS discharge & 167 & 0.855 & 0.864 & 0.837 & 0.895 & 0.734 & 0.794 & 1.20 \\
Seattle sales & 750 & 0.882 & 0.888 & 0.878 & 0.901 & 0.825 & 0.859 & 1.12 \\
King County sales & 3,000 & 0.882 & 0.899 & 0.896 & 0.903 & 0.848 & 0.874 & 1.15 \\
Meuse zinc & 38 & 0.885 & 0.787 & 0.727 & 0.932 & 0.776 & 0.920 & 1.17 \\
\midrule
Mean over tasks & & 0.874 & 0.886 & 0.872 & 0.904 & 0.763 & 0.800 & 1.19 \\
\bottomrule
\end{tabular}
\end{table}

LSCP (JX) covered 0.886 on average and at least 0.89 on 7 of the 16 tasks (Table~\ref{tab:S4-jx}). Its coverage tracked the size of the calibration set: 0.899 to 0.923 on the four tasks with 3,000 calibration units, and 0.864 on CAMELS and 0.787 on Meuse, with 167 and 38. It covered more than LSCP on 15 tasks, all but Meuse.
Its worst-region coverage averaged 0.763, between those of LSCP (0.742) and GeoCP (0.767), against 0.800 for GeoUniCP, which was higher on 15 tasks; on arthritis LSCP (JX) was higher (0.748 against 0.742).
Its efficiency, 1.108, equaled that of LSCP (1.108) and GeoCP (1.107), against 1.316 for GeoUniCP, and its interval score exceeded GeoUniCP's on all 16 tasks, by 3\% on high blood pressure to 86\% on FIA with all attributes, and by 19\% on geometric average.
The shortest-interval version covered less (0.872 on average) and was slightly less efficient (1.090).
The undercoverage on small calibration sets is consistent with an asymptotic guarantee; with 3,000 calibration units LSCP (JX) covered at least the target, but its intervals remained wider than GeoUniCP's.

\subsection{The smoothed LSCP of Mao, Martin and Reich (2024), with the authors' code}
\label{sec:S4-slscp}

The LSCP of the main comparison is the unsmoothed nearest-neighbor algorithm of \citet*{mao2024}, applied in split form to the shared absolute residual (Section~\ref{sec:S11-baselines}). The version the authors recommend, the smoothed LSCP (sLSCP), weights the calibration units by a Gaussian kernel of bandwidth $\eta$ around the target and scores them by the standardized residual of a kriging model whose Mat\'ern parameters are fitted by variogram and plugged in. We ran it with the authors' R package \texttt{scp} (version 0.1.0, GitHub commit 11b880f), on the draws, splits and mean models of Figures~4 and~5. The package takes coordinates and a response only; as the paper prescribes for covariates, it was applied to the residuals $y-\hat\mu(x)$ of the shared mean model at the calibration units, and $\hat\mu$ was added back. Coordinates were rescaled to the unit square, which the package's variogram bins assume, and $\alpha=0.1$.

The bandwidth was chosen once per map by the criterion of the package's \texttt{select\_eta}, the mean interval score of held-out units: 100 calibration units of the first random-sample replicate, each predicted from the others, over 3, 5, 8, 12 and 20 times the median nearest-neighbor spacing of the calibration units. The chosen multiples were 8 on ERA5 and FIA, 12 on the county and PM2.5 maps, and 3 on Seattle. Unlike every other method, whose tuning uses the training fold only, sLSCP is thus tuned on calibration units, as its plug-in procedure does; this favors it. Two departures from the package were needed. Where the variogram fit put the nugget at essentially zero, the kriging system was numerically singular and the package stopped; the nugget was then raised to $10^{-6}$ of the total sill, in 74 of the 1,400 replicates. Where no calibration unit lay within $2\eta$ of a target, the package returned no interval; following the paper's plausibility, which includes the target's own weight, the interval was taken to be the whole line, for at most 3.9\% of the unobserved units under random sampling and unequal probability. The package needs about three minutes per replicate on the 12,000-unit maps, so ERA5 and FIA use their first 50 replicates and the other maps all 200; every method in Table~\ref{tab:S4-slscp} is summarized on the same replicates.

\begin{table}[htbp]
\caption{The smoothed LSCP (sLSCP) of \citet*{mao2024}, run with the authors' package, beside the nearest-neighbor LSCP and GeoUniCP, on the same draws. Coverage: mean coverage of the unobserved units; worst: mean coverage of the worst-covered predefined region; efficiency: split CP's interval score divided by the method's, median of the paired ratios. Under unequal probability GeoUniCP uses the design weights. Last rows: means over maps, and the geometric mean of the efficiencies.}
\label{tab:S4-slscp}
\centering
\footnotesize
\setlength{\tabcolsep}{3.6pt}
\begin{tabular}{@{}lrccccccccc@{}}
\toprule
 & & \multicolumn{3}{c}{sLSCP} & \multicolumn{2}{c}{LSCP} & \multicolumn{3}{c}{GeoUniCP} \\
\cmidrule(lr){3-5}\cmidrule(lr){6-7}\cmidrule(lr){8-10}
Map & Reps & Coverage & Worst & Efficiency & Coverage & Efficiency & Coverage & Worst & Efficiency \\
\midrule
\multicolumn{10}{@{}l}{\textit{Random sample}} \\
\quad ERA5 & 50 & 0.903 & 0.865 & 1.57 & 0.884 & 1.27 & 0.903 & 0.870 & 1.61 \\
\quad FIA & 50 & 0.891 & 0.779 & 1.41 & 0.876 & 1.36 & 0.903 & 0.867 & 2.25 \\
\quad Counties & 200 & 0.893 & 0.737 & 1.05 & 0.871 & 1.01 & 0.903 & 0.736 & 1.02 \\
\quad PM2.5 & 200 & 0.881 & 0.791 & 1.19 & 0.847 & 1.06 & 0.902 & 0.867 & 1.09 \\
\quad Seattle & 200 & 0.854 & 0.782 & 1.06 & 0.880 & 1.03 & 0.903 & 0.867 & 1.14 \\
\quad Over maps & & 0.884 & 0.791 & 1.24 & 0.872 & 1.14 & 0.903 & 0.841 & 1.36 \\
\addlinespace
\multicolumn{10}{@{}l}{\textit{Unequal probability}} \\
\quad ERA5 & 50 & 0.861 & 0.801 & 1.67 & 0.844 & 1.53 & 0.903 & 0.858 & 1.83 \\
\quad FIA & 50 & 0.858 & 0.610 & 1.38 & 0.883 & 1.34 & 0.902 & 0.862 & 2.39 \\
\quad Counties & 200 & 0.872 & 0.708 & 1.05 & 0.851 & 1.00 & 0.908 & 0.748 & 1.02 \\
\quad PM2.5 & 200 & 0.847 & 0.720 & 1.18 & 0.811 & 1.03 & 0.906 & 0.865 & 1.09 \\
\quad Seattle & 200 & 0.811 & 0.664 & 0.96 & 0.886 & 1.01 & 0.905 & 0.859 & 1.13 \\
\quad Over maps & & 0.850 & 0.700 & 1.22 & 0.855 & 1.16 & 0.905 & 0.839 & 1.41 \\
\bottomrule
\end{tabular}
\end{table}

Under random sampling sLSCP improved on the nearest-neighbor LSCP in coverage (0.884 against 0.872 on average) and in efficiency (1.24 against 1.14), but it reached the target only on ERA5 and covered 0.854 to 0.893 on the other maps, as may be expected of a method whose validity is asymptotic; its worst-region coverage averaged 0.791, against 0.841 for GeoUniCP. Its interval score was lower than GeoUniCP's on the county and PM2.5 maps, where it covered 0.893 and 0.881 (median paired ratios 0.97 and 0.92), and higher on ERA5, FIA and Seattle (1.02, 1.59 and 1.08). Under unequal probability, which sLSCP does not use, it covered 0.811 to 0.872 of the unobserved units and 0.744 to 0.839 of the third with the lowest inclusion probabilities, against 0.894 to 0.917 for GeoUniCP, and its worst-region coverage averaged 0.700, against 0.839.
On average over the maps, the comparisons of Section 4.2 therefore hold with sLSCP among the published methods: GeoUniCP kept more locality and was more efficient, and it alone kept coverage at the target under unequal probability.

Figure 5 shows sLSCP under all five sampling scenarios, on the same draws; Tables~\ref{tab:S3-coverage}--\ref{tab:S3-averages} give its numbers. Under cluster sampling, where it splits the observed units at random as the other published methods do, its worst-region coverage averaged 0.689 and its efficiency 1.11, against 0.832 and 1.18 for GeoUniCP. At nonrandom sites it covered 0.865 of the units that GeoUniCP does not withhold, within the 0.850 to 0.885 of the other methods, with an efficiency of 1.14 against 1.25. In a new region, with the audited units added to its calibration pool, its worst-region coverage averaged 0.773, the highest of the published methods but below the 0.899 of GeoUniCP and split CP calibrated on the audit alone, and its efficiency was 1.07 against 1.12. With a bandwidth chosen under random sampling, sLSCP gives no finite interval to targets far from every calibration unit: at nonrandom sites, 45\% of the unobserved units of Seattle and 20\% of those of FIA, but at most 0.9\% of the units on which the methods are compared; in the other settings, at most 3.9\% of the compared units.

On the lakes of Section 4.3, sLSCP was run with the authors' package on the same 500 splits, as above, with a bandwidth of 8 times the median nearest-neighbor spacing, chosen in the same way on split 0. Ignoring the survey weights, it covered an estimated 0.860 of the target population (95\% confidence interval 0.801 to 0.918), 0.051 below GeoUniCP on the same lakes, and 0.840 of the lakes of 1 to 4~ha (Tables~\ref{tab:S13-lakes} and~\ref{tab:S13-lakes-area}); it gave a finite interval to every held-out lake.

\subsection{Spatially balanced (GRTS) designs}
\label{sec:S4-grts}

Environmental surveys such as the National Lakes Assessment of Section 4.3 draw generalized random-tessellation stratified (GRTS) samples \citep{stevens2004}, which spread the sample evenly over space. The exchange distribution of a GRTS design cannot be computed, so Theorem 1 does not cover it. The practical recipe is to treat the first-order inclusion probabilities as Poisson probabilities and use the odds weights $(1-\pi_i)/\pi_i$. This simulation measures what the recipe gives on benchmark maps.

\paragraph{Design.} The populations are the full ERA5 (83,731 cells) and FIA (28,424 plots) maps, FIA with all attributes and without stand structure, with sample sizes of 2,000 and 1,500 (in expectation for the Poisson sample). We draw five designs: a simple random sample and a Poisson sample with the inclusion probabilities of Section~\ref{sec:S4-tasks} as references; a GRTS sample with equal probabilities; a GRTS sample with the Poisson sample's probabilities; and a GRTS sample drawn separately in each region (climate region or state), as the lake survey stratifies by state, with the same probabilities rescaled so that region $h$ receives $\max\{2, \mathrm{round}(\sum_{i\in h}\pi_i)\}$ units.
Our GRTS sampler builds quadtree addresses after placing the study area at a random position, permutes the four children of every cell at random at each level, and samples systematically along the cumulative inclusion probabilities from a random start, so that its first-order inclusion probabilities equal $\pi_i$ exactly. Over 3,000 draws per design, the inclusion frequencies matched $\pi_i$ and the sample size did not vary; on a coarse grid with 12 cells across the longer side of the map, the mean squared deviation of the number of sampled units per cell under GRTS with unequal probabilities was 5\% (FIA) and 13\% (ERA5) of that under the Poisson sample.
Each sample is split at random into equal training and calibration halves. GeoUniCP uses the regression-kriged score, the randomized kernel and the odds weights; we also run it with equal weights (design ignored) and run split CP. Coverage is computed on all unsampled FIA plots and on 30,000 randomly chosen unsampled ERA5 cells, over 100 replicates per design and population. Before the runs we required the mean coverage of GeoUniCP to lie in $[0.885, 0.925]$ for each GRTS design and population.

\begin{table}[htbp]
\caption{Mean coverage of the unsampled units under GRTS and reference designs (100 replicates per cell; Monte Carlo standard errors at most 0.0017). SRS: simple random sample; Poisson: Poisson sample; By region: GRTS drawn separately in each region. GeoUniCP uses the odds weights $(1-\pi_i)/\pi_i$ with the first-order inclusion probabilities; design ignored: GeoUniCP with equal weights, which coincides with GeoUniCP under equal probabilities. FIA (site): FIA without the stand-structure attributes.}
\label{tab:S4-grts}
\centering
\footnotesize
\begin{tabular}{@{}llccccc@{}}
\toprule
 & & \multicolumn{2}{c}{Equal probabilities} & \multicolumn{3}{c}{Unequal probabilities} \\
\cmidrule(lr){3-4}\cmidrule(lr){5-7}
Population & Method & SRS & GRTS & Poisson & GRTS & By region \\
\midrule
ERA5 & GeoUniCP & 0.901 & 0.909 & 0.900 & 0.908 & 0.908 \\
 & Design ignored & -- & -- & 0.898 & 0.903 & 0.903 \\
 & Split CP & 0.898 & 0.908 & 0.817 & 0.831 & 0.831 \\
\addlinespace
FIA (all) & GeoUniCP & 0.902 & 0.904 & 0.903 & 0.903 & 0.905 \\
 & Design ignored & -- & -- & 0.897 & 0.898 & 0.898 \\
 & Split CP & 0.898 & 0.899 & 0.842 & 0.843 & 0.842 \\
\addlinespace
FIA (site) & GeoUniCP & 0.903 & 0.902 & 0.904 & 0.907 & 0.902 \\
 & Design ignored & -- & -- & 0.900 & 0.902 & 0.900 \\
 & Split CP & 0.900 & 0.898 & 0.823 & 0.828 & 0.826 \\
\bottomrule
\end{tabular}
\end{table}

\paragraph{Results.} All nine GRTS cells met the criterion: GeoUniCP covered 0.902 to 0.909, against 0.900 to 0.904 under the simple random and Poisson references (Table~\ref{tab:S4-grts}).
GRTS was at most 0.8 percentage point above its reference and at most 0.2 below, so the recipe was slightly conservative, as expected when a balanced sample spreads the calibration units more evenly than a Poisson sample. The worst-region coverage of GeoUniCP (every region counted) was 0.852 to 0.871 under GRTS and 0.851 to 0.863 under the references, and at most 0.12\% of the intervals were infinite.
Ignoring the design lowered GeoUniCP's coverage by 0.2 to 0.7 percentage point on the unequal-probability designs, and by 0.4 to 1.5 points among the third of the units with the lowest inclusion probabilities; split CP covered 0.817 to 0.843 on these designs.
The simulation concerns the GRTS design alone: nonresponse, adjusted weights and the panel structure of the lake survey are not part of it, and Theorem 1 still does not cover GRTS.

\subsection{Population seeds}
\label{sec:S4-seeds}

Figure~\ref{fig:S3-sim} tests validity on one simulated population for each strength of dependence. Each population has 2,500 cells on a $50\times 50$ grid of the unit square, with outcome $y=\mu(x)+\sigma(u)(0.85\,\eta+0.5\,\varepsilon)$, where $x$ holds three covariates, $u$ is an urbanness score, $\eta$ is a Gaussian random field with range 0.02 (weak dependence) or 0.25 (strong dependence) and $\varepsilon$ is independent noise. Each design samples about 600 units; 40\% of them (half of the clusters, when a cluster sample is split by cluster) train a random forest, and the rest calibrate the absolute residual with the design's weights (design used) or with equal weights (design ignored), without a kernel.
For cluster samples, using the design means splitting by cluster, here without the cluster atom; for stratified samples, it means calibrating within strata.
To see whether the conclusions depend on the realized field, we redrew $\eta$ and $\varepsilon$ with ten new seeds, keeping the covariates, the urbanness score, the roads and the inclusion probabilities, and ran 100 replicates per population, design and dependence level, 18,000 in all; the design draws use common random numbers across populations.

\begin{table}[htbp]
\caption{Coverage of the unsampled units on the population of Figure~\ref{fig:S3-sim} (500 replicates) and on ten further populations (100 replicates each; minimum to maximum). Excess SD: standard deviation between populations after removing the Monte Carlo variance (weak / strong dependence). The first five rows have a guarantee (for cluster samples split by cluster, approximately, since the cluster atom is not used); the others have none.}
\label{tab:S4-seeds}
\centering
\footnotesize
\begin{tabular}{@{}lccccc@{}}
\toprule
 & \multicolumn{2}{c}{Weak dependence} & \multicolumn{2}{c}{Strong dependence} & \\
\cmidrule(lr){2-3}\cmidrule(lr){4-5}
Design and weights & Figure~\ref{fig:S3-sim} & Ten others & Figure~\ref{fig:S3-sim} & Ten others & Excess SD \\
\midrule
Simple random, equal & 0.901 & 0.897--0.902 & 0.901 & 0.899--0.904 & 0.001 / 0.000 \\
Poisson, odds & 0.902 & 0.898--0.905 & 0.903 & 0.900--0.905 & 0.001 / 0.000 \\
Conditional Poisson, working odds & 0.902 & 0.900--0.906 & 0.901 & 0.900--0.905 & 0.000 / 0.000 \\
Stratified, within strata & 0.913 & 0.910--0.916 & 0.912 & 0.909--0.916 & 0.001 / 0.001 \\
Cluster, split by cluster & 0.899 & 0.895--0.903 & 0.895 & 0.889--0.900 & 0.000 / 0.000 \\
\addlinespace
Poisson, equal weights & 0.865 & 0.858--0.867 & 0.864 & 0.853--0.873 & 0.002 / 0.006 \\
Conditional Poisson, equal weights & 0.864 & 0.855--0.867 & 0.862 & 0.854--0.872 & 0.003 / 0.005 \\
Stratified, pooled equal weights & 0.891 & 0.891--0.898 & 0.879 & 0.867--0.899 & 0.001 / 0.009 \\
Cluster, split by unit & 0.882 & 0.874--0.887 & 0.841 & 0.800--0.860 & 0.003 / 0.017 \\
Systematic & 0.906 & 0.902--0.907 & 0.908 & 0.900--0.911 & 0.001 / 0.003 \\
Convenience, along roads & 0.895 & 0.859--0.889 & 0.852 & 0.746--0.860 & 0.011 / 0.036 \\
Preferential, depends on $y$ & 0.748 & 0.756--0.781 & 0.765 & 0.723--0.765 & 0.007 / 0.013 \\
\bottomrule
\end{tabular}
\end{table}

With the design used and a guarantee, coverage on the ten new populations ranged from 0.897 to 0.916, no population fell below 0.90 minus two Monte Carlo standard errors, and the excess standard deviation between populations was at most 0.001: the differences between populations were Monte Carlo noise (Table~\ref{tab:S4-seeds}). On every population, at most 3\% of the replicates had realized coverage below 0.85.
Cluster samples split by cluster, which lack the cluster atom, covered 0.889 to 0.903.
Where the design was ignored or offered no usable randomness, the shortfall depended on the population: from 0.746 to 0.860 for the convenience sample under strong dependence, whose original population was at the mild end (0.852), from 0.800 to 0.860 for cluster samples split by unit, and from 0.723 to 0.781 for preferential sampling. Validity that comes from the design does not depend on the realized field; failure does.

For screening at $q=0.2$ (Section~\ref{sec:S8}), the procedures with a guarantee, BH under simple random sampling, CC-wBH under Poisson and conditional Poisson sampling, and BH applied once to p-values computed within strata, had false discovery rates between 0.003 and 0.207 on the ten new populations, none above $q$ plus two Monte Carlo standard errors.
Running BH in each stratum and pooling the rejections gave 0.225 to 0.315 on every population. BH that ignores the design under Poisson and conditional Poisson sampling exceeded $q$ on the original population with strong dependence (0.252 and 0.257) but gave 0.101 to 0.208 on the ten others; it has no guarantee, but its failure was not systematic.

\section{The algorithm, the score and the randomized kernel}
\label{sec:S5}

Algorithm~\ref{alg:S5-geounicp} states the steps that Figure~3 of the main text summarizes; the rest of this section gives the score and the randomized kernel that its third and fourth steps fit.

\begin{algorithm}[tbp]
\caption{GeoUniCP}
\label{alg:S5-geounicp}
\begin{algorithmic}[1]
\Require units $U$ with locations $s_i$ and covariates $x_i$; observed units $L$ with outcomes $y_i$; the observation process (known $\pi_i$, a random split, cluster labels or an audit frame); level $\alpha$; optional groups fixed in advance.
\State Declare the target units $T$ and record the observation process.
\State Split $L$ into a training fold $D$ and calibration units $C$ by a fixed-size random split that inherits the design (within strata, or by whole clusters).
\State On $D$ only, fit the learner, the scale and the regression-kriged score, and choose the bandwidth constant $\kappa$; compute the calibration scores $S_i$, $i\in C$.
\State For each $j\in T$, take the exchange weights of Table~2 of the main text, multiply them by the randomized kernel, and restrict them to $j$'s group when calibrating by group.
\State Set $\hat{q}_j$ to the $(1-\alpha)$ quantile of $\sum_{i\in C}w_i\delta_{S_i}+w_j\delta_{+\infty}$, normalized, or $+\infty$ if it is not reached.
\Ensure intervals $\hat{C}_j=\{y : S(x_j, y)\leq\hat{q}_j\}$, joint boxes and screening decisions (Section~3.5 of the main text), the share of infinite intervals, and for nonrandom sites the diagnostics of Section~3.6 of the main text.
\end{algorithmic}
\end{algorithm}

\subsection{The regression-kriged score}
\label{sec:S5.1}

Every component is fitted on the training fold $D$.
\begin{itemize}
\item \textbf{Mean and first scale.} $\hat{\mu}$ is any learner fitted on $D$ (default: a random forest with 200 trees). %
$\hat{\sigma}$ is a random-forest scale fitted to cross-fitted out-of-fold absolute residuals of the same learner inside $D$, floored at 0.1 times their mean. %
\item \textbf{Kriged residual field.} Let $r$ be the five-fold out-of-fold residuals on $D$; folds keep clusters whole when cluster labels are given. %
The standardized residuals $r/\hat{\sigma}$ get an exponential covariance with a nugget, estimated by profile likelihood on at most 800 training units. %
$\hat{m}(s)$ is their simple-kriging prediction from the 64 nearest training units, leave-one-out on $D$. %
\item \textbf{Center and new scale.} The center is $c(x,s)=\hat{\mu}(x)+\hat{\sigma}(x)\,\hat{m}(s)$. A new random-forest scale $t(x,s)$ is fitted to $|r-\hat{\sigma}\hat{m}|$, with the kriging variance as an additional feature, and floored at 0.1 times its mean. %
\item \textbf{Residual quantiles.} With $z(y)=(y-c)/t$, residual quantile models $z_{\mathrm{lo}}(x)$ and $z_{\mathrm{hi}}(x)$ at levels $\alpha/2$ and $1-\alpha/2$ are gradient-boosted quantile regressions of depth 3. %
Let $\Delta(x)=\max(z_{\mathrm{hi}}-z_{\mathrm{lo}},\,0.2)$. %
\item \textbf{Score and interval.} The score is
\[
S(y)=\frac{\max\bigl(z_{\mathrm{lo}}(x)-z(y),\ z(y)-z_{\mathrm{hi}}(x)\bigr)}{\Delta(x)}.
\]
The interval at unit $j$ is
\[
\bigl[c_j+t_j(z_{\mathrm{lo},j}-\hat{q}_j\Delta_j),\ c_j+t_j(z_{\mathrm{hi},j}+\hat{q}_j\Delta_j)\bigr].
\]
\end{itemize}

\textbf{Guard.} The kriging upgrade, and then the quantile upgrade on top of it, are each kept only if they lower a cross-fitted interval score on $D$. That score is weighted by the exchange weights, so it targets the unobserved units. With neither upgrade, $S$ is the studentized score $|y-\hat{\mu}(x)|/\hat{\sigma}(x)$. With fewer than 30 training units, or fewer than 30 training clusters in a cluster sample, the score stays studentized. %
Every choice reads the training fold only, so the score is fixed given $D$ and Theorem 1 applies unchanged. A wrong covariance or a poor quantile model costs width, not validity.

\textbf{Explanation vectors.} For the max score of Proposition 1, each entry with spatial structure gets its own kriged residual field, and all entries share one new scale model. There are no residual quantiles, because the box is symmetric around its center. With fewer than 100 training units the score stays studentized. %

\subsection{Bandwidths and the choice of \texorpdfstring{$\kappa$}{kappa}}
\label{sec:S5.2}

\textbf{Bandwidths.} For unit $k$,
\[
h_k=\min\Bigl\{r:\ \sum_{i\in D,\ \|s_i-s_k\|\leq r}w_i\geq\kappa w_k\Bigr\},
\]
the radius at which the training fold's design weight reaches $\kappa w_k$. With equal weights this is the distance to the $\kappa$-th nearest training unit. $h_k$ depends on $k$ only through $s_k$, $w_k$ and the training fold, so the kernel weights meet the conditions of Theorem 1. Scaling the target by $w_k$ keeps the mass of the atom near $1/(2\kappa)$ whatever $w_j$ is. Unweighted bandwidths would make the atoms of low-$\pi$ units five to ten times larger under unequal-probability sampling. %

\textbf{Infinite intervals do not depend on outcomes.} $\hat{q}_j=+\infty$ exactly when the atom's share of the normalized weight exceeds $\alpha$. This depends only on the training fold, the calibration set, the random center and the design weights. The share of infinite intervals can therefore be estimated before any calibration outcome is seen and used to constrain the bandwidth without affecting validity.

\textbf{Choosing $\bm{\kappa}$.} The training fold is split 60/40, and the 40\% part is halved at random twice into pseudo-calibration and pseudo-test units, with absolute-residual scores and equal weights. A value $\kappa\in\{20,40,80,160\}$ qualifies if its share of infinite intervals on the pseudo split is at most 0.5\%. Among those, the one with the smallest interval score is chosen. If none qualifies, the kernel is dropped and the threshold is the global weighted quantile. %

\section{Cluster samples and the cluster atom}
\label{sec:S6}

In a cluster sample, whole clusters of units enter the sample together, so exchange between single units is degenerate (Section~3.2) and the exchangeable objects are the clusters. This section gives the clusters used on each map, how a cluster sample is split, the cluster atom of Theorem~2 and the number of calibration clusters it needs, and the results on the benchmark maps under cluster sampling.

\subsection{Clusters on each map}
\label{sec:S6-clusters}

Clusters were fixed before any sampling, from attributes of the data (Section~\ref{sec:S2}): on ERA5, the 1$^\circ$ $\times$ 1$^\circ$ blocks, that is, the cells whose latitude and longitude have the same integer parts; on FIA, counties; on the county map, commuting zones; on PM2.5, cities; and on Seattle, the cells of a 2~km grid in UTM coordinates. Table~\ref{tab:S6-clusters} gives their numbers and sizes in the benchmark maps. %
A cluster sample is a simple random sample, without replacement, of 35\% of the clusters, rounded to the nearest integer, and every unit of a sampled cluster is observed. The number of observed units therefore varies between replicates, for example from 3,195 to 5,140 plots on FIA, and the units to be mapped are those of the unsampled clusters. %

\begin{table}[bp]
\caption{Clusters in the benchmark maps. Clusters are counted in the population of each map (for ERA5 and FIA, the subpopulations of 12,000 units); size is the number of units in a cluster. Each replicate samples 35\% of the clusters and calibrates on the units of the sampled clusters that are not in the training half; the last column gives the mean and range of the number of calibration units over the 200 replicates.} %
\label{tab:S6-clusters}
\centering
\footnotesize
\setlength{\tabcolsep}{4pt}
\begin{tabular}{@{}llrrrrrr@{}}
\toprule
& & & \multicolumn{2}{c}{Size} & & \multicolumn{2}{c}{Calibration} \\
\cmidrule(lr){4-5}\cmidrule(l){7-8}
Map & Cluster & Clusters & Mean & Largest & Sampled & Clusters & Units \\
\midrule
ERA5 & 1$^\circ$ $\times$ 1$^\circ$ blocks & 930 & 12.9 & 26 & 326 & 163 & 2,098 (1,963--2,252) \\ %
FIA & Counties & 366 & 32.8 & 285 & 128 & 64 & 2,117 (1,259--2,915) \\ %
Counties & Commuting zones & 519 & 3.0 & 15 & 182 & 91 & 269 (205--316) \\ %
PM2.5 & Cities & 362 & 3.9 & 17 & 127 & 64 & 248 (208--296) \\ %
Seattle & 2 km $\times$ 2 km cells & 310 & 9.7 & 64 & 108 & 54 & 517 (385--688) \\ %
\bottomrule
\end{tabular}
\end{table}

\subsection{Splitting by cluster and the cluster atom}
\label{sec:S6-atom}

\textit{Split.} A simple random sample of half of the sampled clusters, rounded down, forms the training fold, and the other sampled clusters calibrate, so the split keeps clusters whole as Theorem~2 requires. The score is fitted on the training clusters only. The cross-fitted residuals on which the kriging upgrade and its guard rely come from folds that keep clusters whole, so the guard judges the upgrade by what it does for a unit whose whole cluster is unobserved (Section~S5). The score stays studentized with fewer than 30 training clusters; the maps had 54 to 163. %

\textit{Atom.} For a target unit $u$ in an unsampled cluster $g$ of $m_g$ units, GeoUniCP sets $\hat{q}_u$ to the $(1-\alpha)$ quantile of the calibration units' scores, each weighted by the weight $w_{g'}$ of its cluster, together with an atom of mass $w_g m_g$ at $+\infty$ (Theorem~2); $w_{g'} = 1$ under a simple random sample of clusters and $w_{g'} = (1-\pi_{g'})/\pi_{g'}$ under a Poisson sample of clusters. The atom stands for all $m_g$ units of $g$, which would have entered the calibration set together. %
The threshold is finite if and only if
\[
\sum_{i\in C} w_{g(i)} \;\geq\; \frac{1-\alpha}{\alpha}\, w_g m_g,
\]
where $g(i)$ is the cluster of calibration unit $i$. With equal cluster sizes and equal weights, the left side is the common size times the number of calibration clusters, so at $\alpha = 0.1$ a finite interval needs at least nine calibration clusters. With equal weights but unequal sizes, the calibration clusters must hold at least nine times as many units as the target unit's cluster. %

\textit{Target of the guarantee.} Theorem~2 bounds expected misses divided by expected targets, provided the denominator is positive. In coverage terms, it guarantees expected covered units divided by expected target units. This weights draws by target count and equals the mean covered fraction in equation~(1) when the target count is a fixed positive number. On the five maps, cluster sizes and target counts vary. The tables report the mean of the per-draw covered fractions. Pooling covered and target counts across replicates estimates the ratio guaranteed by Theorem~2. This estimate was 0.903 on ERA5, 0.932 on FIA, 0.914 on the county map, 0.915 on PM2.5 and 0.929 on Seattle for GeoUniCP, with standard errors 0.0007 to 0.0023 and differences from the per-draw mean below 0.0005.

\textit{Variants.} Table~\ref{tab:S6-results} compares GeoUniCP with five other procedures on the same draws. Split CP (unit split) and GeoUniCP (unit split) split the observed units at random and ignore the clusters, which is what is commonly done; the first is the split CP of Section~\ref{sec:S3}. Split CP (cluster split) splits by cluster but gives the target unit the atom $w_g$ of a single unit. GeoUniCP (studentized score) keeps the split and the atom but replaces the kriged score by the studentized residual. GeoUniCP (cluster-mean target) gives each calibration unit the weight $w_{g'}/m_{g'}$ and the target unit an atom $w_g$, so that every cluster counts once, as in conformal prediction for hierarchical data \citep{dunn2023}. It controls the share of miscovered units in a target cluster, averaged over the unsampled clusters, rather than the share of miscovered target units, and under a simple random sample of clusters its threshold is finite as soon as there are nine calibration clusters, whatever their sizes. %

\subsection{Results}
\label{sec:S6-results}

Splitting units at random ignores the clustering: calibration units then have cluster mates in the training fold, whereas the target units do not. Split CP covered 0.823 to 0.895 and GeoUniCP (unit split) 0.836 to 0.898 (Table~\ref{tab:S6-results}). Split CP with a cluster split covered 0.895 to 0.901. With the cluster atom and the ratio guarantee of Theorem~2, GeoUniCP's empirical mean covered fraction was 0.903 to 0.932 with either score. %

The margin was largest on FIA and Seattle, the only maps with infinite intervals: 2.4\% and 2.0\% of the target units. On these maps the largest clusters, a county with 285 plots and a cell with 64 sales, are large relative to the calibration set (1,259 to 2,915 plots and 385 to 688 sales; Table~\ref{tab:S6-clusters}), so for the units of the largest unsampled clusters the atom alone can exceed $\alpha$. These units count as covered and are left out of the interval score. On the other three maps no interval was infinite, and GeoUniCP (cluster-mean target) had none on any map, with coverage averaged over clusters of 0.903 to 0.914. %

The split by cluster also costs efficiency. With folds that keep clusters whole, the guard kept the kriging upgrade in 8\% to 54\% of the replicates, against 40\% to 100\% with a random split of the units, because the units of an unsampled cluster have no observed cluster mates to krige from. GeoUniCP's efficiency fell from 1.367 to 1.147 on ERA5 and from 2.235 to 2.002 on FIA, and was 0.989 to 1.002 on the county, PM2.5 and Seattle maps. Averaged over the maps it was 1.18, still the highest of the six methods under cluster sampling (Table~\ref{tab:S3-averages}). %

The simulated populations of Section~\ref{sec:S3-sim} use equal clusters, blocks of 25 cells, of which 24 of 100 are sampled and 12 calibrate. Split by unit, they covered 0.882 under weak and 0.841 under strong dependence; split by block, with the single-unit atom, 0.899 and 0.895. With 12 calibration blocks the cluster atom would have given finite intervals, but it was not used in those runs. %

\begin{table}[tbp]
\caption{Cluster samples on the benchmark maps: coverage of the target units (mean over 200 replicates, Monte Carlo standard error times 1,000 in parentheses), coverage averaged over the unsampled clusters, worst-region coverage, percentage of target units with an infinite interval, and efficiency relative to split CP with a unit split. GeoUniCP splits by cluster and uses the cluster atom with the kriged score; the variants are described in Section~\ref{sec:S6-atom}.} %
\label{tab:S6-results}
\centering
\footnotesize
\begin{tabular}{@{}lccccc@{}}
\toprule
& Coverage & \begin{tabular}[b]{@{}c@{}}Mean over\\ clusters\end{tabular} & \begin{tabular}[b]{@{}c@{}}Worst\\ region\end{tabular} & \begin{tabular}[b]{@{}c@{}}Infinite\\ (\%)\end{tabular} & Efficiency \\
\midrule
\multicolumn{6}{@{}l}{\textit{ERA5 temperature}} \\
\quad Split CP (unit split) & 0.831 (1.4) & 0.817 & 0.541 & 0.0 & 1.000 \\ %
\quad GeoUniCP (unit split) & 0.874 (1.8) & 0.867 & 0.794 & 0.1 & 1.367 \\ %
\quad Split CP (cluster split) & 0.899 (1.4) & 0.891 & 0.696 & 0.0 & 0.969 \\ %
\quad GeoUniCP (studentized score) & 0.903 (1.3) & 0.900 & 0.818 & 0.0 & 1.130 \\ %
\quad GeoUniCP & 0.903 (1.3) & 0.901 & 0.825 & 0.0 & 1.147 \\ %
\quad GeoUniCP (cluster-mean target) & 0.904 (1.2) & 0.903 & 0.826 & 0.0 & 1.144 \\ %
\addlinespace
\multicolumn{6}{@{}l}{\textit{FIA forest biomass}} \\
\quad Split CP (unit split) & 0.895 (2.2) & 0.933 & 0.666 & 0.0 & 1.000 \\ %
\quad GeoUniCP (unit split) & 0.898 (0.6) & 0.903 & 0.853 & 0.2 & 2.235 \\ %
\quad Split CP (cluster split) & 0.895 (2.9) & 0.932 & 0.670 & 0.0 & 0.971 \\ %
\quad GeoUniCP (studentized score) & 0.932 (0.7) & 0.924 & 0.872 & 2.4 & 1.859 \\ %
\quad GeoUniCP & 0.932 (0.7) & 0.919 & 0.858 & 2.4 & 2.002 \\ %
\quad GeoUniCP (cluster-mean target) & 0.908 (1.0) & 0.914 & 0.841 & 0.0 & 2.134 \\ %
\addlinespace
\multicolumn{6}{@{}l}{\textit{County life expectancy}} \\
\quad Split CP (unit split) & 0.885 (1.8) & 0.864 & 0.664 & 0.0 & 1.000 \\ %
\quad GeoUniCP (unit split) & 0.896 (1.9) & 0.885 & 0.709 & 0.0 & 1.015 \\ %
\quad Split CP (cluster split) & 0.899 (1.7) & 0.881 & 0.683 & 0.0 & 0.987 \\ %
\quad GeoUniCP (studentized score) & 0.914 (1.4) & 0.899 & 0.732 & 0.0 & 0.990 \\ %
\quad GeoUniCP & 0.914 (1.4) & 0.898 & 0.731 & 0.0 & 0.989 \\ %
\quad GeoUniCP (cluster-mean target) & 0.916 (1.6) & 0.907 & 0.735 & 0.0 & 0.991 \\ %
\addlinespace
\multicolumn{6}{@{}l}{\textit{China PM2.5}} \\
\quad Split CP (unit split) & 0.823 (2.9) & 0.810 & 0.642 & 0.0 & 1.000 \\ %
\quad GeoUniCP (unit split) & 0.836 (3.4) & 0.844 & 0.794 & 0.0 & 1.065 \\ %
\quad Split CP (cluster split) & 0.901 (2.5) & 0.891 & 0.758 & 0.0 & 0.990 \\ %
\quad GeoUniCP (studentized score) & 0.914 (2.4) & 0.918 & 0.885 & 0.0 & 1.011 \\ %
\quad GeoUniCP & 0.915 (2.3) & 0.917 & 0.881 & 0.0 & 1.002 \\ %
\quad GeoUniCP (cluster-mean target) & 0.903 (2.4) & 0.911 & 0.874 & 0.0 & 1.020 \\ %
\addlinespace
\multicolumn{6}{@{}l}{\textit{Seattle house sales}} \\
\quad Split CP (unit split) & 0.882 (1.5) & 0.875 & 0.795 & 0.0 & 1.000 \\ %
\quad GeoUniCP (unit split) & 0.892 (1.6) & 0.889 & 0.837 & 0.0 & 1.128 \\ %
\quad Split CP (cluster split) & 0.901 (1.6) & 0.895 & 0.816 & 0.0 & 0.972 \\ %
\quad GeoUniCP (studentized score) & 0.929 (1.3) & 0.910 & 0.866 & 2.0 & 0.981 \\ %
\quad GeoUniCP & 0.929 (1.2) & 0.912 & 0.867 & 2.0 & 1.000 \\ %
\quad GeoUniCP (cluster-mean target) & 0.914 (1.6) & 0.911 & 0.853 & 0.0 & 1.033 \\ %
\bottomrule
\end{tabular}
\end{table}

\subsection{What was not simulated}
\label{sec:S6-not-simulated}

On the benchmark maps, clusters were drawn by simple random sampling only. The unequal-probability case of Theorem~2, a Poisson sample of clusters with weights $(1-\pi_g)/\pi_g$ and the atom $w_g m_g$, was checked only by exact enumeration on small populations of nine clusters of one to four units, over all samples and all splits (Section~S1). There the ratio of expected miscovered units to expected target units was 0.043 to 0.155 at $\alpha$ between 0.3 and 0.5, below $\alpha$ in every case. %
This case was not simulated on the maps or on the simulated populations, and neither the applications of Sections~4.3 and~4.4 nor the Seattle analysis of Section~5.2 samples clusters.

\section{Nonrandom sites: weights, gate, diagnostics and sensitivity}
\label{sec:S7}

\textbf{Estimated inclusion probabilities.} $\hat{\pi}$ comes from a probabilistic classifier of sampled against unsampled units on the covariates of the whole map. The classifier is gradient boosting with 200 iterations, learning rate 0.05, minimum leaf size 40 and $L_2$ penalty 1.0. It is cross-fitted over five folds, so that a unit's own label does not set its $\hat{\pi}$, then rescaled to sum to the sample size and clipped to $[10^{-4},\,0.999]$. %
The weights are $\hat{w}=(1-\hat{\pi})/\hat{\pi}$. They are only as good as the assumption that, given the covariates, being sampled is unrelated to the outcome.

\textbf{Gate.} Unobserved units whose $\hat{\pi}$ falls below the first percentile of $\hat{\pi}$ over the sampled units receive an infinite interval. The floor uses no outcomes. %

\textbf{Diagnostics.}
\begin{itemize}
\item The classifier's area under the curve and the Kish effective sample size $(\sum_i\hat{w}_i)^2/\sum_i\hat{w}_i^2$ over the sampled units summarize overlap.
\item When the true inclusion probabilities are known, as in the simulations of Section 4, we also report $\tfrac12\operatorname{mean}_i\bigl|\hat{w}_i/\operatorname{mean}(\hat{w})-w_i/\operatorname{mean}(w)\bigr|$ over the sample. This is a sample-level proxy for the weight gap of Theorem 3, and it cannot be computed for a real network.
\end{itemize}

\textbf{Sensitivity.} Suppose the weights are known only to lie in $[\hat{w}_i/\Gamma,\ \hat{w}_i\Gamma]$. The worst case gives the lower bounds $l_i$ to small scores and the upper bounds $u_i$ to large scores and to the target's atom \citep*{jinrencandes2023}. The threshold is then the smallest $S_{(k)}$ with
\[
\frac{\sum_{i\leq k}l_i}{\sum_{i\leq k}l_i+\sum_{i>k}u_i+u_j}\geq1-\alpha.
\]
$\Gamma=1$ recovers the plug-in weights. For each $\Gamma$ fixed in advance the threshold is valid if the true weights lie in its box, and the thresholds are nested in $\Gamma$.

\section[Screening: weighted conformal p-values and CC-wBH]{Screening: weighted conformal p-values and\newline CC-wBH}
\label{sec:S8}

\textbf{Clip score.} For $H_i: y_i\leq c_i$, set $V_i(y)=M\,\1\{y>c_i\}+c_i\,\1\{y\leq c_i\}-\hat{\mu}(x_i)$, with $M>\max_i c_i$ fixed given the training fold. The score is nondecreasing in $y$ and constant for $y\leq c_i$. Write $V_i=V_i(y_i)$ and $\hat V_i=V_i(c_i)$.

\textbf{Weighted conformal p-values.} Give each population unit a unique ordered ID $d_i$, fixed before sampling. Write $Z_i=(V_i,d_i)$ and $\hat Z_j=(\hat V_j,d_j)$. Let $\prec$ be ascending lexicographic order, first by score and then by ID. The original p-values and all p-values recomputed after a swap use this same order, with each unit keeping its ID.
\[
p_j=\frac{\sum_{i\in C}w_i\,\1\{Z_i\prec\hat Z_j\}+w_j}{\sum_{i\in C}w_i+w_j}.
\]

\textbf{CC-wBH.}
\begin{enumerate}
\item The base rule applies BH at level $q'=\gamma q$ to the weighted p-values above.
\item For each target $j$, form the set $\hat A_j=C\cup\{j\}$, with keys $Z_i$ for $i\in C$ and $\hat Z_j$ for $j$. For a set $A$ carrying these keys, rerun the base rule for each possible target $k$ in the support of $\Pi(\cdot\mid A)$. Use $A\setminus\{k\}$ for calibration, the key carried by $k$ for its test, and $\hat Z_\ell$ for each other target $\ell\notin A$ outside the training fold. Write $r_k$ for the number of rejections.
\item Set $a_k=m/(q'r_k)$ if $k$ is a possible target and the base rule rejects it, and $a_k=0$ otherwise, where $m$ is the number of targets. Its cost is $\eta_k=\Pi(k\mid A)a_k$ and $\beta(A)=\sum_{k\in A}\eta_k$.
\item For uniform allocation, set $E_A(k)=a_k/\beta(A)$ when $\beta(A)>0$. For greedy allocation, fund the longest prefix of candidates with $a_k>0$ in increasing cost order whose total cost is at most one, breaking cost ties by the same score-and-ID order. Divide each funded $a_k$ by the funded total cost and set the other e-values to zero. A zero total cost gives all zero e-values. More generally, a fixed allocation supported on the base rejections is valid if $\sum_{k\in A}\Pi(k\mid A) E_A(k)\leq1$.
\item Set $e_j=E_{\hat A_j}(j)$ and apply e-BH at level $q$.
\end{enumerate}

\begin{sresult}{Theorem S8.1 (False discovery rate over all unobserved units).}
Suppose the exchange distribution has fixed unit weights, as under Poisson, conditional Poisson and simple random sampling. The split must inherit the design, and the clip score, $\gamma\in(0,1]$, and the allocation rule must be fixed given the training fold. Use permanent IDs as above. Then CC-wBH has false discovery rate at most $q$ over all unobserved units, under any spatial dependence. The same bound holds for stratified simple random sampling with fixed calibration counts given training, when swaps and their probabilities are restricted to the stratum with the extra unit. Under unstratified simple random sampling with $\gamma=1$, the uniform and greedy allocations coincide with BH on the ordered conformal p-values (Lemma S8.1).
\end{sresult}

\begin{proof}[Proof of Theorem S8.1]
Fix the training fold $D$. By Lemma S2 the calibration set keeps the fixed weights. Let $m=|T|$ and $\mathcal{H}_0=\{j\notin D: y_j\leq c_j\}$, so that the tested nulls are $T\cap\mathcal{H}_0$. For stratified sampling, the calibration counts fixed given $D$ identify the stratum with the extra unit from $A$. Formula (S1.2) still applies with the conditional exchange distribution supported on that stratum.

\emph{Step 1 (e-BH).} e-BH at level $q$ rejects $j$ only if $e_j\geq m/(q|\mathcal{R}|)$. Hence the false discovery proportion satisfies
\[
\sum_{j\in\mathcal{R}\cap\mathcal{H}_0}\frac{1}{|\mathcal{R}|}\leq\frac{q}{m}\sum_{j\in T\cap\mathcal{H}_0}e_j,
\]
and $\mathrm{FDR}\leq q\,\E\bigl[(1/|T|)\sum_{j\in T\cap\mathcal{H}_0}e_j\bigr]$. The false discovery proportion is zero when there are no rejections, and the target average is zero when $T$ is empty.

\emph{Step 2 (the set of a null target is observed).} For a set $A$ carrying the true keys, let $E_A(k)$ be the e-values assigned by steps 2--4. The set's keys and weights and the outside test keys and weights are fixed across swaps. In particular, each ID travels with its unit. Hence all swaps of the same set use one allocation vector with $\sum_{k\in A}\Pi(k\mid A)E_A(k)\leq1$. For a null target $j$, the clip score gives $V_j(y_j)=V_j(c_j)$, so $\hat Z_j=Z_j$. The observed set and its keys therefore agree with the true ones for $A_j=C\cup\{j\}$, and $e_j=E_{A_j}(j)$.

\emph{Step 3 (exchange).} Whether a unit is null is a fixed property of the unit. By (S1.2) applied to $f(S,j)=\1\{j\in\mathcal{H}_0\}\,e_j$,
\begin{align*}
\E\Bigl[\frac{1}{|T|}\sum_{j\in T\cap\mathcal{H}_0}e_j\Bigr]
&=\sum_A\nu(A)\sum_{k\in A}\Pi(k\mid A)\,\1\{k\in\mathcal{H}_0\}\,E_A(k)\\
&\leq\sum_A\nu(A)\sum_{k\in A}\Pi(k\mid A)\,E_A(k)\leq1.
\end{align*}
With Step 1, $\mathrm{FDR}\leq q$. Spatial dependence does not enter, and no positive dependence among the p-values is used.
\end{proof}

\begin{sresult}{Lemma S8.1 (equal weights).}
With equal weights, full swap support and $\gamma=1$, every set $A$ has budget $\beta(A)\leq1$. Consequently, under unstratified simple random sampling, CC-wBH with $\gamma=1$ and either the uniform or greedy allocation rejects exactly the units that BH rejects using the same ordered p-values.
\end{sresult}

\begin{proof}
With equal weights and full swap support, $\Pi(k\mid A)=1/(n+1)$, where $n+1=|A|$. Order the keys in $A$ by $Z_{(1)}\prec\dots\prec Z_{(n+1)}$. The keys have distinct ranks even when scores coincide. The target at position $\rho$ has p-value $\rho/(n+1)$. For an outside target $\ell$, let $b_\ell$ count the keys in $A$ that precede $\hat Z_\ell$. Removing the unit at $\rho$ removes one such key exactly when $\rho\leq b_\ell$. The resulting p-value, $(b_\ell+\1\{\rho>b_\ell\})/(n+1)$, is nondecreasing in $\rho$. Let $R^0(\rho)$ be the number of BH rejections with the target's p-value set to zero. Since all outside p-values are nondecreasing in $\rho$, $R^0(\rho)$ is nonincreasing. BH rejects the target at position $\rho$ exactly when $\rho/(n+1)\leq qR^0(\rho)/m$, in which case it makes $R^0(\rho)$ rejections. Thus the rejected positions form a prefix $1,\dots,\rho^*$. The budget is zero if the prefix is empty. Otherwise, $R^0(\rho)\geq R^0(\rho^*)\geq\rho^*m/((n+1)q)$ for $\rho\leq\rho^*$, so
\[
\beta(A)=\sum_{\rho\leq\rho^*}\frac{1}{n+1}\cdot\frac{m}{q\,R^0(\rho)}\leq\frac{\rho^*m}{(n+1)\,q\,R^0(\rho^*)}\leq1.
\]
With $\beta(A)\leq1$, greedy allocation funds all base rejections in the set, and both allocations divide by $\beta(A)$ if it is positive. Thus for the original BH rejection set $\mathcal{R}_{\mathrm{BH}}$, each of its units has $e_j\geq m/(q|\mathcal{R}_{\mathrm{BH}}|)$, and all other units have zero e-values. It follows that e-BH at level $q$ rejects exactly $\mathcal{R}_{\mathrm{BH}}$.
\end{proof}

With unequal weights, outside p-values also depend on the weight of the removed unit, so they need not be monotone in its rank. Conditional calibration enforces the bound when budgets exceed one.

Two features of Theorem S8.1 matter in practice.
\begin{enumerate}
\item The tested nulls vary with the sample. The proof bounds the contribution from each set and needs no positive dependence among the p-values.
\item Theorem S8.1 combines known parts, namely weighted conformal p-values, conditional calibration \citep{leeren2024} and e-BH, for a finite population sampled under a design. Section~\ref{sec:S1.9} reports an exact numerical check of the theorem.
\end{enumerate}

The selection is contained in the base rejection set. The two sets coincide when every base rejection has a set budget at most $1/\gamma$ under uniform allocation, or at most one under greedy allocation. Choosing $\gamma=0.9$ on the training fold can retain discoveries when budgets are slightly above one. %

\textbf{Related procedures.}
\begin{itemize}
\item The randomized and deterministic pruning of \citet{jincandes2026wcs} are valid under the same conditions, but they select few units when the weights are heterogeneous.
\item Running BH within regions and pooling the rejections does not control the overall false discovery rate; in simulation the pooled rate was 0.27 to 0.28 at $q=0.2$. %
\end{itemize}

\section{The coverage law, audit budgets and transfer to held-out regions}
\label{sec:S9}

\subsection{The coverage law and audit budgets}
\label{sec:S9.1}

\textbf{The law.} Fix the source training fit and the score rule before auditing a region of $n+m$ units, with $m\geq1$. Conditional on that fit and the finite population, draw the audit as a simple random sample of size $n$ without replacement. Let $k=\lceil(n+1)(1-\alpha)\rceil$ for $0<\alpha<1$. Use the $k$th smallest audited score as the common cutoff for every unaudited unit, with no refitting, weighting or randomized kernel. If the scores in the region are distinct and $k\leq n$, the covered count has the beta-binomial distribution with parameters $m$, $k$ and $n+1-k$. Writing $p=k/(n+1)$, the realized coverage has mean $p\geq1-\alpha$ and variance $p(1-p)(n+m+1)/[m(n+2)]$. If $k=n+1$, the cutoff is $+\infty$ and all $m$ target units are covered.

For tied scores, the same count law holds if a tie-break order is fixed independently of the audit and the prediction sets compare the resulting ordered score pairs. Ordinary closed sets calibrated on tied scores include every unit at the cutoff, so their covered count is at least the count given by such a tie break. The beta-binomial then bounds the lower tail of coverage.

\begin{proof}
For $k\leq n$, write $R$ for the rank of the $k$th audited score in the fixed order of the $n+m$ units. The first $R$ positions contain exactly $k$ audited units, so $R-k$ unaudited units are covered. The audit is a uniformly random $n$-subset of the ranks. The event $R=k+c$ occurs when the $k+c-1$ smallest ranks contain $k-1$ audited units and rank $k+c$ is audited. Thus
\[
\Prob(R-k=c)=\binom{c+k-1}{c}\binom{m-c+n-k}{m-c}\bigg/\binom{n+m}{n},\qquad c=0,\dots,m,
\]
which is the beta-binomial $(m;\,k,\,n+1-k)$ mass function. The argument uses only the fixed ranks and the audit design, so it applies under any spatial dependence \citep{vovk2012,marques2025}.
\end{proof}

\textbf{The budget.} Table~\ref{tab:S9.1} fixes the number $m$ of unaudited units across candidate audit sizes. It reports the smallest $n$ for which
\[
\Prob(\text{coverage}<1-\alpha-\varepsilon)\leq\delta
\quad\text{at every audit size } n'\in\{n,\ldots,20{,}000\}.
\]
The ceiling in $k$ can make the tail nonmonotone in audit size. The budget criterion checks all larger sizes in the search. For a fixed frame of $N$ units, instead evaluate the tail at $m=N-n'$ for each candidate size $n'<N$, and require $k\leq n'$ for a finite cutoff. With $m$ fixed, a normal approximation gives
\[
n^*\approx\frac{z_{1-\delta}^2\,\alpha(1-\alpha)}{\varepsilon^2-z_{1-\delta}^2\,\alpha(1-\alpha)/m},
\]
when its denominator is positive. Its large-$m$ limit is $z_{1-\delta}^2\alpha(1-\alpha)/\varepsilon^2$. Use the exact tail to check a proposed budget. At $\alpha=0.1$, $\varepsilon=0.05$ and $\delta=0.10$, the search gives $n^*=70$ for $m=300$ and 60 in the large-$m$ limit. %

\begin{table}[htbp]
\caption{Audit budgets $n^*(\alpha,\varepsilon,\delta,m)$ at $\alpha=0.1$ from the exact coverage law, with the normal approximation in parentheses. The number $m$ of unaudited units is fixed across candidate audit sizes. A dash indicates no qualifying budget under the search criterion through 20,000 audits.}
\label{tab:S9.1}
\centering
\small
\begin{tabular}{@{}ccrrrrr@{}}
\toprule
 & & \multicolumn{5}{c}{Unaudited units in the region, $m$} \\
\cmidrule(l){3-7}
$\varepsilon$ & $\delta$ & 100 & 300 & 1,000 & 10,000 & $\infty$ \\
\midrule
0.05 & 0.10 & 100 (145) & 70 (74) & 61 (63) & 60 (60) & 60 (60) \\
0.05 & 0.05 & 760 (3,746) & 151 (145) & 120 (108) & 110 (99) & 110 (98) \\
0.03 & 0.10 & -- & 310 (363) & 200 (197) & 170 (167) & 170 (165) \\
0.03 & 0.05 & -- & 1,830 (2,757) & 390 (371) & 300 (279) & 290 (271) \\
0.02 & 0.10 & -- & -- & 570 (587) & 390 (384) & 380 (370) \\
0.02 & 0.05 & -- & -- & 1,550 (1,556) & 690 (649) & 650 (609) \\
\bottomrule
\end{tabular}
\end{table}

\textbf{Unequal-probability audits.} The beta-binomial law uses uniform sampling. Replacing $n$ by the Kish effective sample size for an unequal-probability audit is a heuristic.

\subsection{Transfer to held-out regions}
\label{sec:S9.2}

In the new-region setting of Section~4.1 and in the PM2.5 west (Figure 7(c)), a model fitted outside a region is used inside it. To check that the conclusion does not hinge on one map, we repeated the comparison as a leave-one-region-out experiment on 17 tasks; the code is in the reproducibility materials. %

\textbf{Tasks and regions.} The tasks are the five maps of Table 1, with FIA entered twice, once with all predictors and once with site predictors only, that is, without basal area, trees per hectare, tree diameter, tree height and stand size; %
12,000 house sales across King County, Washington; the Democratic share of the vote in 3,108 U.S. counties; mean daily discharge of 670 catchments from the CAMELS data \citep{addor2017camels}; and the age-adjusted prevalence among adults in 2022 of eight conditions in 2,350 counties, from the PLACES estimates of the U.S. Centers for Disease Control and Prevention. %
Regions are the 9 NOAA climate regions for ERA5; states for FIA, county life expectancy, vote share and PLACES; two-digit hydrologic unit regions for CAMELS; 6 and 8 blocks from $k$-means clustering of the locations for the Seattle and King County sales; and the parts east and west of 105$^\circ$E for PM2.5. %
Every region with at least 60 units, up to the 10 largest of a task, was held out in turn, giving 144 held-out regions of 60 to 3,856 units (Table~\ref{tab:S9.2}). %

\textbf{Design.} For each held-out region, the source is every unit outside it, split at random in half into a training fold, on which the model, the scales and the regression-kriged score of Section~\ref{sec:S5.1} are fitted, and calibration units. Coverage of the held-out region's units is compared under two calibrations. Calibration on the source alone uses nothing from the region and carries no guarantee there. Calibration on a simple random audit of $n\in\{10,20,30,50,100\}$ of the region's units alone, with coverage evaluated on its other units, is the new-region case of Section 3.2 and has the guarantee of Theorem 1 for a score fixed before the audit. An audit of $n$ units was drawn only in regions of at least $2n$ units, so audits of 50 and 100 units were run in 99 and 49 of the 144 regions, from 15 tasks. %
GeoUniCP used one quantile for the whole region, without the randomized kernel, as in the new-region setting of Section~4.1, and split CP used the absolute residual of the same model. Each region was held out in 10 replicates, 1,440 runs in all, at $\alpha=0.1$. %
Unlike the new-region setting of Section~4.1, which observes a 35\% sample of the map outside the held-out region and gives each map 200 replicates, the source here is every unit outside the region, so the coverages differ from those of Section 4.1 for the same maps. %

\begin{table}[htbp]
\caption{Transfer to held-out regions: mean coverage of the held-out region's units at $\alpha=0.1$, by task. Source alone: calibrated on the calibration half of the other regions. Random audit: GeoUniCP calibrated on $n$ units drawn at random from the held-out region and evaluated on its other units. Each held-out region was used in 10 replicates. An audit of $n$ units was drawn only in regions of at least $2n$ units, so the columns for 50 and 100 audits rest on fewer regions (for 100 audits, on one region for each PLACES task, the vote share and PM2.5); a dash means that no region was large enough.}
\label{tab:S9.2}
\centering
\scriptsize
\setlength{\tabcolsep}{4pt}
\begin{tabular*}{\textwidth}{@{\extracolsep{\fill}}lrrrrrrrrrr@{}}
\toprule
 & & \multicolumn{2}{c}{Held-out regions} & \multicolumn{2}{c}{Source alone} & \multicolumn{5}{c}{GeoUniCP (random audit)} \\
\cmidrule(lr){3-4}\cmidrule(lr){5-6}\cmidrule(l){7-11}
Task & Units & Number & Size & Split CP & GeoUniCP & $n=10$ & 20 & 30 & 50 & 100 \\
\midrule
ERA5 temperature & 12,000 & 9 & 767--2,072 & 0.668 & 0.704 & 0.904 & 0.913 & 0.905 & 0.903 & 0.902 \\
FIA biomass, all predictors & 12,000 & 9 & 175--3,856 & 0.878 & 0.847 & 0.916 & 0.904 & 0.904 & 0.898 & 0.901 \\
FIA biomass, site predictors & 12,000 & 9 & 175--3,856 & 0.865 & 0.827 & 0.920 & 0.901 & 0.901 & 0.899 & 0.902 \\
County life expectancy & 1,548 & 7 & 60--96 & 0.905 & 0.896 & 0.920 & 0.901 & 0.894 & -- & -- \\
PM2.5 stations & 1,415 & 2 & 192--1,223 & 0.755 & 0.781 & 0.879 & 0.916 & 0.895 & 0.901 & 0.889 \\
Seattle house prices & 3,000 & 6 & 335--901 & 0.805 & 0.812 & 0.896 & 0.916 & 0.910 & 0.904 & 0.903 \\
King County house prices & 12,000 & 8 & 379--2,805 & 0.839 & 0.882 & 0.892 & 0.895 & 0.911 & 0.902 & 0.906 \\
County Democratic vote share & 3,108 & 10 & 95--254 & 0.909 & 0.887 & 0.914 & 0.917 & 0.899 & 0.898 & 0.901 \\
CAMELS discharge & 670 & 4 & 70--92 & 0.795 & 0.738 & 0.921 & 0.903 & 0.904 & -- & -- \\
PLACES arthritis & 2,350 & 10 & 92--254 & 0.738 & 0.719 & 0.899 & 0.897 & 0.903 & 0.894 & 0.894 \\
PLACES high blood pressure & 2,350 & 10 & 92--254 & 0.822 & 0.843 & 0.911 & 0.911 & 0.898 & 0.899 & 0.917 \\
PLACES cancer & 2,350 & 10 & 92--254 & 0.785 & 0.778 & 0.907 & 0.898 & 0.905 & 0.891 & 0.882 \\
PLACES asthma & 2,350 & 10 & 92--254 & 0.673 & 0.675 & 0.915 & 0.910 & 0.900 & 0.904 & 0.900 \\
PLACES depression & 2,350 & 10 & 92--254 & 0.519 & 0.513 & 0.899 & 0.896 & 0.900 & 0.909 & 0.888 \\
PLACES diabetes & 2,350 & 10 & 92--254 & 0.796 & 0.802 & 0.916 & 0.916 & 0.896 & 0.896 & 0.899 \\
PLACES obesity & 2,350 & 10 & 92--254 & 0.897 & 0.902 & 0.897 & 0.901 & 0.898 & 0.900 & 0.912 \\
PLACES stroke & 2,350 & 10 & 92--254 & 0.799 & 0.848 & 0.904 & 0.912 & 0.902 & 0.908 & 0.888 \\
\midrule
All tasks & & 144 & 60--3,856 & 0.789 & 0.790 & 0.908 & 0.906 & 0.902 & 0.900 & 0.902 \\
\bottomrule
\end{tabular*}
\end{table}

\textbf{Calibration on the source alone.} Coverage of the held-out regions often fell well short of the target. Over all tasks, regions and replicates, split CP covered 0.789 and GeoUniCP 0.790 of the held-out units on average; the 10th percentiles over runs were 0.424 and 0.530, and 42\% and 48\% of the runs fell below 0.85. LSCP, GeoSIMCP and GeoCP calibrated on the source covered 0.733, 0.760 and 0.749. By task, GeoUniCP's mean coverage ranged from 0.513 (PLACES depression) to 0.902 (PLACES obesity) (Table~\ref{tab:S9.2}). %

\textbf{Calibration on a random audit.} An audit brought the mean coverage of every task back to about 0.90. Over all tasks, GeoUniCP covered 0.908, 0.906, 0.902, 0.900 and 0.902 with audits of 10, 20, 30, 50 and 100 units, and the mean of each task at each audit size lay between 0.879 and 0.921; the lowest, PM2.5 with 10 audits, rests on 20 runs. %
The empirical 10th percentiles were 0.780, 0.813, 0.815, 0.836 and 0.858. For comparison, simulating the rank law of Section~\ref{sec:S9.1} in a frame of 159 units, the median region size over the audit runs, gave 0.792, 0.813, 0.822, 0.835 and 0.831. This reference uses a common frame size. The actual frame sizes varied, and every audit of 100 units used a region of at least 200 units. The share of runs below 0.85 was 0.200 at 10 audits and 0.055 at 100, across the regions eligible at each audit size. %

Split CP calibrated on the same audits covered 0.900 to 0.908. Theorem 1 applies to both scores, and the median ratio of GeoUniCP's interval width to split CP's was 0.965 over all audit runs and 0.922 in the 49 regions of at least 200 units. %
Adding the same audited units to the calibration pools of LSCP, GeoSIMCP and GeoCP, as in Figure 7(c), raised their coverage as the audit grew, to 0.856, 0.817 and 0.858 with 100 audits; these methods were designed for calibration units that are random and dense around the target, which a pool drawn mostly from other regions does not provide. %
Weights estimated from the covariates did not replace the audit, and the diagnostics of Section~\ref{sec:S7} showed why: a classifier of source against held-out units had an area under the curve of 0.797 to 0.999, the gate withheld a finite interval from 7\% (Seattle) to 98\% (PM2.5) of the held-out units, and on the remaining units coverage was 0.441 to 0.911 by task. The weight gap of Theorem 3 cannot be computed here, because a held-out region has no inclusion probabilities. %

Three caveats apply. The PLACES values are themselves model-based estimates, so for those eight tasks coverage refers to the published estimates, not to the true prevalence. The Seattle and King County regions are blocks from $k$-means clustering, not administrative units. And the guarantee of an audit concerns the units of the held-out region in the data.

\section{Explanations and the Seattle case}
\label{sec:S10}

This section describes the Seattle analysis in Figure~8 (Section~\ref{sec:S10-seattle}), compares joint and per-entry calibration (Section~\ref{sec:S10-entry}), and considers unequal-probability samples of units to explain (Section~\ref{sec:S10-pps}). All ranges use $\alpha=0.1$. The target is the declared explainer's output for the fitted model.

\subsection{House prices in Seattle: explanations from a random sample}
\label{sec:S10-seattle}

Hedonic models of house prices separate what a house is from where it is, and several papers in this journal ask how location enters prices \citep{rischard2020,ikefuji2021}. The exact TreeSHAP vector \citep{lundberg2020treeshap} of a fixed XGBoost price model \citep{chen2016xgboost} splits each modeled price into eight attribute entries and one location entry \citep{li2024}, and we ask for which houses the sign of the location entry can be resolved, that is, whether location raises or lowers the modeled price.

As in GeoXCP \citep{lou2025geoxcp}, explanations of the 3,000 sales are available for a random sample of 600 houses, half of which fit a geographic model of the explanation vector and half calibrate it, while the remaining 2,400 houses receive ranges for their explanation vectors. Because the 600 houses are a random sample, Theorem~1 applies, and Proposition~1 turns one threshold into a joint box for all nine entries.

Figure~8(a, b) shows whole-vector coverage of GeoUniCP's joint box and of GeoXCP's entrywise intervals in the 200-sample mapping analysis. The joint box covered 0.90 of the full vectors. Its local joint coverage, pooled over the 25 nearest houses, lay between 0.79 and 0.98 for nine houses in ten. Section~\ref{sec:S10-entry} compares two procedures designed for 90\% joint coverage in the 100-sample comparison.

In the split shown in Figure~8(c), the interval for the location entry excluded zero for 1,603 of the 2,400 houses, and all those signs agreed with the fixed model's exact explanations. The analyst can read the location interval together with the intervals for the eight attribute entries in each box. Proposition~1 guarantees whole-vector coverage averaged over unexplained houses and repeated draws.

\subsection{Joint and per-entry calibration}
\label{sec:S10-entry}

Joint coverage is the share of unexplained units whose whole explanation vector lies within its ranges. We compare two joint boxes on the same 100 Seattle draws and report per-entry coverage to document the different calibration targets. The synthetic population also allows us to study unequal probabilities (Section~\ref{sec:S10-pps}).

\paragraph{Setup.} The synthetic population is a $50\times 50$ grid of 2,500 cells on the unit square, with spatially varying coefficients like the simulations of GeoXCP: four attributes are Gaussian random fields with exponential covariance of range 0.1, and the outcome combines them with coefficients that vary over the grid, adds a further Gaussian random field, and adds noise whose standard deviation grows from 0.3 to 0.8 across the grid. In both populations the explained model is an XGBoost regression of the outcome on the attributes and the two coordinates, fitted once on 40\% of the units and then fixed, and the explanation of a unit is its exact TreeSHAP vector, whose location entry is the sum of the SHAP values of the two coordinates; the synthetic population thus has four attribute entries and one location entry. In each sample, 600 houses or 500 cells are explained; half of them fit a random forest that predicts the explanation vector from the attributes, the coordinates and the model's output, and the other half calibrate. Each case was repeated 100 times with independent samples.

All methods start from the same predictor of the explanation vector. The studentized joint box uses its predictions $\hat g_r(x_i)$ and training-fitted scales $\hat\sigma_r(x_i)$ to form the score $\max_r|\phi_{ir}-\hat g_r(x_i)|/\hat\sigma_r(x_i)$. GeoUniCP (joint box) uses the same maximum across entries with centers and scales from the regression-kriged score of Section~S5. Both boxes use the 90\% joint target, identical training and calibration folds, the same exchange weights, and the same randomized kernel when active. GeoUniCP (per entry) calibrates each studentized entry separately with the same exchange weights and localizer. GeoXCP calibrates each absolute residual with its target-centered Gaussian kernel. Its common bandwidth is chosen on the training half by interval score. The randomized kernel for the joint boxes was tuned on the training half and switched off in 79\% to 100\% of the samples across the three settings.

\begin{table}[tbp]
\caption{Coverage of explanation vectors at $\alpha=0.1$, 100 samples per case. Joint coverage is the share of unexplained units whose whole explanation vector lies within its ranges. Per-entry coverage is averaged over entries (mean) or minimized over entries (worst) within a sample, then averaged over samples. The sparsest tenth contains the unexplained units farthest from the nearest calibration unit. For each sample, width is the median across entries of the median interval width over target units divided by that entry's population standard deviation. The table averages these widths over samples.}
\label{tab:S10-entry}
\centering
\footnotesize
\renewcommand{\arraystretch}{1.12}
\begin{tabular}{@{}llccccc@{}}
\toprule
 & & & \multicolumn{2}{c}{Per entry} & Joint, & \\
\cmidrule(lr){4-5}
Explained units & Method & Joint & Mean & Worst & sparsest tenth & Width \\
\midrule
Seattle, 9 entries: & Studentized joint box & 0.902 & 0.987 & 0.970 & 0.888 & 1.466 \\ %
\quad random sample of 600 & GeoUniCP (joint box) & 0.901 & 0.987 & 0.972 & 0.889 & 1.309 \\ %
 & GeoXCP (per entry) & 0.522 & 0.905 & 0.879 & 0.504 & 2.06 \\ %
 & GeoUniCP (per entry) & 0.459 & 0.901 & 0.874 & 0.453 & 0.69 \\ %
\addlinespace
Synthetic, 5 entries: & GeoXCP & 0.652 & 0.904 & 0.882 & 0.631 & 1.97 \\ %
\quad random sample of 500 & GeoUniCP (per entry) & 0.629 & 0.901 & 0.880 & 0.622 & 1.25 \\ %
 & GeoUniCP (joint box) & 0.902 & 0.978 & 0.963 & 0.898 & 1.83 \\ %
\addlinespace
Synthetic, 5 entries: & GeoXCP & 0.622 & 0.894 & 0.854 & 0.574 & 1.98 \\ %
\quad Poisson sample, & GeoUniCP (per entry) & 0.643 & 0.907 & 0.871 & 0.679 & 1.40 \\ %
\quad expected size 500 & GeoUniCP (joint box) & 0.909 & 0.980 & 0.955 & 0.920 & 2.16 \\ %
\bottomrule
\end{tabular}

\smallskip
\begin{minipage}{\textwidth}\footnotesize
Monte Carlo standard errors are at most 0.005 for joint coverage and 0.002 for mean per-entry coverage. Calibration sets have 300 houses and about 250 cells; ranges are given for 2,400 houses and about 2,000 cells.
\end{minipage}
\end{table}

In Seattle, the studentized joint box and GeoUniCP reached mean joint coverage of 0.902 and 0.901 (Table~\ref{tab:S10-entry}). Their mean standardized widths were 1.466 and 1.309, a 10.7\% reduction for GeoUniCP. The paired differences (GeoUniCP minus studentized) were $-0.00035$ in coverage and $-0.157$ in width, with Monte Carlo standard errors of 0.00158 and 0.019. In the sparsest tenth of the unexplained houses, joint coverage was 0.888 and 0.889.

GeoXCP and GeoUniCP's per-entry intervals target individual entries. Under random sampling, these intervals covered about 0.90 per entry on average. In the 200-sample Seattle mapping analysis, GeoXCP covered the nine individual entries at rates ranging from 0.901 to 0.907. The whole-vector coverage in Table~\ref{tab:S10-entry} records what these per-entry procedures cover when evaluated against the joint target.

Under random sampling, the joint GeoUniCP box covered individual entries at 0.978 to 0.987 on average. Using the same score, its joint calibration made it 1.5 to 1.9 times as wide as the per-entry intervals.

\subsection{Explained units drawn with unequal probabilities}
\label{sec:S10-pps}

Explaining every unit is costly, and the units to be explained need not be chosen with equal probabilities. GeoUniCP handles this case with the exchange distribution of the design. In the synthetic population, the explained cells were a Poisson sample whose inclusion probabilities grew exponentially along one axis of the grid, scaled to an expected sample of 500 and truncated at 0.40, so that they ranged from 0.05 on one side of the grid to 0.40 on the other. GeoUniCP weights the calibration cells by $(1-\pi_i)/\pi_i$, the Poisson row of Table~2, so that Theorem~1 and Proposition~1 apply to the average over the unexplained cells; GeoXCP's kernel does not use the inclusion probabilities.

The joint box covered the whole explanation vector of 0.909 of the unexplained cells, and 0.920 in the sparsest tenth of the map (Table~\ref{tab:S10-entry}). Per-entry intervals covered their entries: 0.907 on average for GeoUniCP (per entry), which uses the design weights, and 0.894 for GeoXCP, whose lowest entry averaged 0.854; their joint coverage was 0.643 and 0.622. A design can therefore decide which units are explained, for example to save cost, and the joint box remains valid for all the others.

\section{The tuning protocol}
\label{sec:S11}

Theorem 1 holds when the score, the localizer and every tuning parameter are fixed given the training fold $D$: they may use the covariates and locations of all units, but no outcome of a calibration or target unit. This section lists every hyperparameter of the experiments, its value or grid, and how it is set. There are three kinds: constants fixed in advance and the same in every analysis; models fitted on $D$; and values chosen in each replicate by the inner split of $D$ described in Section~\ref{sec:S11-inner}. The published methods are tuned on the same training fold by the same inner split, so that every method uses the information that GeoUniCP uses and no more.

\subsection{The inner split}
\label{sec:S11-inner}

Every choice made per replicate uses one inner split of $D$. The units of $D$ are divided at random into $D_1$ (60\%) and $D_2$ (40\%); a random forest of 60 trees fitted on $D_1$ gives the absolute residuals of the units of $D_2$; and $D_2$ is halved at random twice, each time into a pseudo-calibration half and a pseudo-target half. A candidate value is scored by the interval score at level $\alpha$ of the thresholds that it gives on the pseudo-target half from the pseudo-calibration half, with equal weights, averaged over the two halvings; an infinite threshold is scored as the largest residual of the pseudo-target half. The candidate with the smallest score is chosen. Kernel bandwidths that depend on the training fold are computed from $D_1$ during this search.
The inner split reads outcomes of $D$ only. On the benchmark maps, in the 16 tasks of Section~\ref{sec:S4-tasks}, in the GRTS runs and for the lakes, it uses equal weights, also under unequal-probability designs; Section~\ref{sec:S11-other} notes the runs in which it uses the design weights.

\subsection{GeoUniCP}
\label{sec:S11-geounicp}

Table~\ref{tab:S11-geounicp} lists the settings of GeoUniCP on the benchmark maps, in the 16 tasks of Section~\ref{sec:S4-tasks} and in the PM2.5 analyses of Section 4.4; Section~\ref{sec:S11-other} gives the departures in the other runs. The score is the regression-kriged score of Section~\ref{sec:S5}. On the benchmark maps the randomized kernel is used under random and unequal-probability sampling only; under cluster sampling, in a new region and at nonrandom sites the threshold is the weighted quantile without a kernel (Section 3.3).

\begin{table}[htbp]
\caption{Settings of GeoUniCP. $D$: training fold; $D_1$: the 60\% part of the inner split (Section~\ref{sec:S11-inner}). Forests are random forests with 60\% of the predictors tried at each split; the predictors are the covariates and the coordinates.}
\label{tab:S11-geounicp}
\centering
\footnotesize
\renewcommand{\arraystretch}{1.15}
\begin{tabularx}{\textwidth}{@{}>{\raggedright\arraybackslash}p{0.17\textwidth}Y>{\raggedright\arraybackslash}p{0.22\textwidth}@{}}
\toprule
Component & Setting & How it is set \\
\midrule
Mean model $\hat\mu$ & Forest of 100 trees, minimum leaf size 3 (the package default has 200 trees) & Fitted on $D$ \\
Scale $\hat\sigma$ & Forest of 60 trees, minimum leaf size 10, fitted to the absolute residuals of 60-tree forests cross-fitted over two halves of $D$; floored at 0.1 times their mean & Fitted on $D$ \\
Residuals for the kriged score & Out-of-fold residuals of 60-tree forests over five folds of $D$; in cluster samples each cluster stays in one fold & Folds drawn at random \\
Residual covariance & Exponential with a nugget, for the standardized residuals $r/\hat\sigma$: range $\in\{0.01, 0.02, 0.05, 0.1, 0.2, 0.4\}$ times the 95th percentile of the pairwise distances, nugget share $\in\{0.1, 0.25, 0.5, 0.75, 0.9\}$, or a pure nugget, in which case there is no kriging & Profile likelihood on at most 800 randomly chosen units of $D$ \\
Kriging $\hat m(s)$ & Simple kriging from the 64 nearest units of $D$; leave one out on $D$ (leave a fold out in cluster samples) & Fixed \\
New scale $t(x,s)$ & Forest of 60 trees, minimum leaf size 10, with the kriging variance as an added predictor; floored at 0.1 times the mean absolute residual after kriging & Fitted on $D$ \\
Residual quantiles & Gradient-boosted quantile regression at levels $\alpha/2$ and $1-\alpha/2$: 80 iterations, learning rate 0.05, depth 3, minimum leaf size $\max(20, |D|/50)$; spread floored at 0.2 & Fitted on $D$ \\
Upgrade guard & The kriging upgrade, then the quantile upgrade on top of it, is kept if it lowers the mean interval score, cross-fitted over the five folds and weighted by the exchange weights (threshold: any decrease); no upgrade with fewer than 30 training units, or fewer than 30 training clusters in a cluster sample & Per replicate, on $D$ \\
Randomized kernel & Bandwidth $h_k$: the radius at which the design weight of the training units, searched among the 1,024 nearest, reaches $\kappa w_k$; $\kappa\in\{20, 40, 80, 160\}$ with $\kappa<|D_1|$ & Inner split: smallest interval score among the values with at most 0.5\% infinite thresholds; no kernel if none qualifies \\
Groups & Regions; terciles of $\pi$; lake-area classes & Fixed in advance \\
Estimated $\hat\pi$ (nonrandom sites) & Gradient-boosting classifier of sampled against unsampled units: 200 iterations, learning rate 0.05, minimum leaf size 40, L2 penalty 1.0; cross-fitted over five folds; predictors: the standardized covariates and coordinates of every unit of the map, with the standardized log population for the county map; rescaled to sum to the sample size and clipped to $[10^{-4}, 0.999]$ & Fitted on the sampling indicators of all units, no outcome \\
Gate & No finite interval where $\hat\pi$ is below the first percentile of $\hat\pi$ over the sample & No outcome \\
Sensitivity $\Gamma$ & $\Gamma=2$ on the benchmark maps; $\Gamma\in\{1.5, 2, 3\}$ for the lakes & Fixed in advance \\
\bottomrule
\end{tabularx}
\end{table}

Three remarks complete Table~\ref{tab:S11-geounicp}. First, the experiments use forests of 100 trees for $\hat\mu$ and of 60 trees for the scales and the cross-fitted models, whereas the package defaults are 200 trees for $\hat\mu$ (Section~\ref{sec:S5}) and 100 for the scale forests; like every setting in the table, the forest sizes can affect width but not validity.
Second, the guard's interval score is weighted by the exchange weights of the design, so that it targets the unobserved units: the odds $(1-\pi_i)/\pi_i$ under unequal-probability sampling, and equal weights otherwise, including at nonrandom sites, where the score is fitted before the estimated weights are used.
Third, the classifier for $\hat\pi$ is trained on about 80\% of a map of at most 12,000 units, so the automatic early stopping of \texttt{scikit-learn}, which starts above 10,000 training units and draws its validation set at random, is never triggered on the benchmark maps, and the gate is reproducible.

\paragraph{Constants set during development.} The grids, the 0.5\% limit on infinite thresholds, the guard threshold and the minimum numbers of training units and clusters are the same in every analysis. The guard threshold (any decrease of the cross-fitted interval score) and the minimum of 30 training clusters were chosen in pilot runs on populations used in this paper: the random-split tasks of Section~\ref{sec:S4-tasks}, earlier known-design, cluster and convenience samples of ERA5 and FIA, the county map and the simulated fields. Because the populations are the same, the efficiency gains of the regression-kriged score may be slightly optimistic. Validity is not affected: a constant is fixed given every training fold, so Theorem 1 applies to whichever value was chosen.

\subsection{What the training fold chose}
\label{sec:S11-chosen}

Table~\ref{tab:S11-chosen} reports the choices made on the training fold on the benchmark maps. The kriging upgrade was kept in every replicate on ERA5 under random sampling and in most replicates on Seattle, and in about half of the replicates or fewer on the other maps; the quantile upgrade was kept in most replicates on ERA5 and FIA and rarely on the county map and PM2.5. When the kernel was kept, $\kappa$ was 160 in 889 and 80 in 152 of the 2,000 replicates of the two designs that use it; 20 and 40 were never chosen. On PM2.5, whose training folds hold about 250 stations, the kernel was dropped in all but 8 of the 400 replicates, because no value of $\kappa$ kept the share of infinite thresholds on the inner split at or below 0.5\%; locality there came from the score alone.
On the 16 random-split tasks of Section~\ref{sec:S4-tasks}, the kriging upgrade was kept in 439 and the quantile upgrade in 327 of the 540 replicates, and the kernel in 232 ($\kappa=160$ in 198, $\kappa=80$ in 34), mostly not on the PLACES tasks and Meuse. In the GRTS runs of Section~\ref{sec:S4-grts}, the kernel was kept in 1,345 of the 1,500 replicates ($\kappa=160$ in 1,134, $\kappa=80$ in 211).

\begin{table}[htbp]
\caption{Choices made on the training fold on the benchmark maps: the number of the 200 replicates in which the kriging upgrade, the quantile upgrade and the randomized kernel were kept. The kernel is used under random and unequal-probability sampling only. In a new region the score is fitted on the source.}
\label{tab:S11-chosen}
\centering
\footnotesize
\begin{tabular}{@{}llccccc@{}}
\toprule
Sampling scenario & Kept & ERA5 & FIA & County & PM2.5 & Seattle \\
\midrule
Random sample & Kriging & 200 & 71 & 77 & 103 & 195 \\
 & Quantiles & 200 & 200 & 2 & 24 & 49 \\
 & Kernel & 185 & 173 & 87 & 6 & 138 \\
\addlinespace
Unequal probability & Kriging & 179 & 55 & 82 & 98 & 194 \\
 & Quantiles & 152 & 200 & 8 & 30 & 58 \\
 & Kernel & 192 & 147 & 63 & 2 & 48 \\
\addlinespace
Cluster sample & Kriging & 16 & 31 & 39 & 76 & 108 \\
 & Quantiles & 126 & 199 & 4 & 21 & 46 \\
\addlinespace
Nonrandom sites & Kriging & 200 & 9 & 123 & 100 & 195 \\
 & Quantiles & 197 & 200 & 7 & 7 & 49 \\
\addlinespace
New region & Kriging & 200 & 79 & 96 & 116 & 195 \\
 & Quantiles & 199 & 200 & 2 & 19 & 56 \\
\bottomrule
\end{tabular}
\end{table}

\subsection{Published methods and references}
\label{sec:S11-baselines}

Table~\ref{tab:S11-baselines} lists the settings of the published methods and of the regression-kriging reference. GeoCP and GeoSIMCP are run as in their published code, with the absolute residual of the shared $\hat\mu$ and no design weights. LSCP was not run from its authors' code: it is their nearest-neighbor algorithm, with the $k$ nearest calibration units weighted equally, applied in split form to the same absolute residual. \citet*{mao2024} instead score with a standardized kriging residual, evaluate a plug-in version that reuses the data, and recommend weighting the neighbors by a Gaussian kernel; Section~\ref{sec:S4-slscp} runs that version with the authors' package. In their own simulations the split version of LSCP covered 0.861 to 0.907 at the 0.90 level, close to the 0.847 to 0.886 that it covered here under random sampling (Table~\ref{tab:S3-coverage}).
Only bandwidths and neighbor counts are tuned, on the inner split. In a new region they are tuned on the source training fold, and the audited units join their calibration pool.

\begin{table}[htbp]
\caption{Settings of the published methods and of the references. $D_2$: the 40\% part of the inner split; $n$: calibration units; $b$: median distance from a unit of $D$ to its tenth nearest unit of $D$. Distances for GeoCP and GeoXCP are in kilometers.}
\label{tab:S11-baselines}
\centering
\footnotesize
\renewcommand{\arraystretch}{1.15}
\begin{tabularx}{\textwidth}{@{}>{\raggedright\arraybackslash}p{0.15\textwidth}Y>{\raggedright\arraybackslash}p{0.22\textwidth}@{}}
\toprule
Method & Setting and grid & How it is set \\
\midrule
Split CP & Absolute residual, equal weights & Nothing to tune \\
GeoCP \citep*{lou2025} & Gaussian kernel $\exp\{-d^2/(2h^2)\}$ centered at the target, no target atom, quantile level $\lceil(1-\alpha)(n+1)\rceil/n$, as in its published code; $h\in b\times\{1, 2, 4, 8, 16, 32\}$ & Inner split \\
GeoSIMCP \citep{luo2026} & Kernel $\exp\{-(\lambda d_{\mathrm{geo}}^2+(1-\lambda)d_{\mathrm{cov}}^2)/(2h^2)\}$ centered at the target, no atom, on the coordinates divided by their pooled standard deviation and on the standardized covariates; $\lambda\in\{0, 0.25, 0.5, 0.75, 1\}$, $h\in\{0.1, 0.25, 0.5, 1, 2\}$ & Inner split, over the 25 pairs \\
LSCP \citep*{mao2024} & The $k$ nearest calibration units of the target, equal weights, no atom; $k\in\{20, 50, 100\}$ with $k<|D_2|/2$, or $\max(5, \lfloor |D_2|/4\rfloor)$ if none qualifies; at most $n-1$ & Inner split \\
GeoXCP \citep{lou2025geoxcp} & For each entry of the explanation vector, the kernel of GeoCP on that entry's absolute residual; one bandwidth for all entries, $h\in b\times\{1, 2, 4, 8, 16, 32\}$ & Inner split, averaging the entries' interval scores, each divided by the entry's median residual \\
LSCP (JX) \citep{jiangxie2026} & Quantile regression forest of 50 trees on the residuals of the $K$ nearest calibration units, all predictors tried at each split, leaves of any size, bootstrap samples; $K\in\{5, 9, 20, 50\}$ with $K<|D_2|/2$, depth $\in\{5, 10\}$; for the shortest-interval rule, the lower level is searched over 11 equally spaced points of $[0, \alpha]$ & Inner split with signed residuals, each rule by its own interval score \\
sLSCP \citep*{mao2024} & The authors' R package \texttt{scp} on the residuals $y-\hat\mu$ at the calibration units, coordinates rescaled to the unit square: Gaussian kernel of bandwidth $\eta$, standardized kriging residual, Mat\'ern parameters from the package's variogram fit, plugged in; $\eta\in m\times\{3, 5, 8, 12, 20\}$, $m$ the median nearest-neighbor spacing of the calibration units & Once per map, on 100 held-out calibration units of the first random-sample replicate (Section~\ref{sec:S4-slscp}) \\
Regression kriging (reference) & Ridge trend (penalty 1) on the standardized covariates and coordinates; Gaussian process on the trend residuals, scaled to unit variance, over the two standardized coordinates: a constant in $[0.01, 100]$ times a Mat\'ern covariance of smoothness $3/2$ with one range per coordinate in $[0.001, 100]$, plus a nugget in $[0.0001, 2]$; interval: kriging mean $\pm z_{0.95}$ predictive standard deviations, nugget included & Maximum likelihood on the training and calibration folds: exact up to 800 units, otherwise a nearest-neighbor approximation with 10 and then 30 conditioning units; prediction by exact conditioning up to 3,000 units, otherwise from the 150 nearest \\
\bottomrule
\end{tabularx}
\end{table}

The fixed choices of GeoCP and GeoSIMCP follow their code: GeoSIMCP scales both coordinates by one pooled standard deviation and standardizes the covariates, which exclude the coordinates. LSCP weights its neighbors equally, as in its unsmoothed form. RLCP \citep{hore2025}, whose random center GeoUniCP's kernel adopts, is not run as a separate method, and WBCP \citep{lou2026wbcp} enters only the comparison with its published code in Section~\ref{sec:S12}.

\subsection{Other runs}
\label{sec:S11-other}

\paragraph{Other base learners (Section~\ref{sec:S4-learners}).} The learner replaces the 100-tree forest of $\hat\mu$ and the 60-tree forests of the cross-fitted residuals and of the inner split. Gradient boosting is histogram-based, with 300 iterations (150 for the cross-fitted and inner-split models), learning rate 0.06, 31 leaves, minimum leaf size 20, L2 penalty 1 and no early stopping. Regression kriging is a ridge trend (penalty 1) and a Gaussian process with the covariance of Table~\ref{tab:S11-baselines}, fitted by \texttt{scikit-learn}'s maximum likelihood on at most 800 training units (600 for the smaller models). The MLP has two hidden layers of 64 units, L2 penalty 0.001, learning rate 0.001, at most 400 epochs and early stopping on 15\% of the training units with a patience of 20 epochs, with standardized inputs and outcome. In the comparison of scale models, the learner as scale model is gradient boosting with 100 iterations and minimum leaf size 40, the same regression kriging, or an MLP with one hidden layer of 32 units.

\paragraph{Earlier runs on the full ERA5 and FIA populations.} The Poisson samples of ERA5 and FIA in Table~\ref{tab:S4-krig} and the GRTS runs of Section~\ref{sec:S4-grts} use the 100-tree forest for $\hat\mu$ and take $\hat\sigma$ from its out-of-bag residuals, with a 100-tree scale forest of minimum leaf size 10, floored at 0.1 times their mean. In the GRTS runs, $\kappa$ is chosen by the inner split as in Table~\ref{tab:S11-geounicp}. In the earlier Poisson samples, $\kappa$ was chosen from $\{10, 20, 40, 80, 160\}$ by the inner split, run with studentized residuals and the design weights, among the values whose share of infinite thresholds, simulated from calibration draws given $D$ without outcomes, was at most 0.2\% (160 if none was), and the largest design weights could be truncated at a level chosen on $D$, with $\alpha$ lowered by the simulated total-variation gap that the truncation causes (Theorem~3). The county sample of Table~\ref{tab:S4-krig} follows Table~\ref{tab:S11-geounicp}.

\paragraph{Lakes (Section 4.3).} Each split of the 1,005 lakes trains on 40\%, calibrates on 40\% and holds out 20\%. The mean model and $\kappa$ follow Table~\ref{tab:S11-geounicp}, $\hat\sigma$ comes from out-of-bag residuals as above, the guard of the score is weighted by the odds $d_i-1$ computed from the published weights $d_i$, GeoUniCP (by lake area) restricts the weights to the target lake's area class, and $\Gamma\in\{1.5, 2, 3\}$ is fixed in advance.

\paragraph{Simulated fields (Figure~\ref{fig:S3-sim} and Section~\ref{sec:S4-seeds}).} The mean model is a random forest of 80 trees with minimum leaf size 3, the score is the absolute residual, and there is no kernel and nothing to tune.

\paragraph{Explanation vectors (Section~\ref{sec:S10}).} The explained model is fixed before any sampling: gradient-boosted trees (300 trees, depth 5, learning rate 0.05, subsampling 0.8) trained once on a fixed 40\% of the units, explained by exact TreeSHAP. The predictor of the explanation vector is a 150-tree forest, with half of the predictors tried at each split, on the attributes, the coordinates and the model's prediction, and the entry scales are 80-tree forests fitted to absolute residuals cross-fitted over two halves of $D$, floored at 0.05 times their mean. The kriged score for the vector (Section~\ref{sec:S5}) uses five folds of 60-tree forests, a covariance for each entry fitted on at most 400 units, the 64 nearest training units and an 80-tree forest as the new scale; it has no guard and stays studentized below 100 training units. $\kappa\in\{20, 40, 80\}$ is chosen by the inner split applied to the maximum score, with the design weights, and GeoXCP's bandwidth as in Table~\ref{tab:S11-baselines}.

\section{Published methods as settings of GeoUniCP, and numerical equivalence with their code}
\label{sec:S12}

\subsection{Published conformal methods as settings of GeoUniCP}
\label{sec:S12-settings}

Table~\ref{tab:S12-settings} gives the correspondence used in Section~3.4: each published method is a setting of Algorithm~\ref{alg:S5-geounicp}, fixed by its exchange distribution, score, localizer and output.

\begin{table}[tbp]
\caption{Published conformal methods as settings of GeoUniCP. The exchange distribution is the source of validity; the localizer is the source of locality.}
\label{tab:S12-settings}
\centering
\footnotesize
\renewcommand{\arraystretch}{1.15}
\begin{tabularx}{\textwidth}{@{}>{\hsize=1.12\hsize}Y>{\hsize=1.18\hsize}Y>{\hsize=0.93\hsize}Y>{\hsize=0.93\hsize}Y>{\hsize=0.82\hsize}Y>{\hsize=1.02\hsize}Y@{}}
\toprule
Method & Exchange distribution & Score & Localizer & Output & Guarantee \\
\midrule
Split CP & Equal weights & Absolute residual & None & Interval & Theorem~1 (random sample) \\
Mondrian CP & Equal weights within groups & Any & Group restriction & Interval & Theorem~1 within groups \\
RLCP \citep{hore2025} & Equal weights & Any & Randomized center & Interval & Theorem~1 \\
GeoCP \citep*{lou2025} & Kernel centered at the target$^{\dagger}$ & Absolute residual & Geographic kernel & Interval & Gap bounded by Theorem~3 \\
GeoSIMCP \citep{luo2026} & Kernel centered at the target$^{\dagger}$ & Absolute residual & Geographic and covariate kernel & Interval & Gap bounded by Theorem~3 \\
GeoXCP \citep{lou2025geoxcp} & Kernel centered at the target$^{\dagger}$ & Residual of each explanation entry & Geographic kernel & Interval for each entry & Gap bounded by Theorem~3, entry by entry \\
LSCP \citep*{mao2024} & $k$ nearest calibration units of the target$^{\ddagger}$ & Standardized kriging residual & $k$ nearest neighbors & Interval & Asymptotic, under infill \\
WBCP \citep{lou2026wbcp} & Estimated covariate-shift weights & Monotone loss & Optional kernel & Its own credible output & Gap bounded by Theorem~3 when weights are estimated \\
GeoUniCP & From the observation process (Table~2) & Regression-kriged residual, or studentized & Randomized geographic kernel; groups & Interval, joint box, screening & Theorems~1 and 2; Proposition~1; screening by Theorem~S8.1 \\
\bottomrule
\end{tabularx}

\smallskip
\begin{minipage}{\textwidth}\footnotesize
$^{\dagger}$A kernel centered at the target replaces $\Pi$; coverage holds when nearby units are locally exchangeable, the setting GeoCP was designed for. $^{\ddagger}$Equal weights over the $k$ neighbors and no atom at $+\infty$; in Sections~4 and~S3, LSCP is run with the absolute residual (Section~\ref{sec:S11-baselines}). The \texttt{geounicp} package reproduces the published code of GeoCP, GeoSIMCP and WBCP exactly (Section~\ref{sec:S12-equiv}).
\end{minipage}
\end{table}

\subsection{Numerical equivalence with the published code}
\label{sec:S12-equiv}

For three settings of Table~\ref{tab:S12-settings}, the published code of the method and the corresponding setting of the \texttt{geounicp} package were run on the same inputs and all their outputs compared. The comparisons are part of the package's tests. For the other settings of the table, no published code was compared.

\paragraph{GeoCP and GeoSIMCP.} Both comparisons concern the calibration step: given calibration residuals with their locations, and for GeoSIMCP also their covariates, each method returns a threshold for every target, the half-width of its interval. The inputs were 300 calibration units with exponentially distributed scores at uniformly random locations in the unit square, each with three standard normal covariates, and 200 targets drawn in the same way, with a fixed seed. GeoCP, in its published form, was compared at kernel bandwidths 0.05 and 0.2, and GeoSIMCP with bandwidth 0.7 and weight $\lambda=0.4$ on geographic distance, and $1-\lambda$ on covariate distance, in its joint distance. For both methods the thresholds of all 200 targets were identical: the largest absolute difference was 0. The original GeoSIMCP code adds $10^{-8}$ to covariate distances, which could move a threshold to an adjacent calibration score, so the test tolerates differences at up to 1\% of the targets; none occurred.

\paragraph{WBCP.} The deployed rule of WBCP takes likelihood-ratio weights and a bounded loss, evaluated on a grid of candidate thresholds and nonincreasing in the threshold. It selects a plug-in threshold, draws thresholds from a weighted posterior with a trailing atom, takes the first grid value whose posterior probability reaches $\beta$, and clamps this value at the plug-in threshold. The package reproduced the rule on 30 random instances, with 30 to 400 calibration units weighted for a known covariate shift, 10 to 60 candidate thresholds, $\alpha\in\{0.1,0.2\}$, $\beta\in\{0.5,0.8,0.95\}$ and a random mass for the trailing atom, and on 10 instances in which the loss is the miscoverage of an interval. With the same random seed, the deployed, credible and plug-in thresholds, the feasibility flag, the posterior probabilities over the grid, all posterior draws, the posterior spread and the Kish effective sample size were identical, as were the likelihood-ratio weights, element by element; the largest absolute difference was again 0. The comparison uses the package's option that clamps at the plug-in threshold, as the published code does. The package's default clamps instead at the weighted conformal threshold that includes the test atom, which can only raise the deployed threshold; in a separate check with $\beta=0.8$ or $0.95$ the two never differed.

\section{All numbers for the real-data analyses}
\label{sec:S13}

This section collects the numbers behind Sections~4.3 and~4.4 and the Seattle analysis of Section~\ref{sec:S10-seattle}, at $\alpha=0.1$. Section~\ref{sec:S10} describes the setup of the explanation analysis, and Section~S9 the coverage law used for the audits.

\subsection{Chlorophyll in U.S. lakes}
\label{sec:S13-lakes}

The held-out checks split the 1,005 sampled lakes at random 500 times into 40\% training, 40\% calibration and 20\% held-out lakes. Coverage of the target population is estimated on the held-out lakes by a ratio (H\'ajek) estimator with the published survey weights \citep{sarndal1992}; its standard error uses the with-replacement linearization, which is conservative for a spatially balanced sample, and each lake's coverage is first averaged over the splits in which it was held out, so the estimate pools all 1,005 sampled lakes, whose weights have an effective sample size of about 122 (about 30 for a single held-out fifth). The odds $d-1$ are floored at 0.001; this matters only for the 49 target lakes whose constructed weight is below 1 (as low as 0.25), which no inclusion probability can produce. The floor gives these lakes an essentially zero atom and so the narrowest intervals the calibration allows; even so, their median width was 1.84 $\log_{10}$ units, against 1.74 for the other target lakes, and none of their intervals fell within a single trophic class in any of the 50 splits, so the conclusion about classifying individual lakes does not depend on how these weights are handled.
Widths are design-weighted medians and interval scores design-weighted means, both in $\log_{10}$ units of chlorophyll a and with intervals truncated to the observed range $[-1, 3.6]$; the share of unbounded intervals is design-weighted. Table~\ref{tab:S13-lakes} gives the results by method, Table~\ref{tab:S13-lakes-area} by lake area and Table~\ref{tab:S13-lakes-checks} the further checks.

\begin{table}[htbp]
\caption{Lakes: coverage of the target population estimated on held-out lakes, 500 random splits. Width: design-weighted median width; score: design-weighted interval score, both in $\log_{10}$ units; unbounded: design-weighted share of unbounded intervals. Difference: the method's coverage minus GeoUniCP's on the same held-out lakes, with its standard error.}
\label{tab:S13-lakes}
\centering
\footnotesize
\renewcommand{\arraystretch}{1.1}
\begin{tabular}{@{}lcccccc@{}}
\toprule
Method & Coverage & 95\% CI & Difference (SE) & Width & Score & Unbounded \\
\midrule
GeoUniCP & 0.911 & 0.868--0.954 & & 1.95 & 2.57 & 4\% \\ %
GeoUniCP (by lake area) & 0.927 & 0.898--0.955 & $+0.015$ (0.008) & 2.22 & 2.82 & 12\% \\ %
Weighted split CP & 0.905 & 0.854--0.957 & $-0.006$ (0.007) & 1.83 & 2.45 & 3\% \\ %
GeoUniCP (design ignored) & 0.874 & 0.817--0.931 & $-0.037$ (0.009) & 1.62 & 2.40 & 0\% \\ %
Split CP & 0.884 & 0.828--0.940 & $-0.027$ (0.009) & 1.67 & 2.31 & 0\% \\ %
GeoCP & 0.881 & 0.824--0.937 & $-0.031$ (0.009) & 1.65 & 2.32 & 0\% \\ %
GeoSIMCP & 0.875 & 0.817--0.933 & $-0.036$ (0.010) & 1.62 & 2.33 & 0\% \\ %
LSCP & 0.847 & 0.788--0.907 & $-0.064$ (0.011) & 1.48 & 2.39 & 0\% \\ %
sLSCP & 0.860 & 0.801--0.918 & $-0.051$ (0.011) & 1.55 & 2.36 & 0\% \\ %
\addlinespace
\multicolumn{7}{@{}l}{\emph{Sensitivity box for nonresponse, with the survey weights and without the localizer}} \\
\quad $\Gamma=1$ & 0.907 & 0.855--0.958 & & 1.93 & 2.56 & 3\% \\ %
\quad $\Gamma=1.5$ & 0.975 & 0.967--0.984 & & 2.58 & 2.91 & 10\% \\ %
\quad $\Gamma=2$ & 0.985 & 0.979--0.992 & & 2.92 & 3.22 & 21\% \\ %
\quad $\Gamma=3$ & 0.992 & 0.987--0.997 & & 3.93 & 3.76 & 42\% \\ %
\addlinespace
\multicolumn{7}{@{}l}{\emph{Design weights without the nonresponse adjustment (target: the lakes that could be sampled)}} \\
\quad GeoUniCP & 0.906 & 0.872--0.939 & & 1.76 & 2.43 & 4\% \\ %
\bottomrule
\end{tabular}

\smallskip
\begin{minipage}{\textwidth}\footnotesize
LSCP is the nearest-neighbor method of \citet*{mao2024} and sLSCP its smoothed version, run with the authors' package and a bandwidth of 8 times the median nearest-neighbor spacing, chosen as in Section~\ref{sec:S4-slscp}. Split CP, GeoCP, GeoSIMCP, LSCP, sLSCP and GeoUniCP (design ignored) ignore the survey weights; weighted split CP uses them with the absolute residual and no localizer.
\end{minipage}
\end{table}

\begin{table}[htbp]
\caption{Lakes: design-weighted coverage of the held-out lakes by lake area, 500 random splits, with the share of each area class in the target population and in the sample, and the standard errors of GeoUniCP's coverage.}
\label{tab:S13-lakes-area}
\centering
\footnotesize
\renewcommand{\arraystretch}{1.1}
\begin{tabular}{@{}lccccc@{}}
\toprule
Lake area (ha) & 1--4 & 4--10 & 10--20 & 20--50 & $>$50 \\
\midrule
Share of the target population & 66\% & 16\% & 7\% & 6\% & 5\% \\ %
Share of the sample & 20\% & 16\% & 18\% & 19\% & 26\% \\ %
\addlinespace
GeoUniCP & 0.900 & 0.937 & 0.924 & 0.944 & 0.919 \\ %
\quad standard error & 0.033 & 0.016 & 0.018 & 0.013 & 0.020 \\ %
GeoUniCP (by lake area) & 0.925 & 0.936 & 0.927 & 0.924 & 0.924 \\ %
Weighted split CP & 0.888 & 0.945 & 0.927 & 0.948 & 0.932 \\ %
GeoUniCP (design ignored) & 0.856 & 0.909 & 0.903 & 0.933 & 0.904 \\ %
Split CP & 0.859 & 0.938 & 0.916 & 0.943 & 0.926 \\ %
GeoCP & 0.856 & 0.932 & 0.912 & 0.942 & 0.924 \\ %
GeoSIMCP & 0.851 & 0.926 & 0.906 & 0.939 & 0.918 \\ %
LSCP & 0.828 & 0.884 & 0.862 & 0.913 & 0.890 \\ %
sLSCP & 0.840 & 0.895 & 0.877 & 0.921 & 0.915 \\ %
Sensitivity box, $\Gamma=1.5$ & 0.974 & 0.980 & 0.975 & 0.978 & 0.971 \\ %
\bottomrule
\end{tabular}
\end{table}

\begin{table}[htbp]
\caption{Lakes: further checks of GeoUniCP.}
\label{tab:S13-lakes-checks}
\centering
\footnotesize
\renewcommand{\arraystretch}{1.1}
\begin{tabularx}{\textwidth}{@{}Yr@{}}
\toprule
Check & Value \\
\midrule
\multicolumn{2}{@{}l}{\emph{Held-out lakes, 500 random splits}} \\
Second measurements at the 97 lakes visited twice: share inside the interval (9,727 evaluations, unweighted) & 0.959 \\ %
Standard deviation of the difference between two visits in the same summer, and the implied 90\% width of single-visit noise & 0.32; about 0.75 \\ %
Design-weighted coverage of the 557 lakes of the survey's new panel (standard error) & 0.898 (0.034) \\ %
Design-weighted coverage of the 448 lakes of its revisit panel (standard error) & 0.931 (0.020) \\ %
Design-weighted coverage in the nine ecoregions, each with an effective sample size of 10 to 40 & 0.831 to 0.948 \\ %
Design-weighted share of the variance of held-out lakes explained by the watershed model & 0.24 \\ %
Splits in which the localizer was switched off for lack of data & 59\% \\ %
\addlinespace
\multicolumn{2}{@{}l}{\emph{The 1,329 target lakes that could not be sampled, 50 random splits of the sample}} \\
Median width of the 90\% interval in $\log_{10}$ units (5th to 95th percentile over lakes) & 1.74 (1.44 to 2.42) \\ %
Lakes whose interval is unbounded in at least half of the splits & 8 \\ %
\quad their survey weights; their share of the total weight of these lakes & 13,039 to 14,908; 29\% \\ %
Share of intervals spanning four, three, two and one trophic classes (NLA chlorophyll-a thresholds 2, 7 and 30 $\mu$g/L), per split & 41\%, 53\%, 6\%, 0.03\% \\ %
Splits in which the localizer was switched off & 13 of 50 \\ %
\bottomrule
\end{tabularx}
\end{table}

Held-out coverage came from the survey weights, not from locality. Weighted split CP, with the same weights and no localizer, covered 0.905 with narrower intervals than GeoUniCP (1.83 against 1.95) and a lower interval score (2.45 against 2.57). The methods that ignore the design had lower interval scores still (2.31 to 2.40), despite their shortfall on the small lakes, where the paired difference between GeoUniCP (design ignored) and GeoUniCP was $-0.045$ (standard error 0.013). The unbounded intervals came from heavily weighted lakes: one lake with weight 10,569, more than a tenth of the total calibration weight, received an unbounded interval in 70\% of the splits in which it was held out. Pooled over splits, GeoUniCP covered 0.906 of the held-out lakes with a finite interval, and 0.865 if unbounded intervals are counted as not covering. Screening the lakes for chlorophyll a above 30~$\mu$g/L had a design-weighted power below 3\% for every procedure tried, so no screening result is reported.

\subsection{PM2.5 in China}
\label{sec:S13-pm25}

The 1,415 national stations were split at random 300 times into half for training, a quarter for calibration and a quarter for testing. West denotes the 192 stations west of 105$^\circ$E and east the other 1,223; regional coverage pools each region's test stations over the splits (Table~\ref{tab:S13-pm25-split}). For the transfer to the west (Table~\ref{tab:S13-pm25-transfer}), the model was trained on 60\% of the eastern stations, and the methods calibrated in the east used the other 40\%; for each audit size $n$, a simple random sample of $n$ western stations was audited and coverage computed on the other $192-n$ western stations. Table~\ref{tab:S13-pm25-screen} gives the screening of the test stations for May means above 35~$\mu$g/m$^3$, which 40\% of all stations exceed.

\begin{table}[htbp]
\caption{PM2.5: coverage of the test stations under 300 random splits. Worse region: the lower of the western and the eastern coverage in each split, averaged over splits. Sparsest tenth: the tenth of test stations farthest from the nearest calibration station. Width: median over test stations, averaged over splits, in $\mu$g/m$^3$. Score ratio: median over splits of the method's interval score divided by split CP's on the same split.}
\label{tab:S13-pm25-split}
\centering
\footnotesize
\renewcommand{\arraystretch}{1.1}
\begin{tabular}{@{}lccccccc@{}}
\toprule
 & \multicolumn{3}{c}{Coverage} & Worse & Sparsest & & Score \\
\cmidrule(lr){2-4}
Method & All & West & East & region & tenth & Width & ratio \\
\midrule
Split CP & 0.900 & -- & -- & 0.720 & 0.799 & 20.4 & 1 \\ %
LSCP & 0.867 & -- & -- & 0.774 & 0.819 & 17.5 & 0.944 \\ %
GeoSIMCP & 0.891 & 0.792 & 0.907 & 0.791 & 0.840 & 18.6 & 0.921 \\ %
GeoCP & 0.898 & 0.807 & 0.913 & 0.805 & 0.852 & 19.1 & 0.920 \\ %
GeoUniCP & 0.902 & 0.891 & 0.903 & 0.873 & 0.914 & 18.7 & 0.884 \\ %
GeoUniCP (by region) & 0.904 & 0.914 & 0.902 & 0.882 & 0.922 & 18.6 & 0.887 \\ %
\bottomrule
\end{tabular}

\smallskip
\begin{minipage}{\textwidth}\footnotesize
-- Not recorded by region. Monte Carlo standard errors of coverage over all stations are at most 0.002. GeoUniCP and GeoUniCP (by region) gave unbounded intervals to 0.04\% and 0.08\% of the test stations, and the other methods to none. GeoUniCP (by region) calibrates the east and the west separately; LSCP is the method of \citet*{mao2024}.
\end{minipage}
\end{table}

\begin{table}[htbp]
\caption{PM2.5: coverage in retrospective audits of the 192 western stations by a model trained in the east, 1,000 replicates per audit size $n$. The beta-binomial reference is for a simple random audit with fixed, distinct scores and a common unweighted cutoff, applied to the $192-n$ unaudited stations (Section~3.6).}
\label{tab:S13-pm25-transfer}
\centering
\footnotesize
\renewcommand{\arraystretch}{1.1}
\begin{tabular}{@{}lccccccc@{}}
\toprule
Audited western stations, $n$ & 0 & 10 & 20 & 30 & 50 & 70 & 100 \\
\midrule
\multicolumn{8}{@{}l}{\emph{Mean coverage}} \\
Split CP (calibrated in the east) & 0.520 & & & & & & \\ %
GeoCP (calibrated in the east, plus audits) & 0.544 & 0.613 & 0.659 & 0.689 & 0.732 & 0.753 & 0.779 \\ %
GeoUniCP (calibrated on the audits alone) & & 0.905 & 0.906 & 0.905 & 0.902 & 0.900 & 0.899 \\ %
\addlinespace
\multicolumn{8}{@{}l}{\emph{Spread of GeoUniCP's coverage over replicates}} \\
10th percentile, observed & & 0.775 & 0.808 & 0.833 & 0.831 & 0.836 & 0.837 \\ %
10th percentile, exact law & & 0.791 & 0.814 & 0.827 & 0.838 & 0.844 & 0.848 \\ %
Share below 0.85, observed & & 0.218 & 0.188 & 0.159 & 0.137 & 0.128 & 0.146 \\ %
Probability below 0.85, exact law & & 0.198 & 0.190 & 0.163 & 0.136 & 0.121 & 0.135 \\ %
\addlinespace
\multicolumn{8}{@{}l}{\emph{Median width in $\mu$g/m$^3$, mean over replicates}} \\
Split CP (calibrated in the east) & 17.6 & & & & & & \\ %
GeoCP (calibrated in the east, plus audits) & 18.2 & 20.1 & 21.5 & 22.7 & 24.5 & 25.6 & 27.0 \\ %
GeoUniCP (calibrated on the audits alone) & & 73.9 & 56.6 & 51.3 & 48.5 & 47.2 & 46.4 \\ %
\bottomrule
\end{tabular}

\smallskip
\begin{minipage}{\textwidth}\footnotesize
GeoCP adds audited stations to its eastern calibration pool. GeoUniCP fixes the score using eastern data and calibrates on the audited stations alone with a common unweighted cutoff. Monte Carlo standard errors of mean coverage are at most 0.003. GeoUniCP's widths are skewed over replicates at small audit sizes (median of replicate medians 53.7 for $n=10$).
\end{minipage}
\end{table}

\begin{table}[htbp]
\caption{PM2.5 screening for May means above 35~$\mu$g/m$^3$ on the same 300 random splits with 354 test stations each. The two conformal BH methods use target FDR $q=0.20$. Mean false discovery proportion over splits estimates FDR. Power is the mean proportion of exceeding test stations flagged.}
\label{tab:S13-pm25-screen}
\centering
\footnotesize
\renewcommand{\arraystretch}{1.1}
\begin{tabularx}{\textwidth}{@{}l>{\raggedright\arraybackslash}Xccc@{}}
\toprule
Method & Rule & False discovery & Power & Stations flagged \\
 & & proportion & & per split \\
\midrule
Ordinary conformal BH & RF clip score, $q=0.20$ & 0.193 & 0.828 & 147.2 \\ %
GeoUniCP & Spatial clip score, $q=0.20$ & 0.195 & 0.842 & 149.8 \\ %
\addlinespace
GeoCP & 90\% interval lower bound $>35$ & 0.035 & 0.207 & 30.6 \\ %
GeoSIMCP & 90\% interval lower bound $>35$ & 0.036 & 0.225 & 33.3 \\ %
\bottomrule
\end{tabularx}

\smallskip
\begin{minipage}{\textwidth}\footnotesize
Both BH methods use the same base random forest and calibrate the clip scores of Section~3.5 with equal weights. Ordinary conformal BH centers the score on the random-forest prediction. GeoUniCP uses its fitted spatial center. The mean paired differences (GeoUniCP minus ordinary BH) were 0.014 in power and 0.002 in false discovery proportion, with Monte Carlo standard errors of 0.002 and 0.001. The lower-bound rules are reference decisions based on 90\% prediction intervals. Figure~7(d, e) shows the GeoCP lower-bound rule and GeoUniCP screening.
In the GeoUniCP rerun, we used the station's fixed index in the population file to break ties. No calibration score equaled a test score at its null threshold, and all rejections agreed with the original runs.
\end{minipage}
\end{table}

Within the network, GeoCP covered 0.913 of the eastern test stations and 0.807 of the western ones, and GeoUniCP (by region) 0.902 and 0.914. Without audits, eastern calibration covered 0.520 to 0.544 of the western stations. Adding audited stations to GeoCP's pool raised coverage to 0.613 with 10 audits and 0.779 with 100. GeoUniCP achieved mean coverage 0.905 with 10 audits, and the mean of the replicate median widths fell from 73.9 to 46.4~$\mu$g/m$^3$ between 10 and 100 audits. For 10 audits, 0.218 of the replicates covered fewer than 0.85 of the remaining stations, compared with 0.198 from the rank-law reference. At each audit size the empirical 10th percentile and the share below 0.85 were both within 0.02 of their respective reference values. These results concern existing stations in May 2018.

\subsection{House prices in Seattle}
\label{sec:S13-seattle}

Each draw uses 600 of the 3,000 sales for explanation, of which 300 calibrate the ranges for the other 2,400 houses (Section~\ref{sec:S10-seattle}). Table~\ref{tab:S13-seattle} documents the per-entry reference and the signs shown in Figure~8. The matched 100-sample comparison against the studentized joint box is in Table~\ref{tab:S10-entry}.

\begin{table}[htbp]
\caption{Seattle: coverage of the nine-entry explanation vectors of the 2,400 unexplained houses, and the signs of the location entry resolved in one analysis. GeoXCP gives an interval for each entry; GeoUniCP gives the joint box.}
\label{tab:S13-seattle}
\centering
\footnotesize
\renewcommand{\arraystretch}{1.1}
\begin{tabular}{@{}lcc@{}}
\toprule
 & GeoXCP & GeoUniCP (joint box) \\
\midrule
\multicolumn{3}{@{}l}{\emph{Coverage, 200 random samples}} \\
Whole explanation vector (joint) & 0.517 & 0.901 \\ %
Each entry separately, range over the nine entries & 0.901 to 0.907 & -- \\ %
\addlinespace
\multicolumn{3}{@{}l}{\emph{Coverage, 100 random samples}} \\
Whole explanation vector (joint) & 0.522 & 0.901 \\ %
Joint, sparsest tenth of the unexplained houses & 0.504 & 0.889 \\ %
Each entry, mean over the nine entries & 0.905 & 0.987 \\ %
Each entry, lowest of the nine entries (mean over samples) & 0.879 & 0.972 \\ %
\addlinespace
\multicolumn{3}{@{}l}{\emph{One analysis: sign of the location entry}} \\
Certified positive & 1,102 & 887 \\ %
Certified negative & 789 & 716 \\ %
Certified, in total (of 2,400) & 1,891 & 1,603 \\ %
Certified sign that differs from the explainer's value & 19 & 0 \\ %
Median half-width of the location entry ($\log_{10}$ price) & 0.053 & 0.061 \\ %
\bottomrule
\end{tabular}

\smallskip
\begin{minipage}{\textwidth}\footnotesize
-- Not recorded. GeoXCP reads the sign from the interval calibrated for the location entry. GeoUniCP reads it from the location coordinate of a box calibrated for the whole vector. Monte Carlo standard errors of coverage over 100 samples are at most 0.003.
\end{minipage}
\end{table}

In the illustrated split, the location coordinate of GeoUniCP's joint box excluded zero for 1,603 of 2,400 houses. All of these signs agreed with the fixed model's exact explanations. The tally describes that split. The joint coverage result averages over all unexplained houses and repeated draws.

\section{Supplementary figures}
\label{sec:S14}

\begin{figure}[htbp]
\centering
\includegraphics[width=\textwidth]{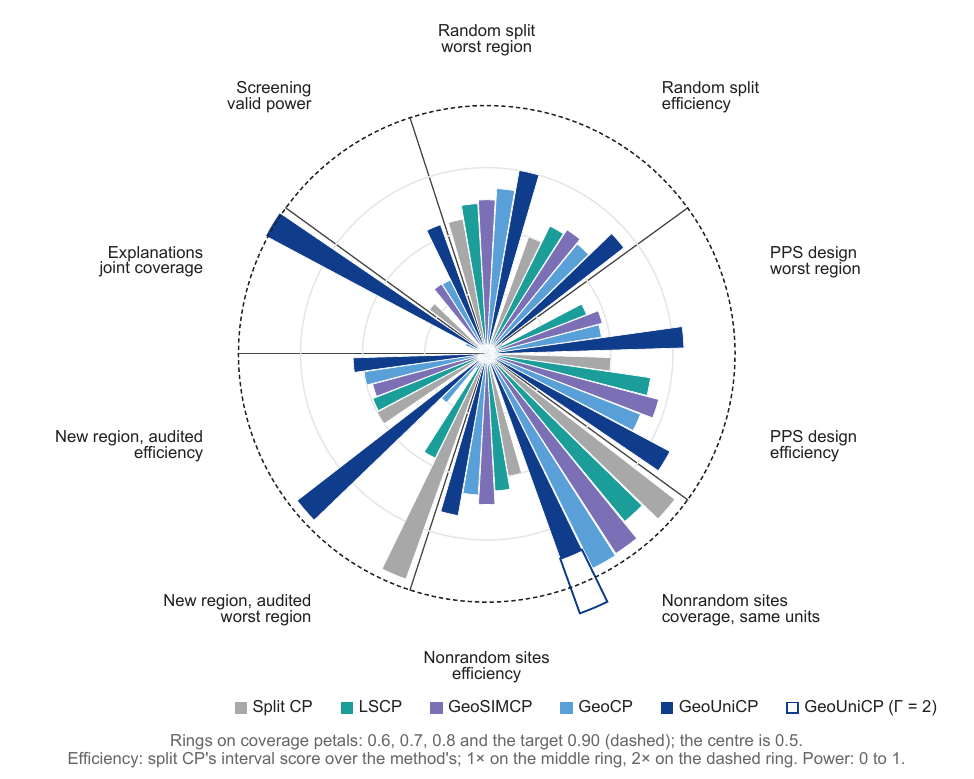}
\caption{Split CP, the three published geographic methods (LSCP, GeoSIMCP and GeoCP) and GeoUniCP across tasks. Each axis pairs a setting with a metric, and a longer petal is better; within each axis the petals run clockwise in the order of the legend. Coverage axes run from 0.5 at the center through rings at 0.6, 0.7 and 0.8 to the target 0.90 at the dashed ring; ``worst region'' is the coverage of the worst-covered region, averaged over tasks. Efficiency is split CP's interval score divided by the method's on the same draws (geometric mean over tasks), with split CP on the middle ring and twice its efficiency on the dashed ring. The settings are a random split (16 tasks), an unequal-probability (PPS) design that the other methods ignore (4 tasks), the nonrandom sites of Section~4.1 (five maps), and a new region with a random audit of 10 to 100 of its units (17 tasks; GeoUniCP and split CP calibrate on the audit, and the published methods add the audited units to their neighbors). For nonrandom sites, every method is evaluated on the units that GeoUniCP does not withhold, as in Figure 5, and the outlined extension of the GeoUniCP petal shows GeoUniCP with sensitivity parameter $\Gamma = 2$. The last two axes are the joint coverage of explanation vectors (the GeoCP petal is GeoXCP) and the power of screening at $q = 0.2$, set to 0 where the false discovery rate exceeds $q$ (the split CP petal is BH ignoring the design). A missing petal means the method has no such output.}
\label{fig:S-rose-tasks}
\end{figure}

\begin{figure}[htbp]
\centering
\includegraphics[width=\textwidth]{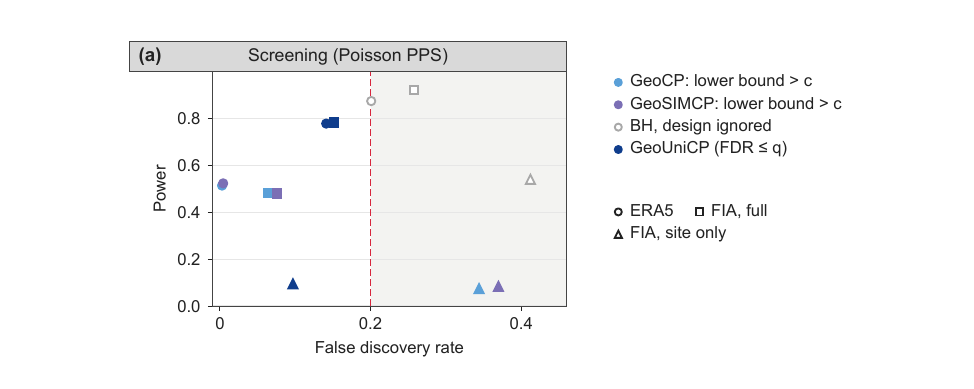}
\caption{Screening every unsampled unit for an outcome above its 85th percentile under Poisson PPS, with target false discovery rate $q = 0.2$ (dashed line; the shaded region marks rates above $q$). The rules compared are ``lower bound $> c$'' applied to GeoCP and GeoSIMCP intervals, BH with conformal p-values that ignore the design, and GeoUniCP's design-weighted screening (CC-wBH with $\gamma = 0.9$; Section~\ref{sec:S8}). Marker shapes are populations: ERA5, FIA with all covariates, and FIA with site covariates only.}
\label{fig:S-screening}
\end{figure}

\begin{figure}[htbp]
\centering
\includegraphics[width=\textwidth]{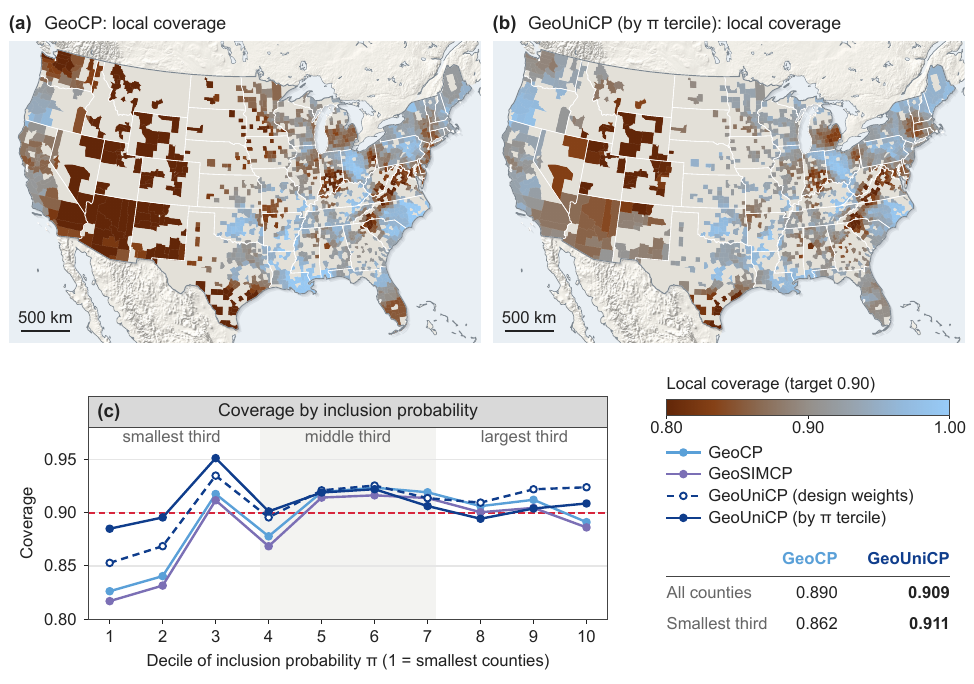}
\caption{U.S. county life expectancy under population-proportional sampling: life expectancy at 40 for men in the lowest income quartile \citep{chetty2016}, 1,548 counties, with a Poisson PPS design whose inclusion probability $\pi$ is proportional to the square root of population (35\% expected sample), 300 replications. (a, b) Local coverage pooled over each county's 25 nearest counties, for GeoCP and for GeoUniCP (by $\pi$ tercile), which uses the design weights and calibrates separately within each tercile of $\pi$; counties without data are drawn in the background shade. (c) Coverage by decile of $\pi$; the shaded band marks the middle tercile and the dashed line the target 0.90. The table gives coverage over all counties and over the smallest third.}
\label{fig:S-county}
\end{figure}

This section collects three figures. Figure~\ref{fig:S-rose-tasks} summarizes the comparison of methods across the tasks of Sections~\ref{sec:S4} and~\ref{sec:S9} and the nonrandom sites of Section~4.1. Figure~\ref{fig:S-screening} reports screening of all unsampled units under a known unequal-probability design (Section~\ref{sec:S8}). Figure~\ref{fig:S-county} is an additional analysis of a real population under a known design: county life expectancy with inclusion probabilities proportional to the square root of population, a design different from the one imposed on the county map in Section~4.

\clearpage
\bibliographystyle{apalike} %
\bibliography{references}

\end{document}